\documentclass[twocolumn]{aastex701}
\hypersetup{
  colorlinks = true, 
  urlcolor = blue, 
  linkcolor = blue, 
  citecolor = blue 
}

\usepackage[all]{hypcap}
 
\usepackage[normalem]{ulem}
\usepackage[utf8]{inputenc}
\usepackage{soul}
\usepackage{booktabs}
\usepackage{algorithm}
\usepackage{algpseudocode}
\usepackage{algpseudocode}
\usepackage{amsmath,amssymb}
\usepackage{tabularx}
\usepackage{array}
\usepackage{multirow}

\newcommand{\teff}{T_\mathrm{eff}}

\newcommand{\logg}{\mathrm{log}\,g}
\newcommand{\MH} {[\mathrm{M}/\mathrm{H}]}

\begin{document}

\title{Adversarial Domain Adaptation for M-Dwarf Stellar Parameter Estimation}

\author{Ankita Sarkar}
\affiliation{Computer Vision and Pattern Recognition Unit, Indian Statistical Institute, Kolkata, India}
\email{ankitas_r@isical.ac.in}

\author{Arvind Singh Rajpurohit}
\affiliation{Astronomy \& Astrophysics Division, Physical Research Laboratory, Navrangapura, Ahmedabad 380009, India}
\email{arvindr@prl.res.in}

\author{Arindam Mal}
\affiliation{Space Application Center, Indian Space Research Organization, Ahmedabad, India}
\email{arindam.mal1982@gmail.com}

\author{Sarbani Palit}
\affiliation{Computer Vision and Pattern Recognition Unit, Indian Statistical Institute, Kolkata, India}
\email{sarbanip@isical.ac.in}

\author{Ujjwal Bhattacharya}
\affiliation{Computer Vision and Pattern Recognition Unit, Indian Statistical Institute, Kolkata, India}
\email{ujjwal@isical.ac.in}

\author{Rishikesh Sharma}
\affiliation{Astronomy \& Astrophysics Division, Physical Research Laboratory, Navrangapura, Ahmedabad 380009, India}
\email{rishikesh@prl.res.in}


\begin{abstract}
Data-driven methods have become popular for efficient, reliable estimation of stellar parameters as large-scale spectroscopic data volumes are rapidly increasing. However, machine learning models trained on synthetic spectra often fail to generalize to observed spectra due to differences in feature distributions. In this work, we developed a framework for estimating stellar parameters ($\teff$, $\log g$, and $\MH$) of M dwarfs using unsupervised domain adaptation, without requiring labeled spectra. We employed a domain-adversarial neural network (DANN) that aligns synthetic and observed spectra in a shared latent space while simultaneously estimating the above parameters. To address the inherent instability of adversarial networks, we employed variable learning rates for each network block, coupled with a proposed feedback-based annealing of the gradient reversal parameter.  The study considers 244 CARMENES M dwarf spectra from the optical and near-infrared regions. The DANN architecture is trained on a training set of 2,580 BT-Settl synthetic spectra. The model achieves R$^2$ values of 0.96, 0.72, and 0.49, respectively, for the estimation of the $\teff$, $\log g$, and $\MH$ parameters. Further, the model's explainability is investigated using saliency maps, which demonstrate the network’s ability to make a judicious choice of spectral features. Compared to other machine learning approaches, the proposed framework improves the prediction accuracy by leveraging highly correlated, parameter-specific spectral windows.

\end{abstract}



\section{Introduction} 
M dwarf stars are the smallest, coolest, and most abundant stellar components of the Milky Way Galaxy \citep{Henry2018}. Their main sequence lifetimes exceed the current age of the Universe, as they spend most of their lifetime on the main sequence. Their population dominates in the Solar Neighborhood \citep{Reyle2021}. Given their large population and long lifetimes, M dwarfs are prime targets for in-depth high-resolution spectroscopic studies. They also play a crucial role as hosts of exoplanetary systems and as tracers of the chemical and dynamical evolution of the Milky Way. Therefore, for galactic population studies and precise exoplanet characterization, determining their accurate stellar parameters for M dwarfs is essential.

A common approach for estimating stellar parameters is to compare synthetic spectra with observed spectra. In this method, the effective temperature ($\teff$) and surface gravity ($\logg$) are obtained by minimizing the residuals between the observed spectra and the synthetic spectra of the grids. At the same time, metallicity ($\MH$) is fitted simultaneously or inferred from selected metal-sensitive wavelength regions. Significant progress has been made in determining the atmospheric parameters of M dwarfs \citep{Rajpurohit2013, Rajpurohit2014, Rajpurohit2018a, Lindgren2017, Passegger2018, Passegger2019}. A general review of the determination of the spectroscopic parameters and abundances, including systematic differences between methods, is given by \citet{Jofre2019}.

Large spectroscopic surveys such as SDSS-V and LAMOST provide stellar spectra and parameters for hundreds of thousands of M dwarfs \citep{Behmard2025cannon, Qiu2026a}. The DESI Milky Way Survey adds millions more \citep{Cooper2023}. For such a large sample, precise stellar parameters enable population synthesis studies. Among these, particularly important are the characterization of the low-mass initial mass function and its metallicity dependence \citep{Qiu2026b}. The exponential growth of the volume of spectroscopic data together with recent advances in machine learning (ML) has motivated the development of data-driven approaches for stellar parameter estimation. A pioneer is ``The Cannon'' by \cite{ness2015cannon}, a data driven regression model that models continuum-normalized spectra of red giant stars as smooth polynomial functions of $\teff$, $\logg$ \& $\MH$. The proposed model achieved comparable accuracy and was much faster than the APOGEE Stellar Parameter and Chemical Abundances Pipeline (ASPCAP) \citep{Gracia2016}. This foundation was subsequently adapted for M dwarfs by \cite{Behmard2025cannon}, demonstrating its scalability across different stellar types.

Not all approaches model the full spectrum. An automated ML software   ODUSSEAS (Observing Dwarfs Using Stellar Spectroscopic Energy-Absorption Shapes) tool developed by \cite{2020odusseas} is designed specifically for M dwarfs. It applies ridge regression to pseudo-equivalent widths (pEWs) within the 5300--6900~$\AA$ range. The tool achieves high precision of $\sim$30 K in $\teff$ and $\sim$0.04 dex in $[Fe/H]$ while remaining robust across varying resolutions ($R \simeq 48,000$ to $115,000$).

Because of the strong nonlinearity of stellar spectra, early ML-based approaches to spectral analysis were limited. In regions dominated by strong atomic lines where the flux varies nonlinearly with $\teff$ and $\log g$, inducing low-order polynomials is inadequate over 3000--15000 K \citep{SLAM2020,ting2019payne}. \cite{SLAM2020} addresses this by introducing Stellar LAbel Machine(SLAM). SLAM uses support vector regression on LAMOST A--F--G--K spectra (4000 $<\teff<$ 8000 K) to model these nonlinearities in spectral synthesis. Further, SteParSyn, deep learning, and ODUSSEAS, \cite{passegger2022metallicities} showed that molecular-dominated spectra introduce additional complexity. Hence, stellar parameters are not easy to determine across wavelength ranges or model grids. While deep learning initially underperformed across multiple wavelength regions, its accuracy in $\MH$ and $\logg$ improved.

Given the intrinsic difficulty of characterizing M dwarfs through manual feature selection or rigid functional assumptions, deep learning architectures have emerged as a powerful alternative. These techniques can automatically predict and extract relevant representations directly from spectral data for parameter inference. \cite{starnet2018} initiated deep learning networks called StarNet using a one-dimensional Convolutional Neural Network (CNN). This model estimated $\teff$, $\logg$, and $\MH$ for FGK stars (4000 $<\teff<$ 5500 K) from SDSS-III APOGEE DR13 \citep{SDSS_APOGEE_DR13} and synthetic spectra ASSET \citep{ASSET}. Later, \cite{afterStarnet2019} extended the study of StarNet using Bayesian CNN to predict $\teff$, $\log g$, $\MH$ and 19 chemical abundances for APOGEE DR14 \citep{APOGEE_DR14}.

Focusing on M dwarfs, \cite{passegger2020carmenes} (hereafter PG2020) tested different neural network (NN) architectures to predict $\teff$, $\logg$, $\MH$, and rotational velocity ($v \sin i$). They trained the model on 449,806 PHOENIX-ACES \citep{husser2013new} synthetic spectra, using individual and combined absorption features from optical and near-infrared wavelength regions. The trained network was evaluated on spectra of 50 M-dwarfs observed with CARMENES and interpolated onto the synthetic grid to ensure uniform input for CNN training and testing. CNNs have proven strong potential for stellar parameter estimation using synthetic spectra. However, their performance is limited by the mismatch between synthetic and observed spectra. 

For M dwarfs, the spectral energy distribution is shaped by various diatomic and triatomic molecules (TiO, VO, CaH, H$_2$O, FeH), whose opacities and line lists remain incompletely modeled \citep{Allard2012, Rajpurohit2013, Rajpurohit2018a, Iyer2023}. As a result, the mismatch between synthetic and observed spectra is strongly amplified for these cool stars. Consequently, the stellar parameters depend systematically on the analysis method and the wavelength region used, even for identical spectra \citep{Marfil2021, passegger2022metallicities}. Further, the instrumental limitations, telluric contamination, and intrinsic noise also affect the observed spectra \citep{Husser2013}. PG2020 showed that small spectral regions can provide sufficient information for stellar parameter estimation. Among the regions evaluated, the 8800--8835~\AA\ region yielded the lowest mean squared error (MSE). However, the effectiveness of these regions may not generalize across domains due to a mismatch between synthetic and observed spectra. These pronounced differences between synthetic and observed M-dwarf spectra make them an ideal setting for testing domain-adaptation methods. Bridging this gap is therefore a key challenge that can be addressed through transfer learning or unsupervised domain adaptation (UDA).

Recently, \cite{bello2023carmenes} (hereafter, BG2023) using the best spectral region reported by PG2020, applied Deep Trasfer Learning(DTL) . However, DTL  depends on labeled observed spectra, which are rarely available for M dwarfs. Subsequently, \cite{mas2024CARMENES} (hereafter MB2024) used the same spectral window 8800--8835~\AA\ as defined by PG2020 and applied autoencoders. Using autoencoders a shared latent representation was built for 286 CARMENES stars and 22,933 PHOENIX-ACES spectra. Afterwords, the encoder part of the autoencoder was coupled to a regressor for stellar parameter estimation. Generative Adversarial Network (GAN) based approaches, such as Cycle-StarNet, provide an alternative framework that combines spectral reconstruction with subsequent parameter inference \citep{o2021cycle}. Cycle-StarNet has been used to bridge synthetic and observed spectra for stellar parameter estimation across FGKM-type stars \citep{wang2023stellar}, including M dwarfs \citep{Zhang_2025}. However, GAN-based methods can suffer from training instability, mode collapse, and sensitivity to network architecture and hyperparameter choices \citep{GANdisadvantage}.

To address the limitations of these methods, we adopted a single stage unsupervised Domain Adversarial Neural Network (DANN) \citep{DANN}. This framework that jointly performs domain adaptation and stellar parameter estimation. Unlike autoencoder based methods, DANN does not require sequential pretraining, encoder fine tuning, or a separate regression stage. Cycle-StarNet requires generating a realistic intermediate spectrum before estimation. On the other hand transfer learning approaches require labeled observed standard stars for fine tuning. In contrast, DANN performs domain alignment and regression in a single step, without intermediate reconstruction or labeled observed data. It learns spectral representations that are consistent across domains and can be verified through saliency map analysis. The approach is grounded in  a domain-adaptation framework. In this framework, the expected target-domain error is bounded by the source-domain error plus a divergence between the source and target  distributions \citep{BenDavid2010}. The adversarial objective in DANN minimizes an empirical estimate of this divergence. In contrast, purely supervised CNNs are trained independently on each domain and do not explicitly encourage domain invariant representations. Thus, when the source and target distributions differ, their learned features may not be consistent across domains. Recent work by \cite{sicilia2023domain} further established a theoretical basis for using DANN to address domain generalization, which is not explicitly considered in standard supervised CNNs. This adversarial strategy is especially effective in domain adaptation, where unlabeled target domain data is available during training \citep{9782500}

In this work, we demonstrate that a compact adversarial framework can replace multi-step frameworks and transfer-learning pipelines for M-dwarf parameter estimation.  This is achieved while improving cross-domain generalization without requiring labeled observed data. We combine parameter specific visible and near infrared spectral regions for better estimation. The learned features are subsequently verified using saliency maps. We present the data in Section \ref{sec:data} and NN Performance Evaluation and Interpretability in Section \ref{NNEI}. Section \ref{sec:method} contains our proposed Methodology followed by results and discussion in Section \ref{sec:results}. Finally, Section \ref{sec:conclusion} summarizes our key findings.

%************************************************************************
\section{Data}
\label{sec:data}

\subsection{Observed spectra - target domain}
\label{sec:ObsData}
 The M-dwarf sample used in this study is drawn from the publicly available CARMENES catalog \citep{Nagel2023}. The catalog provides a homogeneous library of high-resolution optical and near-infrared spectra of M dwarfs, ranging from M0--M8. CARMENES is a dual-channel high-resolution optical (VIS) and near-infrared (NIR) spectrograph on the 3.5 m Calar Alto telescope \citep{Quirrenbach2020}. Each CARMENES spectrum was reduced using the standard CARMENES data-reduction pipeline, "caracal", and subsequently corrected for telluric absorption using a template-based modeling approach. Details of the reduction and telluric-correction procedures are described in \cite{Zechmeister2014}, \cite{Caballero2016b}, and \cite{Nagel2023}. Radial velocity (RV) corrections were applied to each star, followed by order-by-order normalization using a Savitzky-Golay filter by fitting a polynomial to a moving window. 
 
 Standard NNs require fixed-length inputs. However, each CARMENES spectrum is sampled on its own wavelength grid. Interpolation or binning can introduce numerical artifacts that obscure the underlying physical relationships within the stellar flux. In our case, the network receives only the flux vector, with no wavelength information supplied as an input. As a result, it has no means of distinguishing a genuine spectral feature from an artifact introduced during resampling.  
We avoid interpolating the observed spectra onto a common grid. 
Instead, we adopt the wavelength grid of the shortest available VIS and NIR spectra as the reference. Each spectrum is first truncated to fixed wavelength intervals, covering 5650--9190~\AA{} in the VIS and 9625--17080~\AA{} in the NIR. The truncated spectra are then matched to the reference grid by nearest-neighbor association. This matching is performed with a tolerance of $\pm0.1$~\AA{}, approximately one resolution element of the CARMENES wavelength resolution. We consider a measurable mean wavelength offset of 0.024~\AA{} (maximum 0.038~\AA{}) preferable to a systematic interpolation distortion. Two selection cuts are applied. Stars with missing RV values are discarded. Stars whose wavelength grids fall outside the tolerance of the reference grid are likewise removed. The final sample consists of 244 M-dwarf stars spanning spectral types ~M0 to ~M5.5. The signal-to-noise ratio (SNR) of these samples ranges from 83--1606 in the VIS region and 50--2203 in the NIR region.

%****************************************************
\subsection{Synthetic Spectra - Source Domain}
\label{sec:SyntheticData}

We use BT-Settl synthetic spectra in this study. The BT-Settl model atmospheres described by \cite{Allard2012} and \cite{Rajpurohit2012}. PHOENIX code \citep{Hauschildt1997, Allard2001} was used to solve the radiative transfer in one-dimensional spherical symmetry under hydrostatic and chemical equilibrium. This involved convective energy transport described by mixing-length theory and calibrated using radiation-hydrodynamic simulations \citep{Ludwig2002, Ludwig2006, Freytag2012}, while stellar radii are adopted from evolutionary models as a function of $\teff$, $\log g$, and metallicity \citep{Baraffe1998}. The solar composition of \citet{Caffau2011} was used, with metallicity variations implemented through uniform scaling of heavy elements and appropriate $\alpha$-element enhancement at low metallicities. The H$_2$O line list is taken from \citet{Barber2006}, TiO, VO, and CaH line lists by \citet{Plez1998}, MgH by \citet{Skory2003} and \citet{Weck2003}, FeH and CrH by \citet{Dulick2003} and \citet{Chowdhury2006}, NH$_3$ by \citet{Yurchenko2011}, CO$_2$ by \citet{Tashkun2004}, and CO by \citet{Goorvitch1994a}. Detailed pressure-broadened profiles are adopted for alkali resonance lines \citep{Allard2007}. Molecular line broadening parameters are adopted from HITRAN-based prescriptions and are locally scaled by gas pressure and temperature. 

Synthetic spectra grid used in this study covers $\teff$ from 3000 to 4100 K in steps of 100 K, $\logg$ from 4.0 to 5.5, and $\MH$ ranging from -0.5 to +0.5 in steps of 0.5 dex. A total of 129 synthetic spectra are used. We smoothed each synthetic spectrum to the observed resolution by convolving it with a Gaussian kernel. Further, the synthetic spectra were normalized using the same approach as adopted for the observed spectra. Rather than resampling the synthetic spectra to a common observed wavelength grid, we interpolated each of the 129 synthetic spectra onto the wavelength grid of all the 244 CARMENES observed spectra, resulting in a total of $\sim63000$ synthetic spectra used in the analysis. This is done so that the model learns to associate different flux vectors with the same parameters, as the network is never given any wavelength information. The number of source spectra was later reduced to 2580, as discussed in Sect. \ref{sec:TrainingStabilizationStrategy}.

%****************************************************
\section{NN Evaluation and Interpretability}
\label{NNEI}

To assess the regressive capabilities of NNs, we use the coefficient of determination ($R^2$). We use \texttt{r2\_score} from \texttt{sklearn.metrics} \footnote{\url{https://scikit-learn.org/stable/api/sklearn.metrics.html}} module in Python. In order to compare the performance of NNs with existing literature, the capability of the NN is also evaluated using Pearson's correlation ($r_p$), Mean Difference (${\bar\Delta}$), and Root Mean Square Error ($RMSE$). However, we leverage the use of $R^2$ because it is more informative than ${\bar\Delta}$ and RMSE \citep{chicco2021coefficient}. $R^2$ evaluates the model performance relative to a baseline of the target sample mean. It indicates whether the model provides predictive value beyond this average. Also, $R^2$ is generally more stringent than $r_p$ because it accounts for systematic offsets or biases. In this work, $R^2$ is computed independently for each stellar parameter, and comparisons are made exclusively between different models evaluated on the same test set for that specific parameter. The accuracy of the predictions is quantified using RMSE and ${\bar\Delta}$.

To interpret the predictions made by NN, we use the gradient-based saliency map  $S \in \mathbb{R}^L$. These maps highlight the most important and sensitive areas of an input that influenced the NN’s decision. Similar to the approach of \cite{simonyan2013deep}, we compute the gradient of the regressed value with respect to the input spectrum using backpropagation. This results in a map showing the regions where a small change in the flux value significantly affected the prediction.  For a given input spectrum $x$, the saliency is defined as the magnitude of the gradient of the regression function output $\hat{y} = f(x)$ with respect to the input flux.

\section{Methodology}
\label{sec:method}

\subsection{Selection of Spectral Features}
\label{sec:methodCorrelation}

In this study, we use spectral features that are known to be sensitive to stellar parameters, as reported by \cite{Rajpurohit2018a} (see their Table 1). Around each feature, we define windows ($w_s$) with half-widths $\in \{5, 10, 15, 20\}$~\AA{}. Each window covers the absorption core, its line wings, and nearby blended features. The four half-widths form a set of nested windows. This yields four candidate regions per line, and a search space of ${\sim}4{,}080$~\AA{} in total. This approach excludes broad, poorly modeled molecular bands, where synthetic and observed spectra differ most keeping the input dimensionality low. This reduces overfitting and limits the impact of localized spectral artifacts. This window-based approach also allows us to compare localized and blended spectral information simultaneously.

For each window $w_s$, the spectrum of the $i^{\mathrm{th}}$ star is a flux vector $x_i = [f_{\lambda_1}, f_{\lambda_2}, \dots, f_{\lambda_L}]^T$. Here, $L$ is the number of wavelength points in the window, constant across the stars. We compute correlations between the mean flux of $w_s$ and the target parameters. We use Pearson ($r$) and Spearman ($\rho$) correlations to analyze both linear and nonlinear relationships. The analysis is performed separately for each parameter, for each $w_s$, and for its non-overlapping combinations. This helps us measure the statistical correlation between each spectral region and each stellar parameter.

The correlation of $w_s$ with stellar parameters depends on the parameter being considered. The $\teff$ parameter shows strong correlations across many windows. In contrast, $\logg$ and $\MH$ show weaker and more localized correlations. A single global threshold on the correlation for $w_s$ selection is too loose for $\teff$ and too strict for $\MH$. This will lead to poor feature selection. We therefore use parameter dependent correlation thresholds, chosen so that a substantial number of the most strongly correlated $w_s$ are retained for evaluation. 

Windows selected in this screening are then evaluated individually with the DANN framework
(Sect.~\ref{sec:results}). The best performing individual windows are then combined in the same manner. This allows us to directly assess the sensitivity of the results to the choice of windows.  It enables the learned model to be interpreted and validated using saliency maps.

%****************************************************
\begin{figure}
    \centering
    \includegraphics[width=\linewidth]{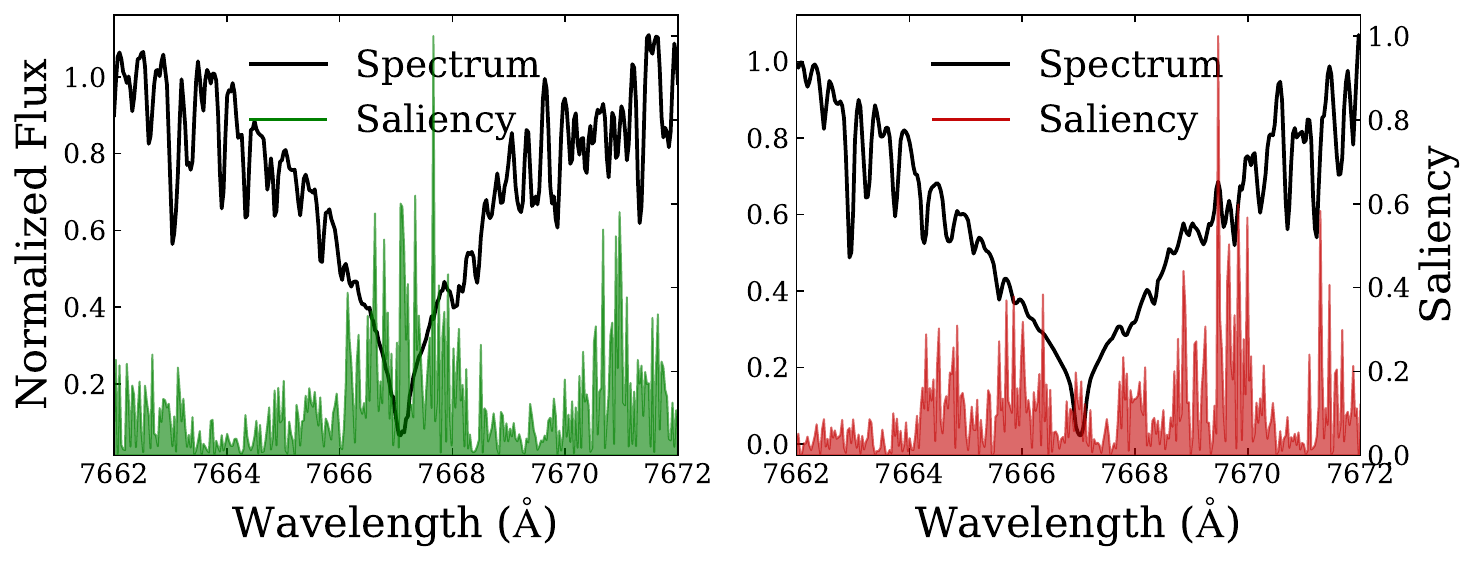}
    \vspace{1em}
    \includegraphics[width=\linewidth]{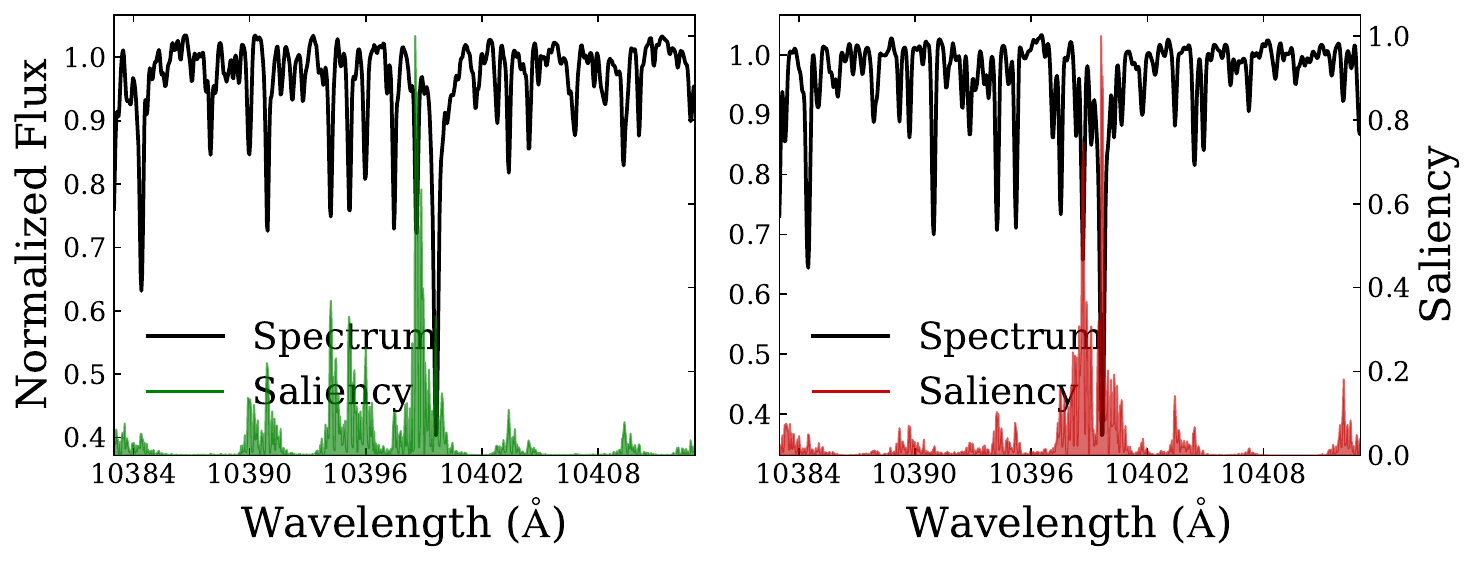}
     \caption{Saliency maps for parameter estimation using $w_s$ for baseline NNs trained on observed (left) and synthetic spectrum (right). Top panels: $\logg$ for 7662--7672~\AA{}. Bottom panels: $\MH$ for 10383--10413~\AA{}.}
    \label{fig:upperBound}
\end{figure}

%****************************************************

\subsection{Baseline Performance and Domain Shift}

To assess the baseline performance and regression capability of the neural networks (NNs), we evaluated three baseline architectures: a Multi-Layer Perceptron (MLP, \citealt{Goodfellow}), a one-dimensional adaptation of VGG16 \citep{Simonyan2015}, and the backbone architecture adopted in this work without the domain-classification branch. Training exclusively on spectral features from synthetic spectra consistently yields strong within-domain performance, with $R^2 \ge 0.7$ across architectures and predicted stellar parameters. Similarly, within the observed domain, training and testing on correlated spectral features result in moderate but stable performance, with $R^2 \ge 0.6$, which represents an empirical upper bound on the predictive capability of the models when applied solely to observed spectra.

To evaluate cross-domain generalization, models trained on synthetic spectra were applied to observed spectra. In this setting, the model predictive performance is lost, with $R^2 < 0$ in all cases. For example, in the estimation of $\logg$ using $w_s$ from 7662--7672~\AA{}, training and testing within the respective domains yield  $R^2_{\mathrm{syn}} = 0.95$ and $R^2_{\mathrm{obs}} = 0.70$ for synthetic and observed spectra respectively, whereas, cross-domain evaluation results in $R^2 = -3.16$. Similarly, when predicting $\MH$ using the $w_s$ from 10383--10413 $\AA$, the within-domain performance reaches $R^2_{\mathrm{syn}} = 0.99$ and $R^2_{\mathrm{obs}} = 0.78$, while the cross-domain prediction yields $R^2 = -6.32$.

This degradation cannot be attributed to the insufficient capacity of the model or to the limitations of the regression task itself. As illustrated in Fig.~\ref{fig:upperBound}, the internal feature importance differs between synthetic and observed spectra, indicating that the models learn domain-dependent representations even when operating on identical spectral regions. This confirms that the learned representations do not generalize across domains. These results demonstrate that standard supervised training is insufficient for bridging the gap between synthetic and observed spectra, thereby motivating the need for domain-adaptation strategies.

%****************************************************
\begin{figure}[t] 
    \centering
    
    \includegraphics[width=\linewidth]{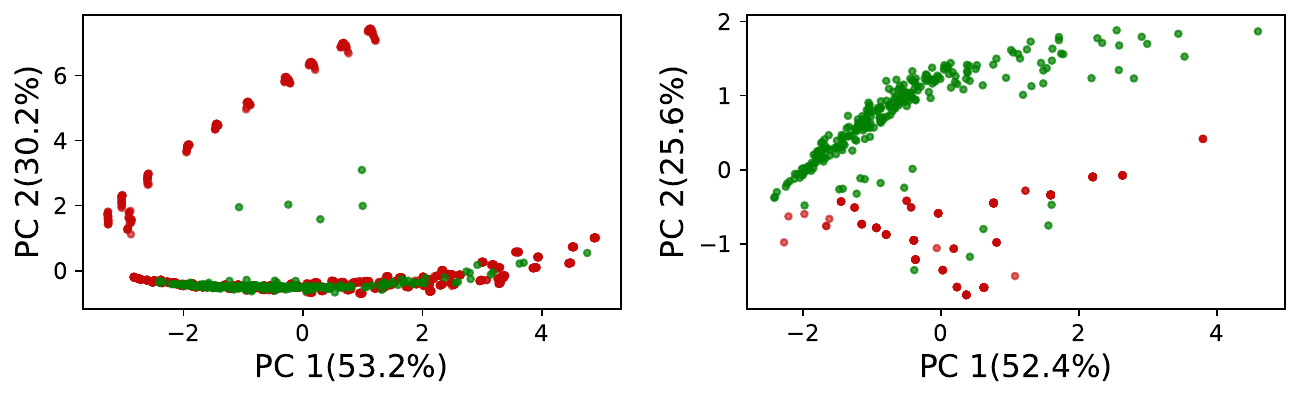}
    
    \vspace{0.2em}

    \includegraphics[width=\linewidth]{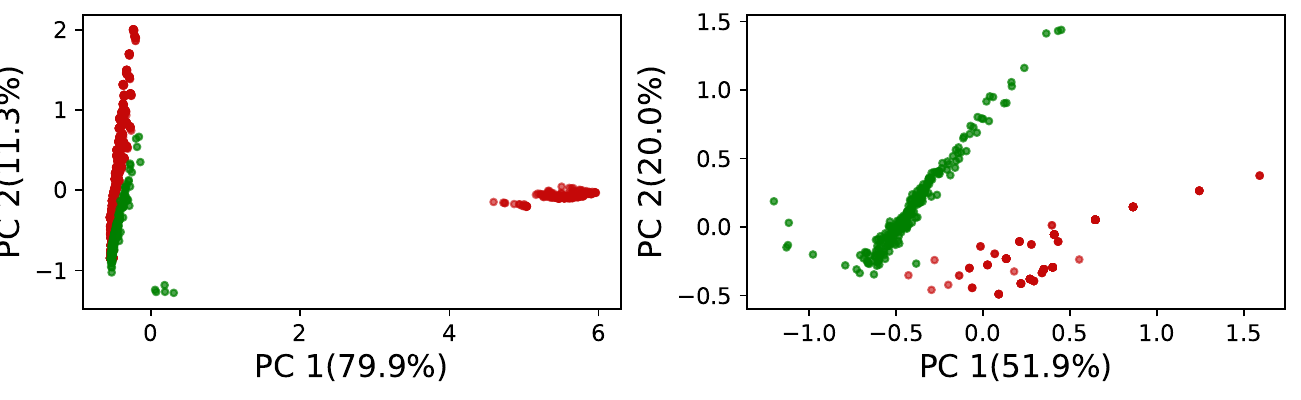}

    \caption{PCA of observed (green circles) vs. synthetic (red circles) domains. Top panels: 7662--7672 ~\AA{}; Bottom panels: 10383--10413~\AA{}. The left panels show the full (global) dataset comparison. The right panels show spectra matched by stellar parameters.}
    \label{fig:PCA_ALL}
\end{figure}

\begin{figure}[t] 
    \centering
    \includegraphics[width=\linewidth]{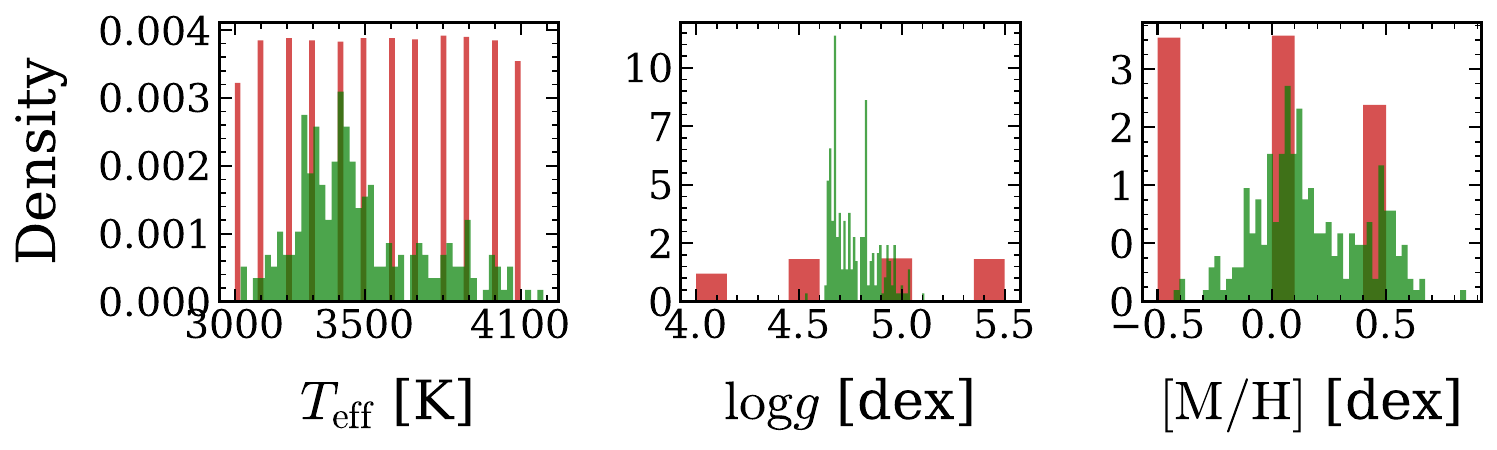}
    \caption{
    Distributions of the synthetic grid (red) and parameter distributions of the observed sample (green).}
    \label{fig:KS_all}
\end{figure}

To identify the origin of the transfer failure, the variance of synthetic and observed spectra is analyzed using Principal Component Analysis (PCA). The variables for this analysis are formed by arranging the flux values of all the stars into a vector for each wavelength $w_s$ separately for the observed and synthetic datasets. The first two principal components (PC1 and PC2), which together capture approximately 70–80\% of the total variance, are used to visualize the data. The comparison is done for $w_s = 7662-7672$~\AA{} (top panels) and $w_s = 10383 -10413$~\AA{} (bottom panels) of Fig \ref{fig:PCA_ALL}.  It may be observed that the synthetic data exhibits a pronounced bimodal nature in the projection space which is significantly less for the observed data. This may be attributed to the larger range of the sampling grid for the synthetic dataset as evident from Fig. \ref{fig:KS_all}.

We attempt to work around this issue by adopting a slightly modified approach. Rather than using the full synthetic grid, each observed spectrum is paired with its nearest synthetic match in stellar parameter space, restricting the synthetic sample to spectra with parameter values comparable to those actually populated by the observed dataset. Flux vectors are constructed from this matched subset as before, and PC1 and PC2 are recomputed for visualization. In this case, the two domains separate clearly in PCA space, with little to no overlap.

Considering that the stellar parameter space of the observed M dwarf sample is largely covered by the synthetic grid used (Fig~\ref{fig:KS_all}), this indicates that the two domains cover similar stellar parameters. However, the corresponding spectral representations still differ across domains. This suggests that even stars with similar stellar parameters can exhibit significant differences in their spectral representation.
This indicates domain shift during mapping from stellar parameters to spectral features, thereby explaining direct cross-domain generalization failure and motivating the use of domain adaptation techniques.

\subsection{Domain Adversarial Neural Network: Architecture}

\begin{figure*}
    \centering
    \includegraphics[width=\textwidth]{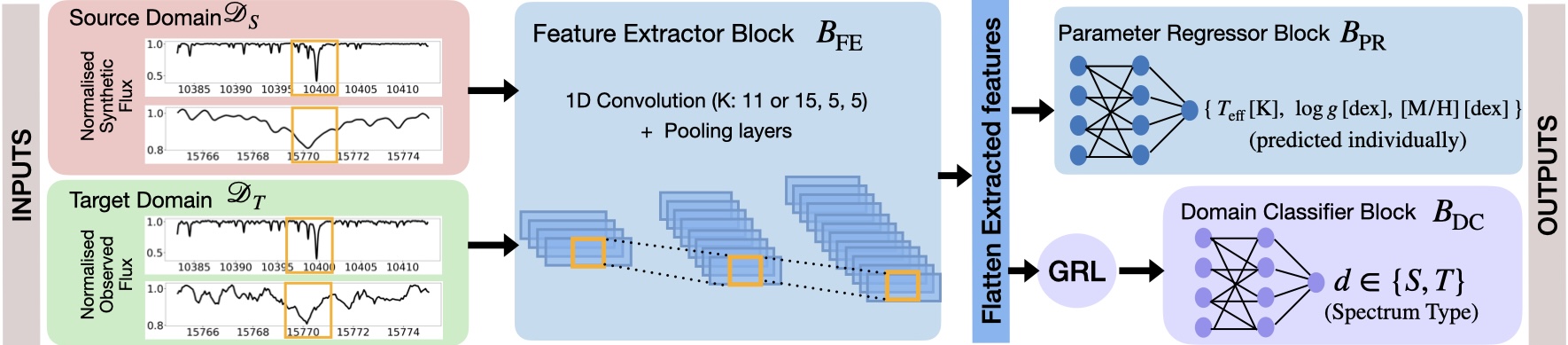} 
    \caption{Architecture of the Domain-Adversarial Neural Network (DANN), showing the feature extractor ($B_{FE}$), parameter regressor ($B_{PR}$), and domain classifier ($B_{DC}$) connected via a gradient reversal layer (GRL). $B_{FE}$ and $B_{PR}$ form the network backbone. }
    \label{fig:DANN_archi}
\end{figure*}

To address cross-domain regression, we employ a Domain Adversarial Neural Network (DANN), specifically designed for scenarios where the training and test data originate from different domains. The architecture adopted is based on the Street-View House Number (SVHN) model \citep{DANN}, modified to operate on one-dimensional spectral data rather than two-dimensional images. The architecture consists of three main components:

\begin{itemize}

\item \text{Feature Extractor Block ($B_{\mathrm{FE}}$):} A one-dimensional CNN with three convolutional layers is used to capture local spectral absorption features from the input. The layers have 64, 128, and 256 channels. The first two layers is followed by max-pooling to retain prominent features. Several kernel sizes ($k = 5, 11, 15, 21, 25, 31$) are evaluated to determine the receptive field. Small kernels tend to overfit noise. Large kernels over-smooth the spectra and suppress narrow absorption features. Kernels of sizes $k = 11$ and $k = 15$ produce similar activation patterns, indicating comparable coverage of spectral features.

\item \text{Parameter Regressor Block ($B_{\mathrm{PR}}$):}
The parameter regressor is a multi-layer perceptron (MLP) that maps the extracted features to the predicted stellar parameter. The block includes fully connected layers with dimensions 2028 and 1024, followed by the final regression output. Dropout layers with probability $p = 0.2$ are applied to each layer for regularization.

\item \text{Domain Classifier Block ($B_{\mathrm{DC}}$):}
The domain classifier is a binary MLP trained to distinguish between source (synthetic) and target (observed) domains. This block consists of two fully connected hidden layers of sizes $1024$ and $128$, each followed by ReLU activation and dropout ($p = 0.7$ and $0.5$, respectively. It operates through a Gradient Reversal Layer (GRL), which inverts the gradient signal during backpropagation to promote $B_{\mathrm{FE}}$ to learn domain-invariant representations. The capacity of this classifier is designed to be sufficient to detect domain discrepancies and to provide informative gradients without suppressing task-relevant features.

\end{itemize}

%****************************************************
\subsection{Problem Formulation}

We formulate spectral analysis as a domain-adaptation regression problem. Let $\mathcal{X}$ denote the space of  flux vectors, with $x \in \mathcal{X}$, $x = [f_{\lambda_1}, f_{\lambda_2}, \dots, f_{\lambda_L}]^T$, representing an input spectrum within a selected $w_s$.  The vector dimension of $x$ is identical across all the input spectra. The output space is defined as $\mathcal{Y} \subset \mathbb{R}$ and represents a single stellar parameter. Here, $y \in \mathcal{Y}$ corresponds to either $\teff$ in K ($y \in [3000, 4100]$), $\log g$ in dex ($y \in [4.0, 5.5]$), or $\MH$ in dex ($y \in [-0.5, +0.5]$). The data domains are defined as follows:
\begin{itemize}
    \item  Source domain ($\mathcal{D}_S$): The source domain corresponds to the synthetic spectra. It is defined as 
     $\mathcal{D}_S = \{(x_i^s, y_i^s)\}_{i=1}^{n_s}$, where $y_i^s \in \mathcal{Y}$. Here $n_S = 2580 $ in our case as previously mentioned in Section \ref{sec:SyntheticData}.
     
    \item Target Domain ($\mathcal{D}_T$): The target domain corresponds to the observed spectra. It is defined as $\mathcal{D}_T = \{x_j^t\}_{j=1}^{n_t}$. During training, the stellar parameters $y_i^t \in \mathcal{Y}$ are not used. They are reserved for testing only. Here $n_t = 244 $ in our case as previously mentioned in Section \ref{sec:ObsData}. This target data is processed by  $B_{FE}$ and $B_{DC}$ only. At any point during the training none of the observed labels are used by $B_{PR}$.
\end{itemize}

Mathematically, the objective is defined as $h: \mathcal{X} \to \mathcal{Y}$ that minimizes the error on the target domain $\mathcal{D}_T$, and the objective of $B_{DC}$ is to classify the domains $d \in \{S, T\}$. We used unsupervised Domain adaptation, so an adversarial component is used to learn $B_{FE}$. This extractor maps inputs to a latent space $\mathcal{F}$ such that the $B_{DC}$ cannot discriminate between the domains. This ensures that the learned representations are domain-invariant. As a result,  the $B_{PR}$ estimates the stellar parameter $y$ across both synthetic and observed spectra. As formulated by \cite{DANN}, our objective is also to find a saddle point where  $B_{FE}$ and $B_{PR}$ try to minimize the regression loss while $B_{DC} $ simultaneously attempts to maximize the domain classifier's error, a minmax game. The total loss is given by:

\begin{equation}
\begin{aligned}
\mathcal{L}(\Theta_{B_{FE}}, \Theta_{B_{PR}}, \Theta_{B_{DC}}) = {} & \mathcal{L}_{PR}(\Theta_{B_{FE}}, \Theta_{B_{PR}}) \\
& - \alpha \mathcal{L}_{DC}(\Theta_{B_{FE}}, \Theta_{B_{DC}})
\end{aligned}
\end{equation}

\noindent where $\mathcal{L}_{PR}$ is the Mean Squared Error (MSE) on the synthetic source data, $\mathcal{L}_{DC}$ is the Negative Log Likelihood loss for domain classification, $\Theta$ are parameters of the respective blocks, and $\alpha$ is the gradient reversal adaptation parameter. The regression loss $\mathcal{L}_{PR}$ uses only synthetic labels. For $\mathcal{L}_{DC}$, the synthetic and observed spectra are treated solely as categorical domain classes. Thus, the observed spectra act purely as unlabeled flux vectors. The value of $\alpha$ was scanned over $0.001 < \alpha < 1 $ for each candidate window. For window combinations, $\alpha$ was not re-optimized. We adopted the value that most frequently performed best across the individual searches.

\begin{figure}[ht!]
\renewcommand{\figurename}{Algorithm}  
\renewcommand{\thefigure}{1}           
\renewcommand{\theHfigure}{alg.1}     
\addtocounter{figure}{-1}             
\hrule\smallskip
\caption{DANN Training for Stellar Parameter Estimation}
\label{alg:dann_spectra}
\smallskip\hrule\smallskip
\begin{algorithmic}[1]
\State \textbf{Input:} Source $\mathcal{D}_S$, Target $\mathcal{D}_T$, $\alpha_{\max}$, $\eta$
\State \textbf{Initialize:} $\Theta_{B_{FE}}, \Theta_{B_{PR}}$ with $\eta$; $\Theta_{B_{DC}}$ with $0.1\eta$
\For{epoch $t = 1$ to $90$}
    \State $p \gets (t-5)/(90/2)$
    \State \textbf{Step 1: Alpha Annealing}
    \If{$t \leq 5$ or $R^2_{\mathrm{syn}} < 0$}  \State $\alpha(t) \gets 0$
    \Else \State $\alpha(t) \gets \alpha_{\max}\cdot\left(\dfrac{2}{1+\exp(-10\cdot p)} - 1\right)$    \EndIf
    \For{batch $(x_s,y_s)\in\mathcal{D}_S$, $x_t\in\mathcal{D}_T$}
        \State $\mathcal{B}_{D} \gets \{(x_s,0),(x_t,1)\}$ \Comment{Construct domain batch}
        \State $Acc_{\mathrm{dom}} \gets \text{evaluate } B_{DC} \text{ accuracy on }  {B}_{D}$
        \State \textbf{Step 2: Feedback for $\alpha_{\mathrm{final}}$}
        \If{$Acc_{\mathrm{dom}} > 0.70$}
            \State $\alpha_{\mathrm{final}} \gets 0.05\cdot\alpha(t)$
        \Else  \State $\alpha_{\mathrm{final}} \gets \alpha(t)$  \EndIf
        \State \textbf{Step 3: Loss Computation}
        \State $\mathcal{L}_{PR} \gets \mathcal{L}_{PR}(\Theta_{B_{FE}}, \Theta_{B_{PR}})$
        \State $\mathcal{L}_{DC} \gets \mathcal{L}_{DC}(\Theta_{B_{FE}}, \Theta_{B_{DC}})$
        \State $\mathcal{L}_{\mathrm{total}} \gets \mathcal{L}_{PR} - \alpha_{\mathrm{final}} \mathcal{L}_{DC}$
        \State \textbf{Update:}
        \State Backpropagation of $\mathcal{L}_{\mathrm{total}}$ and updation of  $\{\Theta_{B_{FE}}, \Theta_{B_{PR}}, \Theta_{B_{DC}}\}$
    \EndFor  \EndFor
\end{algorithmic}
\smallskip\hrule
\end{figure}
%****************************************************

\begin{figure*}[t]
    \centering
    \begin{minipage}[t]{0.48\linewidth}
        \centering
        \includegraphics[width=\linewidth]{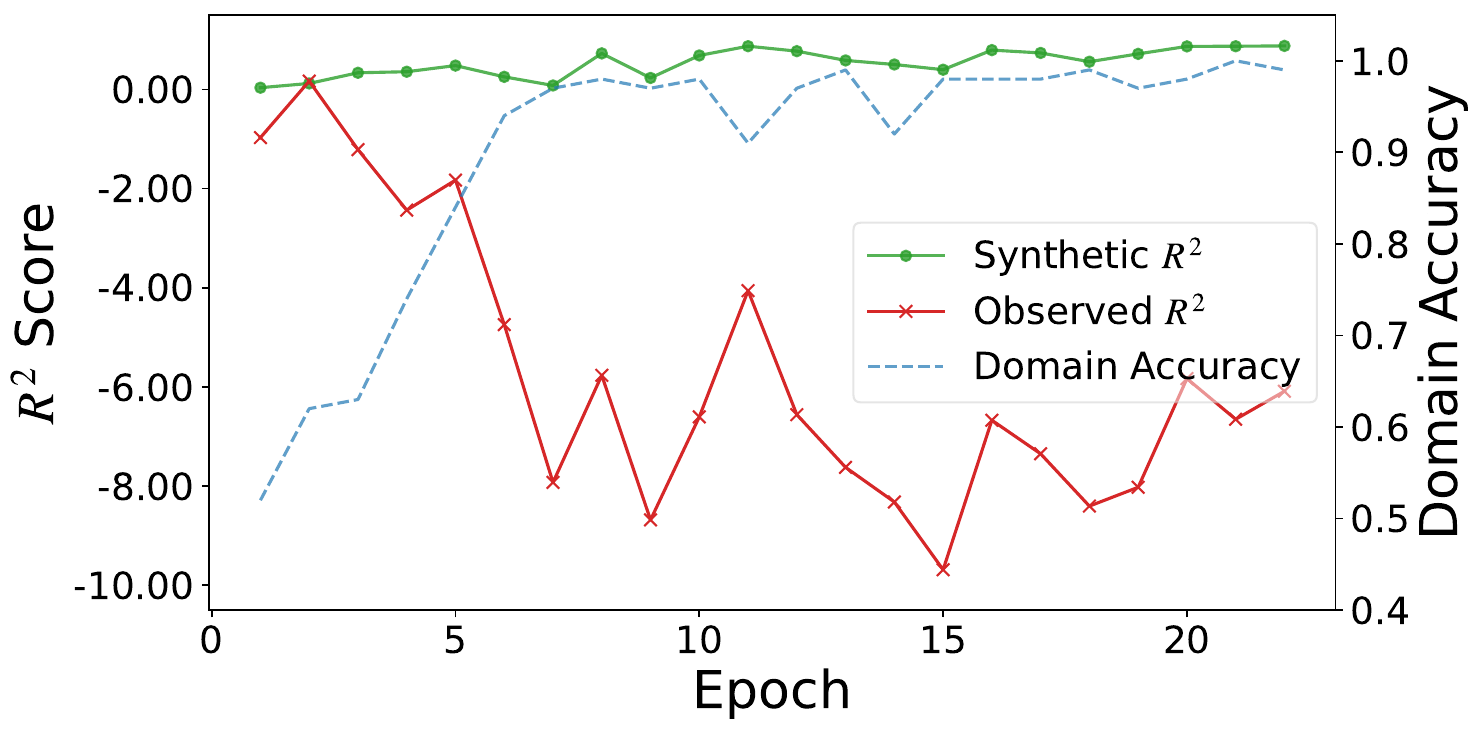}
    \end{minipage}
    \hfill
    \begin{minipage}[t]{0.48\linewidth}
        \centering
        \includegraphics[width=\linewidth]{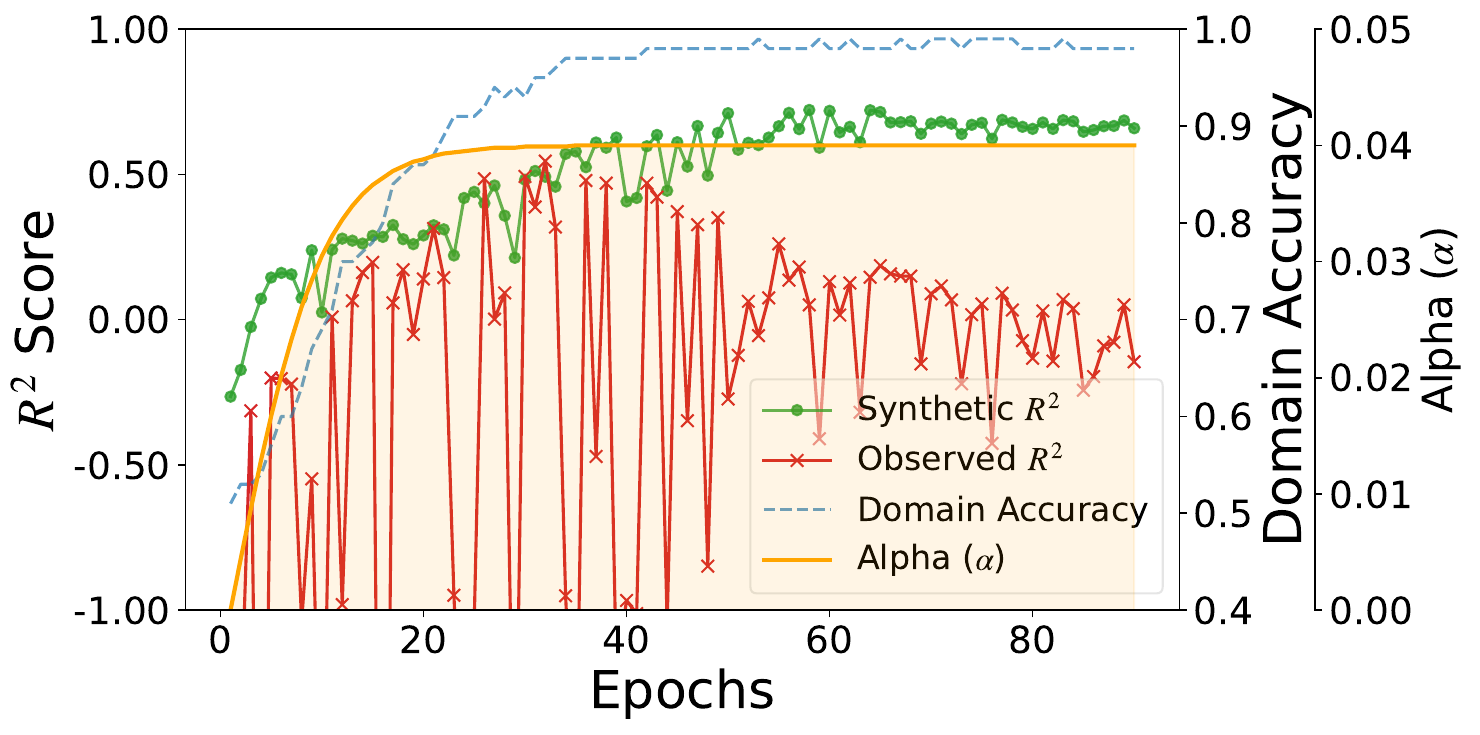}
    \end{minipage}
    \vspace{2pt}
    \begin{minipage}[t]{0.48\linewidth}
        \centering
        \includegraphics[width=\linewidth]{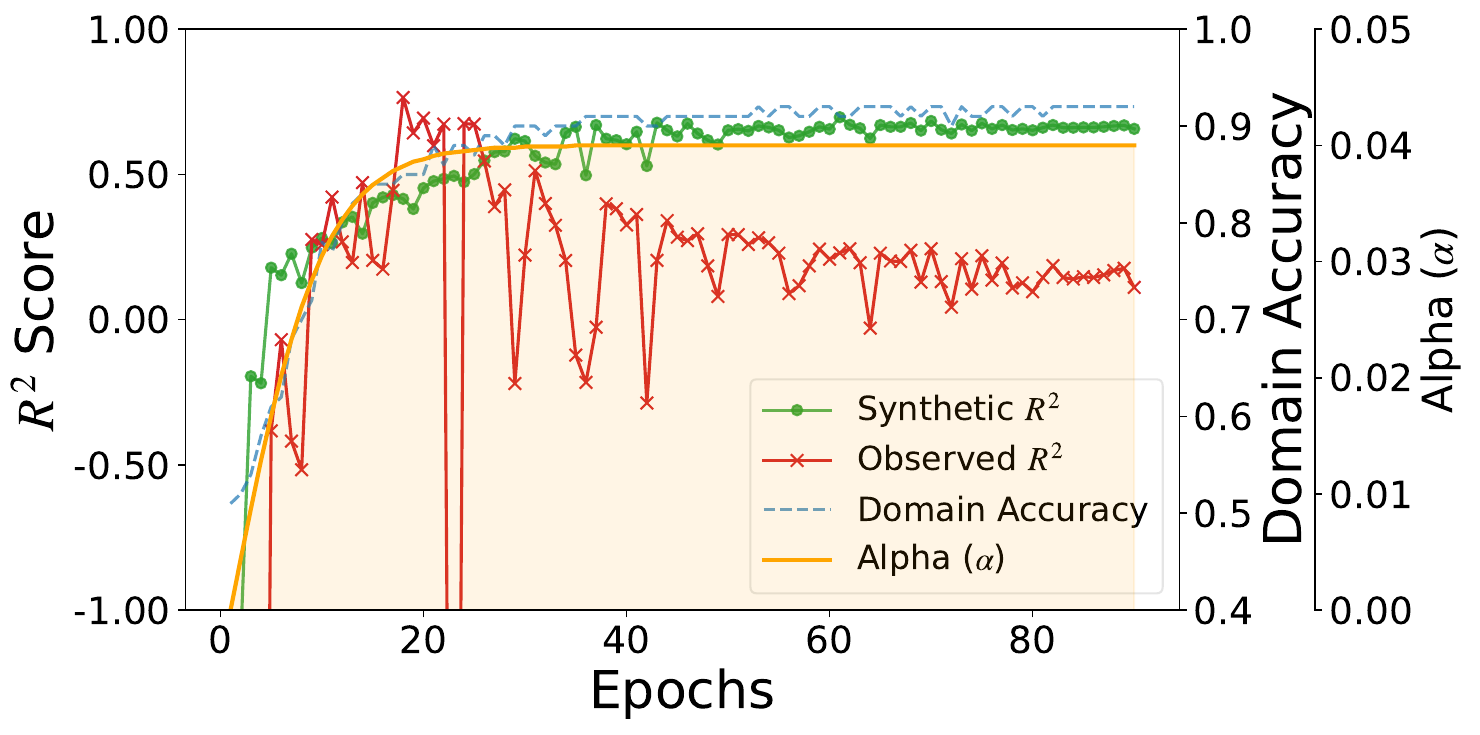}
    \end{minipage}
    \hfill
    \begin{minipage}[t]{0.48\linewidth}
        \centering
        \includegraphics[width=\linewidth]{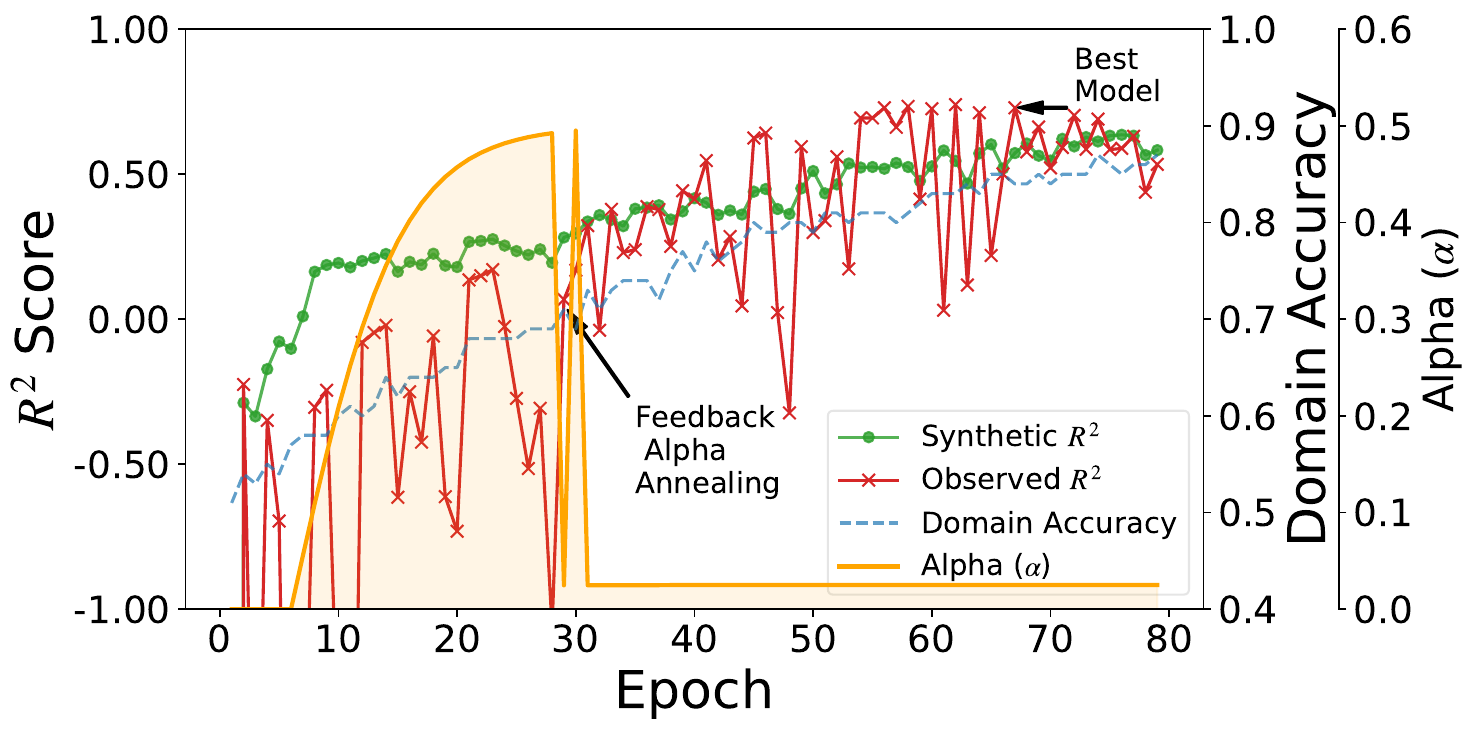}
    \end{minipage}
    \caption{Ablation study of training dynamics and domain alignment: baseline without a discriminator (top left), original DANN (top right), DANN with TTUR (bottom left), and DANN with TTUR plus feedback $\alpha$ annealing (bottom right).}
    \label{fig:DANN_Ablation_Study}
\end{figure*}
%****************************************************

\subsection{Training Stabilization Strategy}
\label{sec:TrainingStabilizationStrategy}

The stability of domain adversarial training depends on two factors - firstly, how the target domain spectra are presented to the network, and second, how the adversarial objective is optimized. We therefore control these two aspects separately. Initially the number of observed wavelength grids paired with each synthetic spectrum is limited to avoid excessive redundancy. We then stabilize the adversarial optimization through relative learning rates among network components and feedback regulation of the adversarial weight.

Interpolating each synthetic spectrum onto the VIS and NIR wavelength grids of all 244 observed stars independently yields $\sim 63000$ spectra. This results in a source-to-target ratio of $\sim 258{:}1$. At this ratio, domain accuracy reached $\approx 100\%$ almost immediately. This makes the domains trivially separable and causing the adversarial gradient to vanish before any meaningful alignment could occur. This effect is most harmful for $\log g$ and [M/H]. We therefore reduced the number, $n$, of observed wavelength grids randomly paired with each synthetic spectrum. This was evaluated for $n=5, 10, 20, 30$.

For $\log g$ and [M/H] with $n=5$, training stopped early in every configuration. None of the runs achieved $R_{\mathrm{obs}}^2 > 0$. For $n=10$, the models reached an early period of stability ($R_{\mathrm{obs}}^2 > 0$ between epochs 30--50) before collapsing to $R_{\mathrm{obs}}^2 < 0$ by epoch $\sim 65$. The choice $n=20$ produced stable convergence across the largest number of configurations. Finally $n=30$ gave no further improvement and was less stable in some runs. $T_{\mathrm{eff}}$ was comparatively insensitive to $n$. All runs converged to $R_{\mathrm{obs}}^2 > 0$, though it was observed that $n=20$ still gave the highest and most consistent $R_{\mathrm{obs}}^2$. We therefore adopt $n=20$ for all subsequent experiments.

The intrinsic instability of adversarial optimization is independent of the number of target domain grids. Starting with a baseline regression using $B_{FE}$ and $B_{PR}$ with $\alpha = 0$. From Fig.~\ref{fig:DANN_Ablation_Study} (top left panel), we observe that the model improves its performance in the synthetic domain ($R_{syn}^2 > 0.9$) as it trains, but fails to generalize to the observed domain ($R_{obs}^2 < 0$). This further underscores the extent of the domain shift and the need for domain adaptation, as discussed earlier. Incorporating a domain discriminator (standard DANN) partially improves target-domain performance, but does not eliminate the occurrence of frequent collapse $R_{obs}^2 < 0$ (see top left right of Fig.~\ref{fig:DANN_Ablation_Study}). 
To address the above, we adopt a modified Two-Time-Scale Update Rule, \citep[TTUR;][]{heusel2017gans}, assigning learning rates $\eta$, $0.1\eta$, and a decaying schedule to $B_{FE}$, $B_{DC}$, and $B_{PR}$, respectively. This slows discriminator convergence and improves stability (Fig.~\ref{fig:DANN_Ablation_Study} bottom left panel). However, variability persists as the $B_{DC}$ achieves. ($Acc_{\mathrm{dom}} \approx 1$) in $<10$ epochs, leading to saturation and vanishing gradients. As a result $B_{FE}$ does not get useful information from $B_{DC}$

 We introduce the crucial step of Feedback $\alpha$ Annealing. In this approach, $B_{DC}$ accuracy is monitored in real-time and attenuates adversarial weight ($\alpha$) by 95\% whenever $B_{DC}$ accuracy exceeds a $70\%$ threshold. To further complicate the discriminator's task, random Gaussian noise is added to synthetic spectra. This serves as a regularization technique, forcing the model to learn robust spectral features and leading to more stable convergence, as shown in Fig.~\ref{fig:DANN_Ablation_Study} (bottom-right panel). The procedure is described in Algorithm \ref{alg:dann_spectra}. These results show that stable adversarial training in spectral regression requires slower discriminator learning and explicit control of discriminator confidence through feedback-driven regulation of the adversarial objective. These trends are quantitatively reflected in Table \ref{tab:ablation}.

%****************************************************
\begin{table}[htbp]
\centering
\caption{Ablation study of domain adaptation configurations, comparing the predictive performance ($R^2$) for $\log g$ as a representative case of stellar parameter inference.} 
\label{tab:ablation}
\begin{tabularx}{\columnwidth}{l c c}
\hline
\text{Configuration} & \textbf{$R^2_{\mathrm{syn}}$} & \textbf{$R^2_{\mathrm{obs}}$} \\ \hline
Baseline (Fig.~\ref{fig:DANN_Ablation_Study}, top left) & $>0.90$ & $<0$ \\
Standard DANN (top right) & $0.65$ & $0.15$ \\
DANN + TTUR (bottom left) & $0.72$ & $0.25$ \\
DANN + TTUR  & $0.55$ & $0.67$ \\
+ Feedback $\alpha$ (bottom right) & &\\ \hline
\end{tabularx}
\end{table}
%****************************************************

%****************************************************
\section{Results and Discussion}
\label{sec:results}

The evaluation protocol for our analysis in this study is transductive for the 244 stars. The observed spectra used for domain alignment are the same spectra on which the NN is later evaluated. This is the standard protocol in unsupervised domain adaptation \citep{DANN, Pan2010}. The trained model is evaluated against the stellar parameters reported by \cite{Passegger2019} (hereafter PG2019). These values are reserved for evaluation only. Our training labels come from the BT-Settl grid. The PG2019 values were rather obtained by fitting PHOENIX-ACES model spectra to the observed data. The comparison, therefore, tests the consistency between two independently defined parameter sets obtained from two different sets of model atmospheres. Nevertheless, both parameter sets depend on how well the model atmospheres represent observed M-dwarf spectra. We also compared our results with BG2023 and MB2024 with the same CARMENES samples. MB2024 follows a similar transductive setting. The same CARMENES spectra are used without labels during autoencoder-based domain alignment. They are then used for final parameter estimation. This allows a direct comparison between the two approaches.

We also assess the performance in a fully independent evaluation setting. For this, a strict train-test split is used. Of the 244 stars in our sample, only 199 were used for transductive evaluation. The remaining 45 stars are excluded  from both the regression and domain classification branches for final independent model testing. These 45 stars are specifically the ones that overlap with the PG2020 sample of 50 M dwarfs. This choice enables a direct comparison with PG2020. On the same test set of 45 stars, we also compare against MB2024 and BG2023 Table~\ref{tab:results}.

Table~\ref{tab:results} summarizes the results for the transductive and independent test sets for $\teff$, $\log g$, and $\MH$. The results are averaged over multiple training runs. The final models were selected from the stable convergence region. RMSE, Pearson correlation and mean difference were computed using this model. For the independent 45-star test set, the model selected on the 199-star transductive set was applied without further tuning. Table~\ref{tab:results} shows the best window combination from the grid search in Table~\ref{tab:combined_multirow}. The latter lists the correlation-screened windows that achieved positive $R^2_{\mathrm{obs}}$ with DANN.

\begin{figure*}
    \centering
    \includegraphics[width=\textwidth]{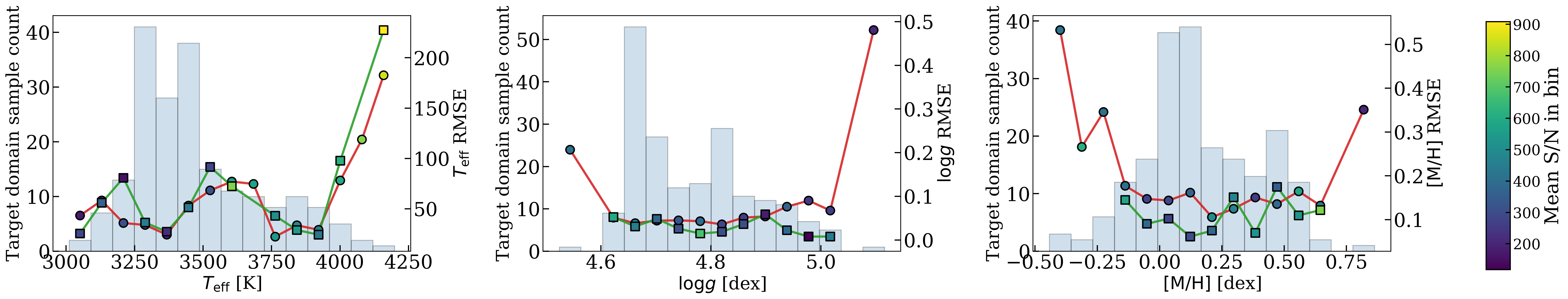} 
    \caption{Distribution of RMSE across the target-domain parameter spaces for $\teff$ (left), $\log g$ (center), and $\MH$ (right). Background histograms show the sample density for the 199 transductive test stars. The solid red line (circles) and  green line (squares) show RMSE for the transductive and independent test sets, respectively. Marker colors indicate the mean SNR in each bin.}
    \label{fig:SNR}
\end{figure*}

Overall, DANN shows good agreement with the reference stellar parameters. Across the three parameters, it gives low RMSE values and high Pearson correlations for both transductive sample and the independent test set. The mean differences are also close to zero, reflecting small systematic offsets. The DANN model yields RMSEs of 47.57 K, 0.06 dex, and 0.16 dex for $\teff$, $\log g$, and $\MH$, respectively, on the 244-star sample. The corresponding Pearson correlations are 0.98, 0.85 and 0.73, while the mean differences are -4.48 K, -0.004 dex and -0.001 dex. Similar agreement is seen on the independent test set also. Further, for the independent test set, RMSE is lowest in regions with high target-domain density. It increases toward the boundaries of the parameter space (Fig.~\ref{fig:SNR}). Errors are broadly flat across the well populated range, with sharp increases only at the sparsely sampled boundaries. The similar error trends between the 199-star and 45-star sets across the well sampled parameter range suggest that DANN does not overfit to the transductive spectra. Across the well sampled range, mean SNR does not track the error pattern, indicating that observational noise is not the primary driver of model performance. The following subsections provide a detailed discussion of each stellar parameter.

%****************************************************

%****************************************************

\begin{figure}[h]
    \centering
    \includegraphics[width=0.15\textwidth]{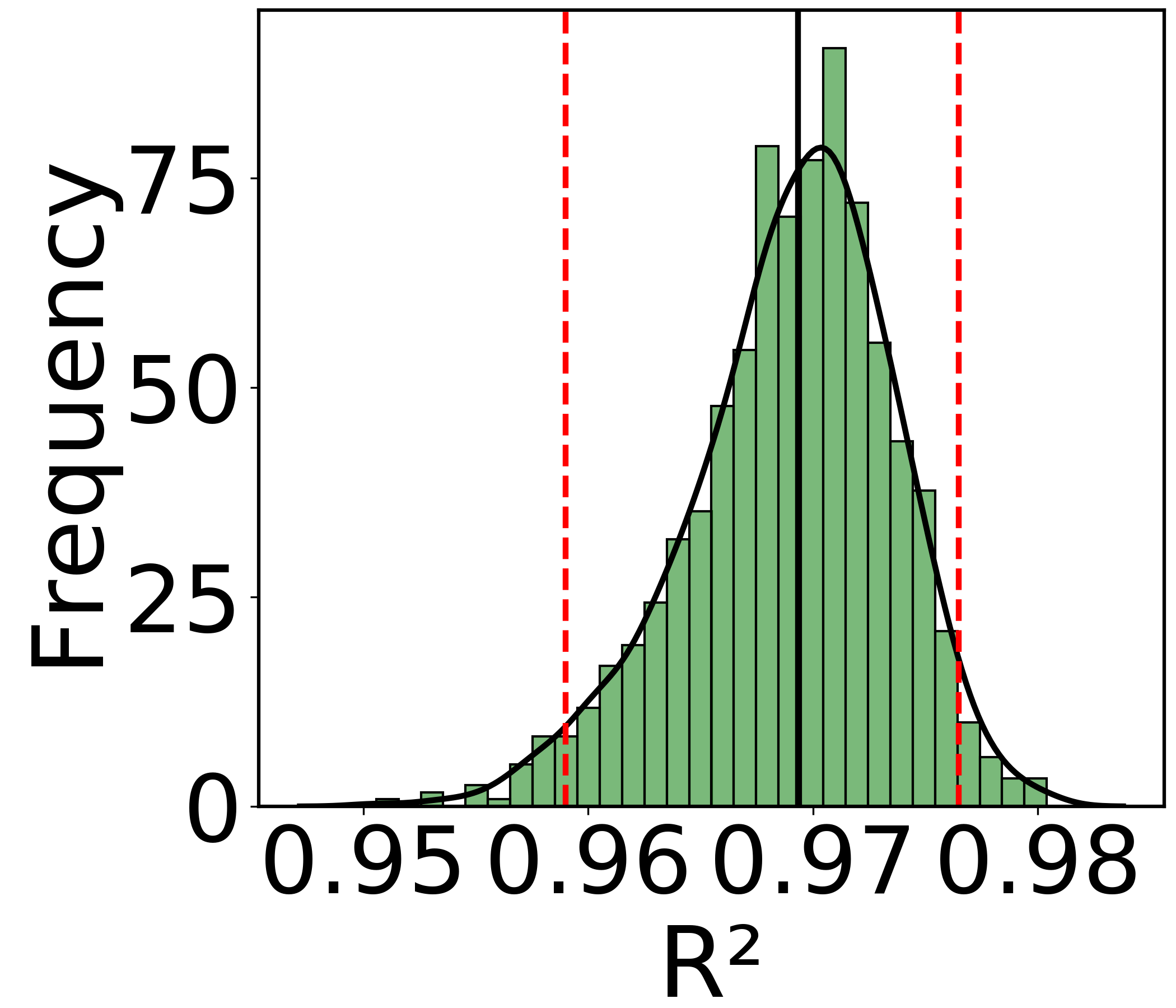}
    \hfill
    \includegraphics[width=0.15\textwidth]{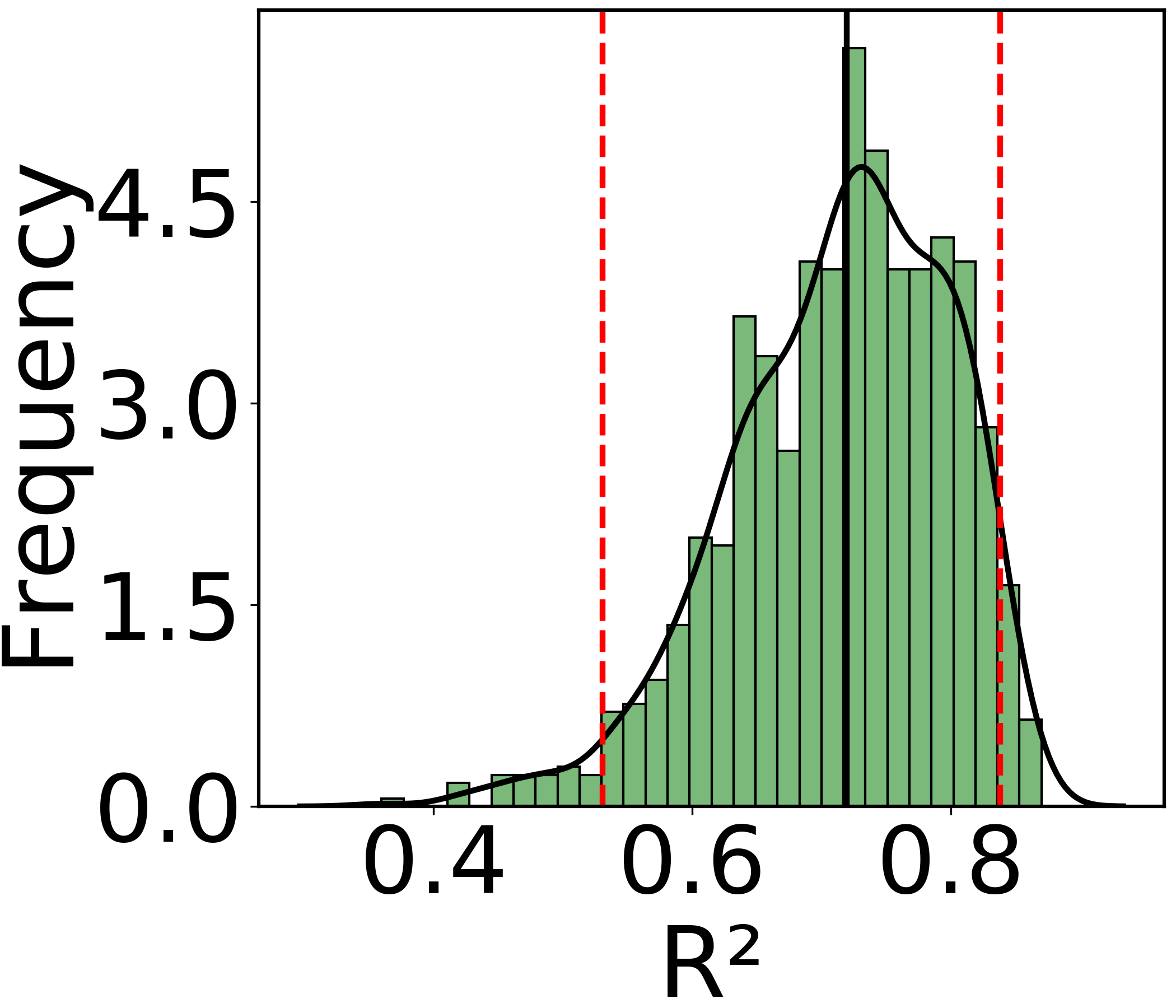}
    \hfill
    \includegraphics[width=0.15\textwidth]{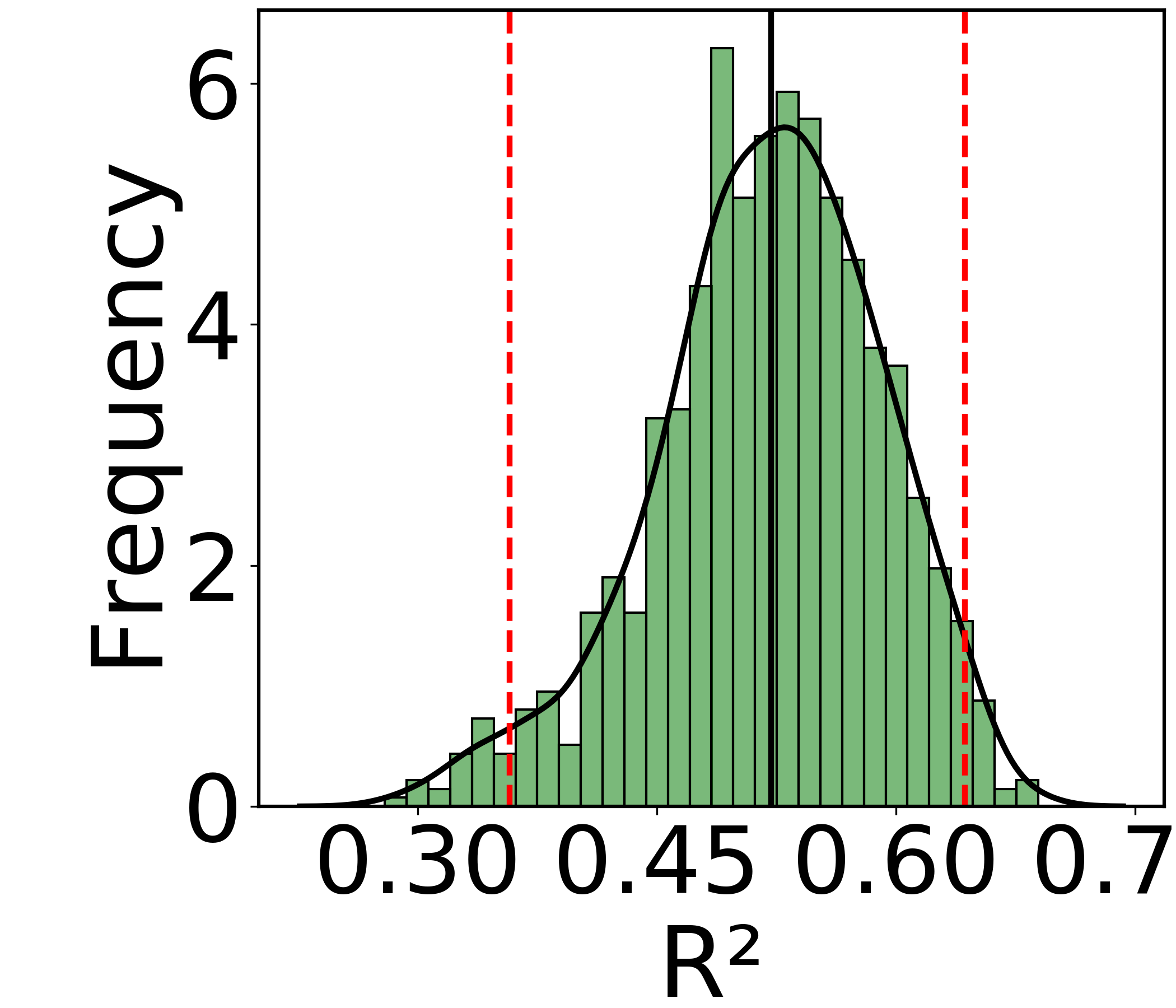}
    \caption{Bootstrapped $95\%$ confidence intervals of $R^2$ for DANN predictions across the best $w_s$ for $\teff$ (left panel), $\logg$  (middle panel), and $\MH$ (right panel).}
    \label{fig:CI_three_results}
\end{figure}
%**************************************

%**************************************************
\begin{figure}[t] 
    \centering
    
    \includegraphics[width=0.48\linewidth]{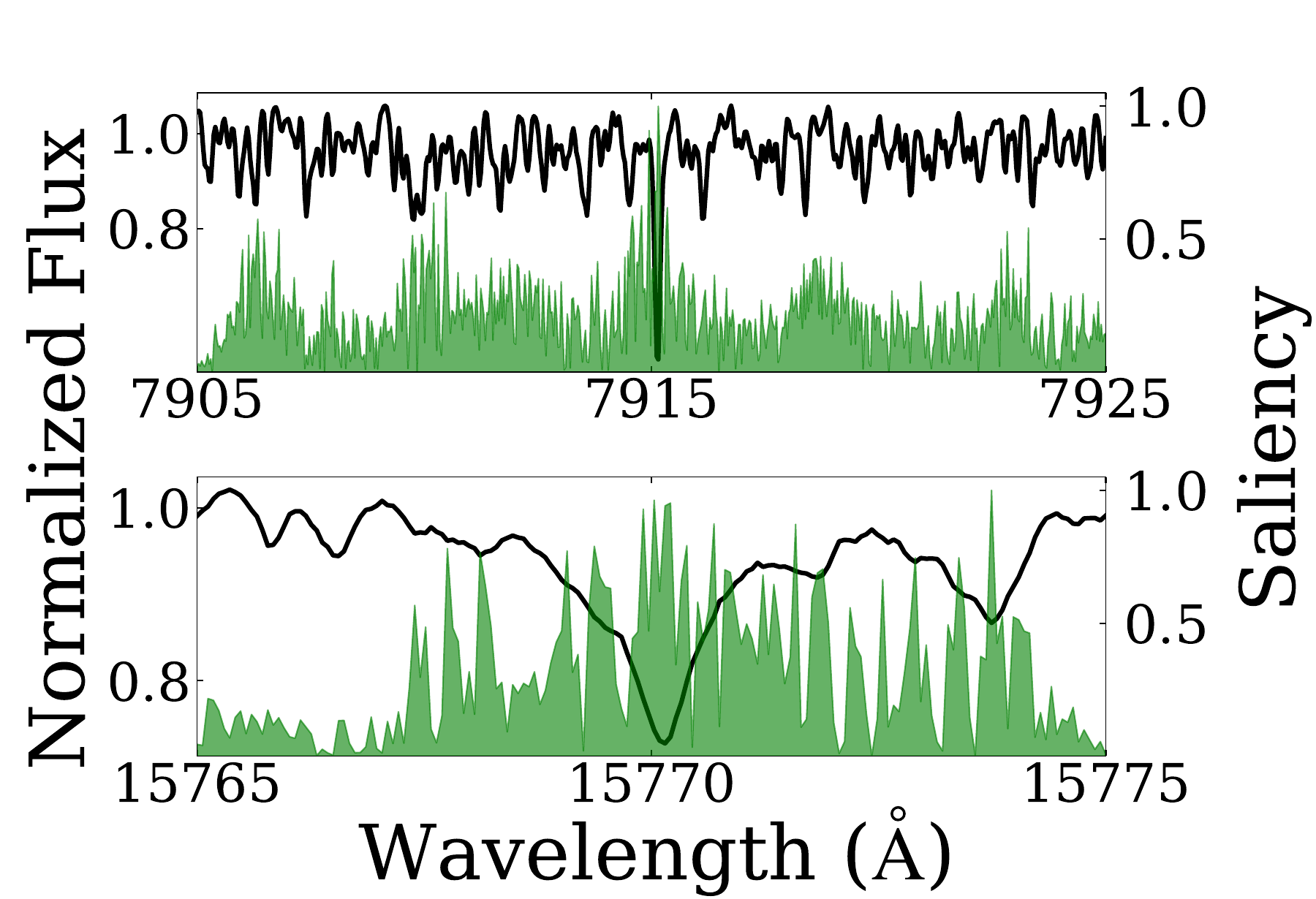}
    \hfill
    \includegraphics[width=0.48\linewidth]{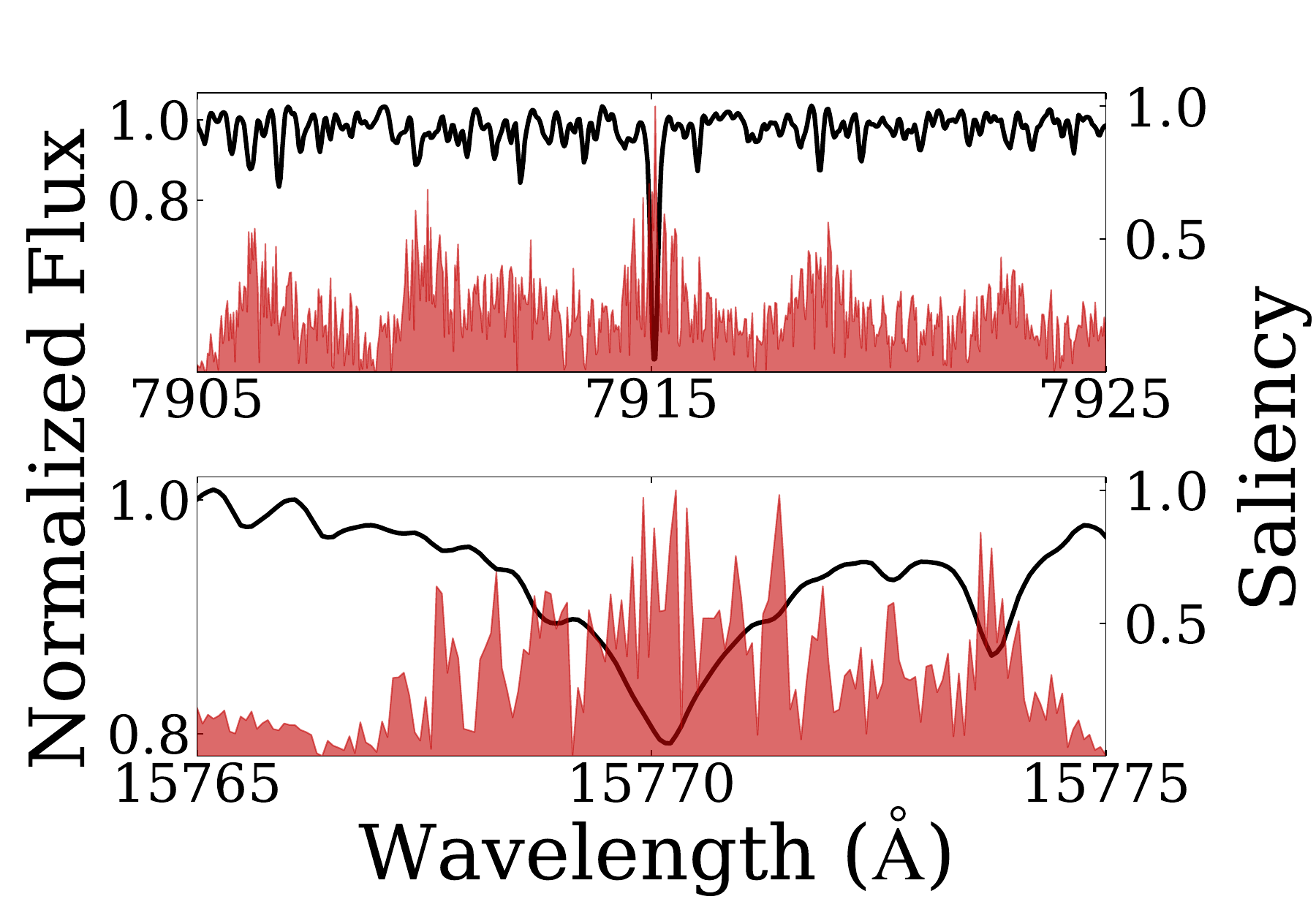}
    
    \vspace{0.2em} 
    \includegraphics[width=0.48\linewidth]{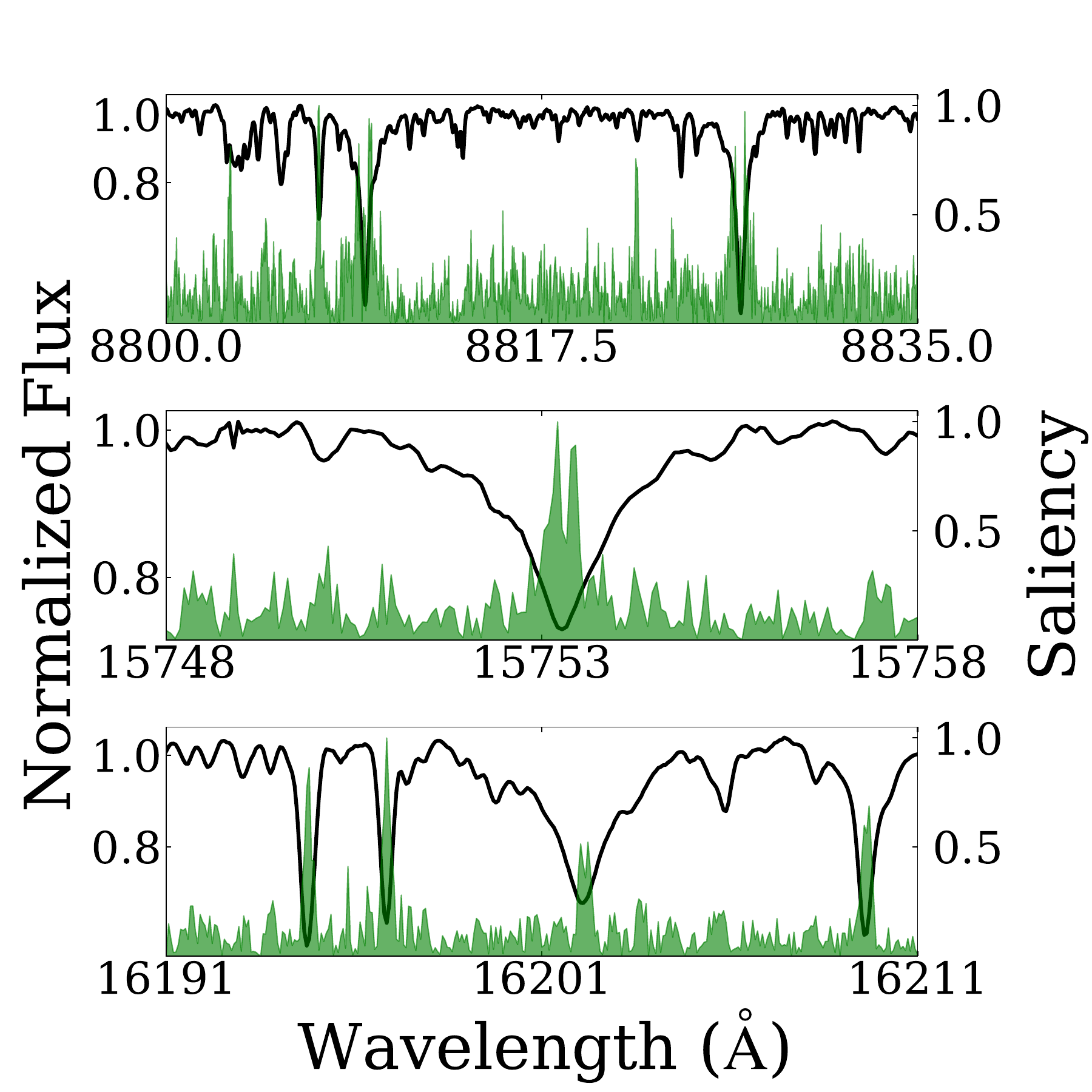}
    \hfill
    \includegraphics[width=0.48\linewidth]{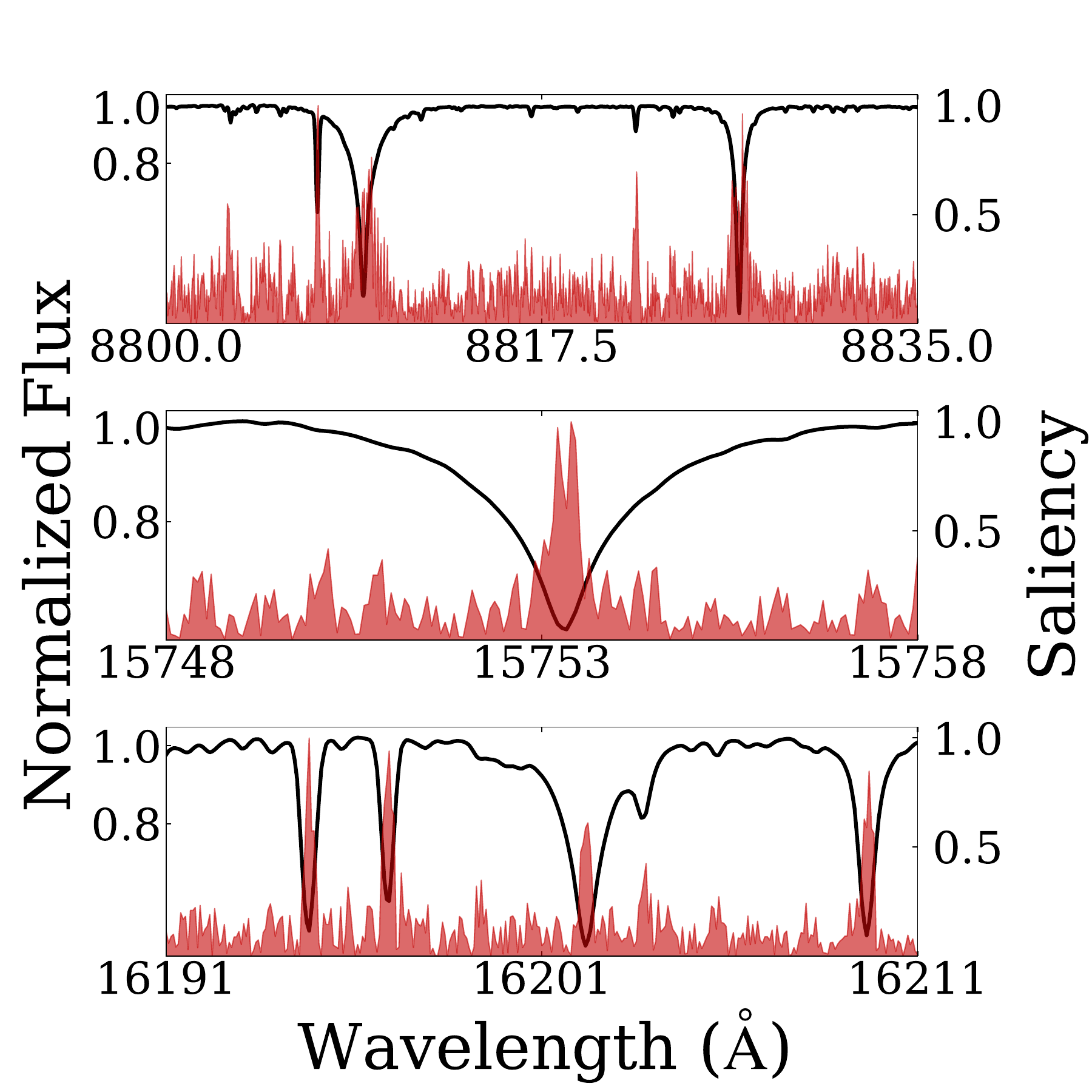}
    
    \vspace{0.2em}

    \includegraphics[width=0.48\linewidth]{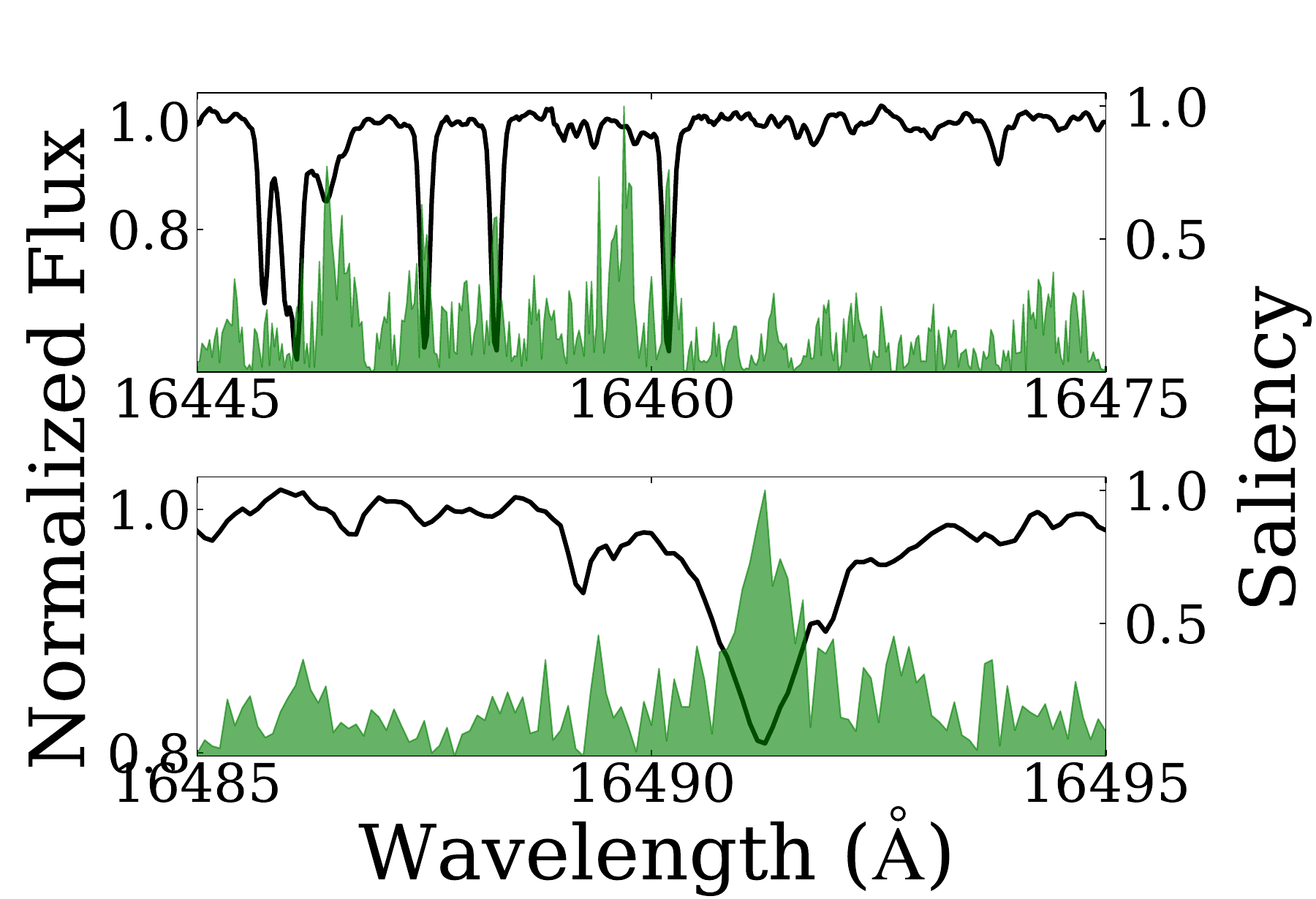}
    \hfill
    \includegraphics[width=0.48\linewidth]{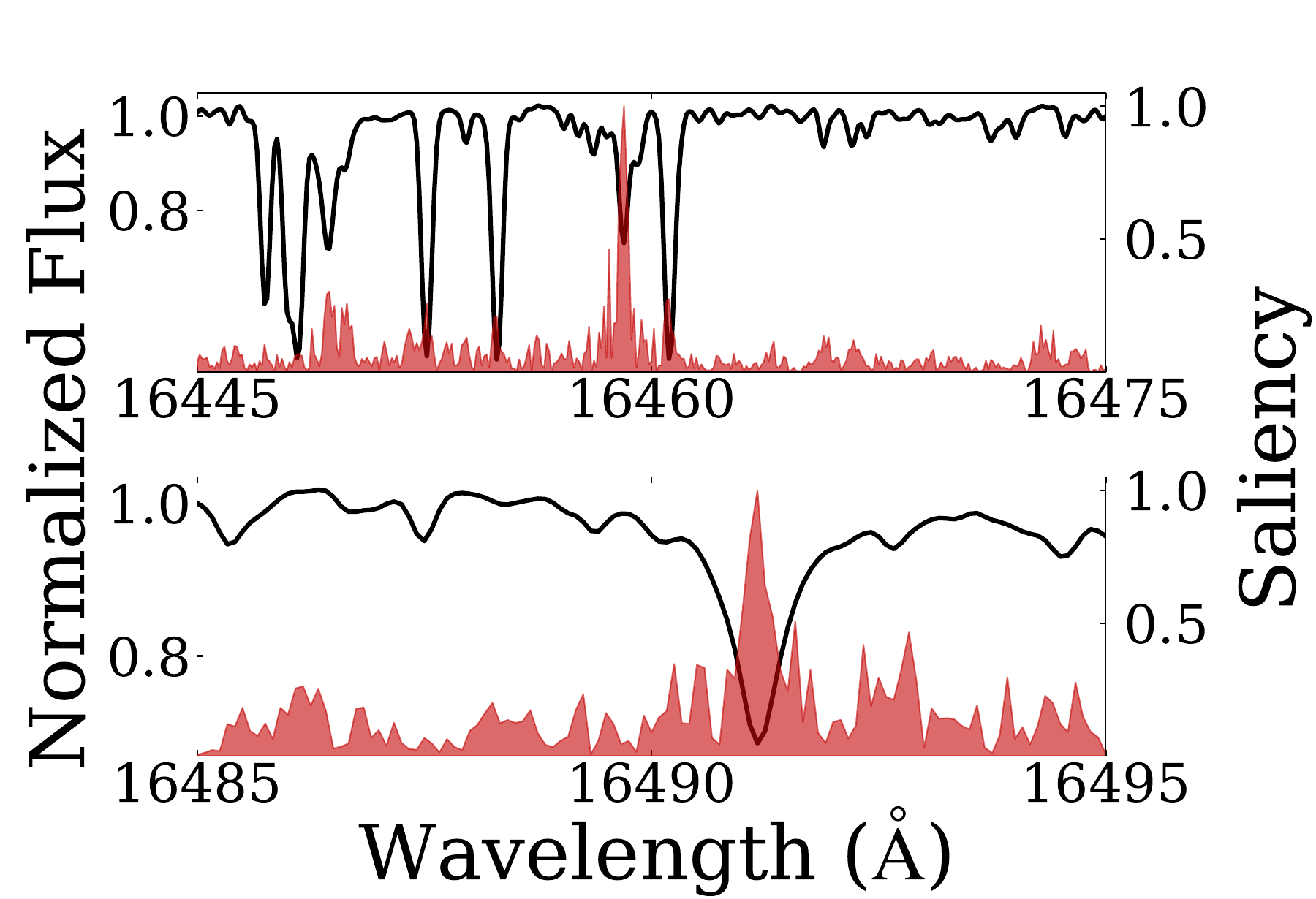}

    \caption{Saliency map comparisons between observed (left) and synthetic (right) spectra for  
    $T_{\mathrm{eff}}$ (top panels), $\log g$ (middle panels) and $\MH$ (bottom panels). Here, the shaded regions represent relative wavelength contributions to the DANN prediction. 
    }
    \label{fig:combined_saliency}
\end{figure}

%**************************************

\begin{table*}[t]
\centering
\caption{Performance comparison against the stellar parameters reported by PG2019 for the CARMENES sample, showing improved DANN agreement with PG2019 using parameter-specific spectral windows. All metrics are computed with respect to the PG2019 reference values.}
\label{tab:results}

\renewcommand{\arraystretch}{1.1}
\setlength{\tabcolsep}{15pt}

\begin{tabular}{@{}ll|ccc|ccc@{}}
\hline
\multirow{2}{*}{\textbf{Metric}} &
\multirow{2}{*}{\textbf{Model}} &
\multicolumn{3}{c|}{\textbf{244 Stars (Transductive Evaluation)}} &
\multicolumn{3}{c}{\textbf{45 Stars (Independent Evaluation)}} \\

\cline{3-5} \cline{6-8}

&&
$T_{\rm eff}$ (K) & $\log g$ (dex) & $[{\rm M/H}]$ (dex) &
$T_{\rm eff}$ (K) & $\log g$ (dex) & $[{\rm M/H}]$ (dex) \\
\hline

\multirow{4}{*}{$R^2$}
& DANN   & 0.96 & 0.72 & 0.49 & 0.93 & 0.90 & 0.77 \\
\cline{2-8}
& MB2024 & 0.76 & 0.61 & $-$0.44 & 0.81 & 0.83 & $-$0.40 \\
\cline{2-8}
& BG2023 & 0.83 & — & $-$0.47 & 0.88 & — & $-$0.39 \\
\cline{2-8}
& PG2020 & — & — & — & 0.86 & 0.84 & 0.11 \\

\hline

\multirow{4}{*}{$RMSE$}
& DANN   & 47.57 & 0.06 & 0.16 & 70.40 & 0.03 & 0.11 \\
\cline{2-8}
& MB2024 & 118.70 & 0.07 & 0.28 & 114.55 & 0.05 & 0.29 \\
\cline{2-8}
& BG2023 & 101.03 & — & 0.29 & 90.43 & — & 0.29 \\
\cline{2-8}
& PG2020 & — & — & — & 100.10 & 0.05 & 0.23 \\

\hline

\multirow{4}{*}{$r_p$}
& DANN   & 0.98 & 0.85 & 0.73 & 0.96 & 0.96 & 0.90 \\
\cline{2-8}
& MB2024 & 0.96 & 0.84 & 0.55 & 0.96 & 0.96 & 0.71 \\
\cline{2-8}
& BG2023 & 0.94 & — & 0.44 & 0.96 & — & 0.48 \\
\cline{2-8}
& PG2020 & — & — & — & 0.95 & 0.95 & 0.33 \\

\hline

\multirow{4}{*}{$\bar{\Delta}$}
& DANN   & $-$4.48 & $-$0.004 & $-$0.001 & 2.84 & 0.01 & $-$0.04 \\
\cline{2-8}
& MB2024 & 88.25 & 0.03 & $-$0.20 & 81.06 & 0.03 & $-$0.23 \\
\cline{2-8}
& BG2023 & $-$52.07 & — & $-$0.18 & $-$0.55 & — & $-$0.19 \\
\cline{2-8}
& PG2020 & — & — & — & 39.80 & 0.00 & $-$0.01 \\

\hline
\end{tabular}
\end{table*}
%****************************************************

%****************************************************
\begin{figure*}[t]
    \centering
    \includegraphics[width=0.32\textwidth]{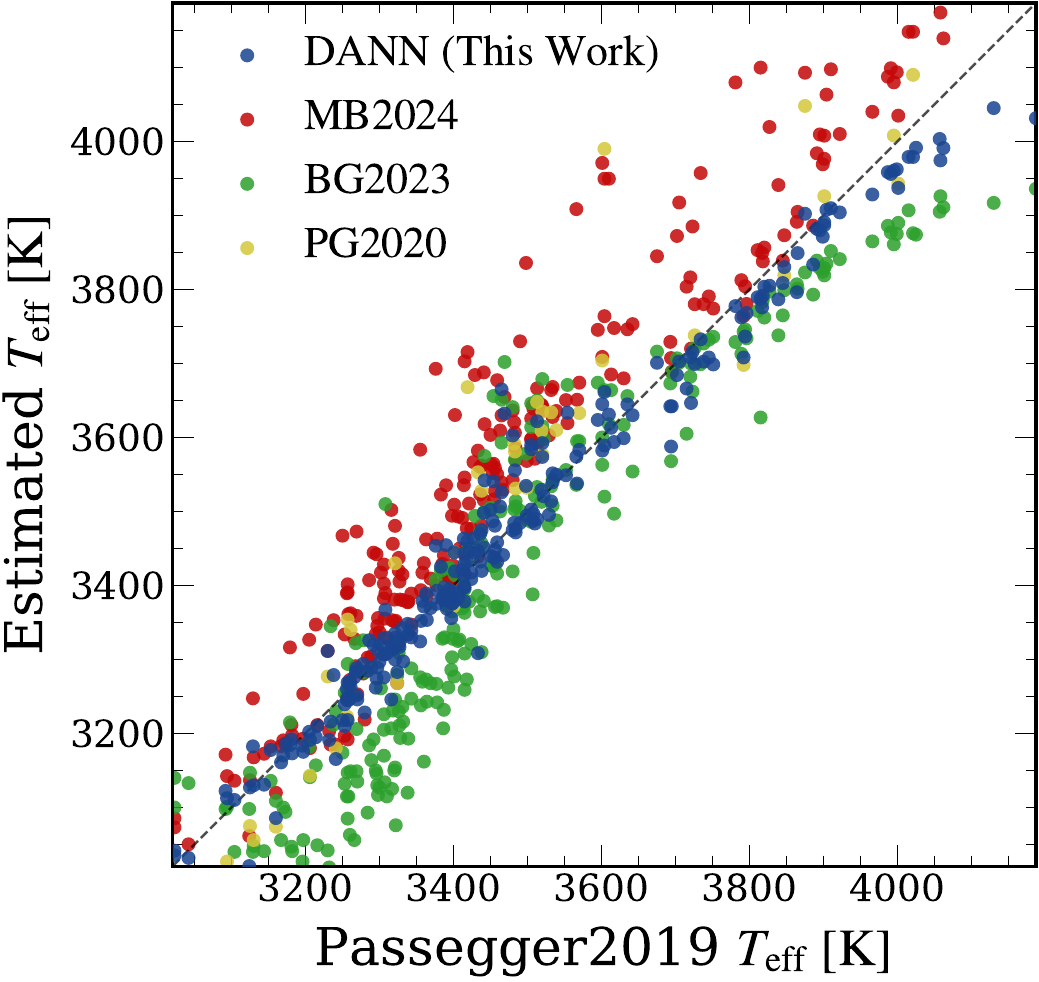}
    \hfill
    \includegraphics[width=0.32\textwidth]{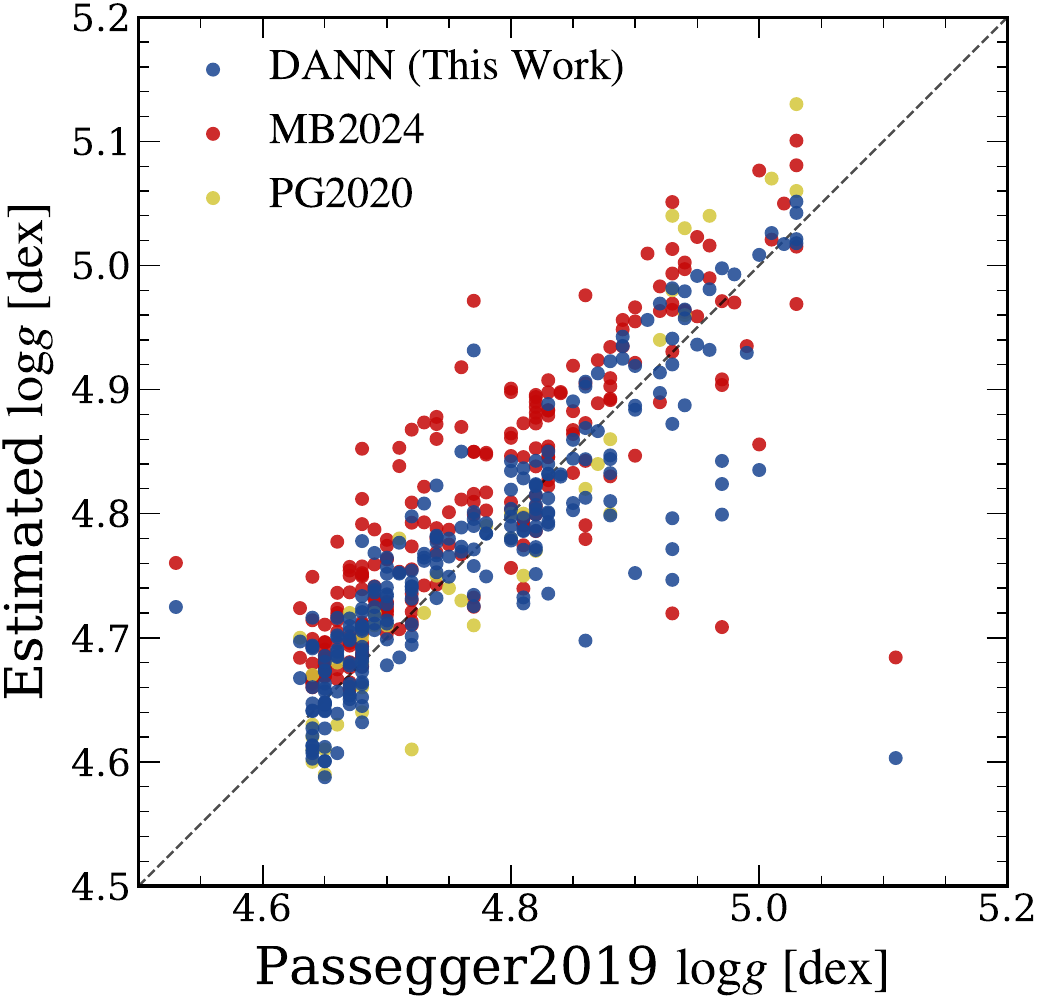}
    \hfill
    \includegraphics[width=0.32\textwidth]{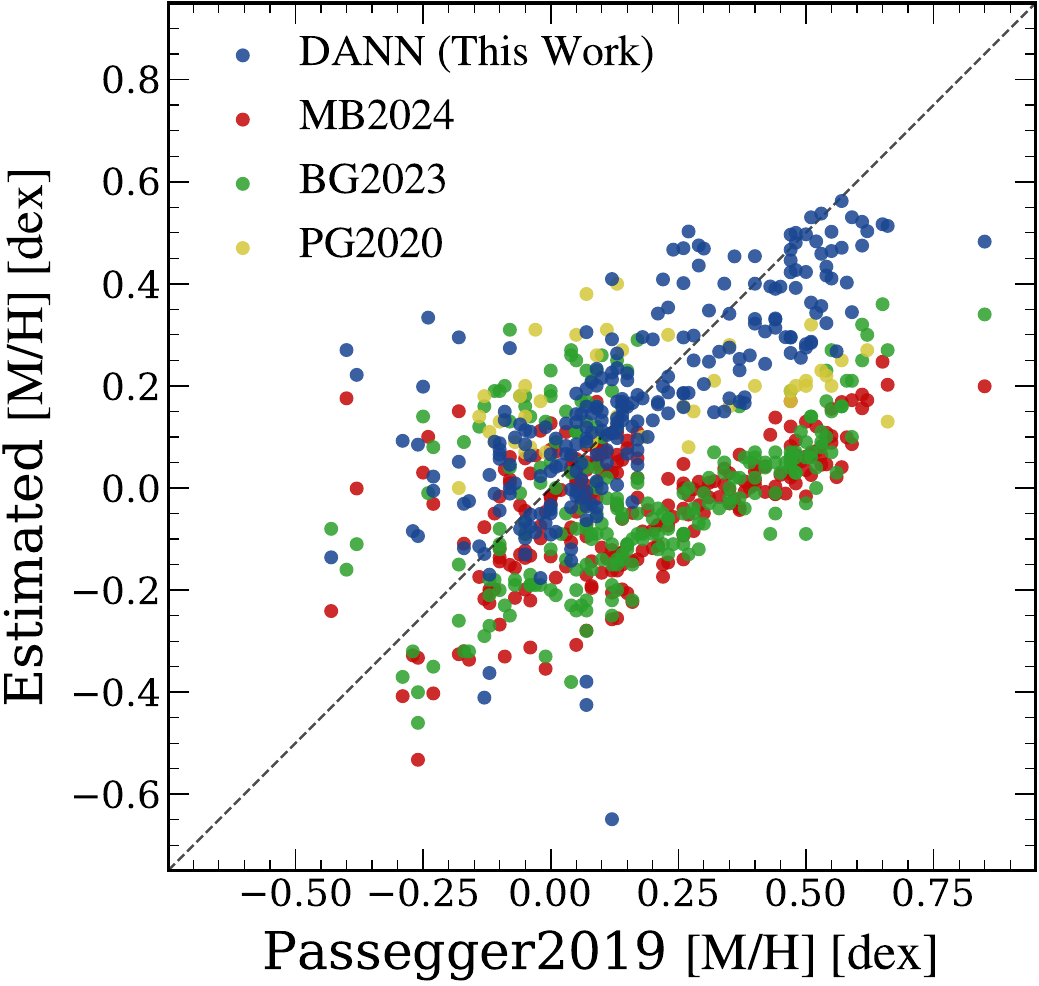}
    \caption{Comparison between predicted and reference stellar parameters from PG2019 for 244 CARMENES stars for $T_{\mathrm{eff}}$ (left panel), $\log g$  (middle  panel), and $\MH$ (right panel). Results from the proposed DANN framework (this work) are shown alongside those from MB2024, BG2023, and PG2020.}
    \label{fig:rho_three_results}
\end{figure*}

%****************************************************

\subsection{Effective Temperature}

We determine 73 $w_s$ from the VIS and NIR regions that satisfy $|r|$ or $|\rho| > 0.92$ for $\teff$ study from the correlation analysis described in Sect.~\ref{sec:methodCorrelation}. Each of these $w_s$ is subsequently analyzed individually using the proposed DANN framework for $0.001 < \alpha < 1$. Our results show that the prediction of $\teff$ is mainly driven by a subset of $w_s$ that are associated with spectral features such as Fe\,I, K\,I, Ca\,II, and Mg\,I features. The best performing individual windows are listed in Table~\ref{tab:combined_multirow}.

Building on these results, we further investigate combinations of  $w_s$ listed in Table~\ref{tab:combined_multirow} with DANN. We find that combining different $w_s$ significantly improves the predictive performance, reaching $R_{obs}^2 \approx 0.90$. In particular, the combination of $w_s$ from 7905--7925~\AA{} and 15765--15775~\AA{}  achieves $R_{obs}^2 = 0.96 \pm 0.01$ and $R_{syn}^2 = 0.82 \pm 0.02$. This has  a mean bootstrap 95\% confidence interval (CI) of [0.95,0.97] (see Fig.~\ref{fig:CI_three_results}: left panel). $\mathrm{RMSE} = 47.57$, Pearson correlation $\rho = 0.98$, and bias $\Delta = -4.48$, suggesting high predictive agreement with PG2019 with minimal systematic offset. For the two stars whose $\teff$ lies outside the synthetic grid, the model still gives reasonable estimates. The errors remain within a few hundred K, with the largest error being +194 and -147 K for J04290+219. On independent test set the model achieved $R_{obs}^2 = 0.93$, with an average $95\%$ bootstrap confidence interval of [0.881, 0.952]. This indicates strong predictive performance on stars completely excluded from domain adaptation.

To further interpret the model predictions, we examine the saliency maps shown in Fig.~\ref{fig:combined_saliency} (top panels).  The maps show that similar spectral regions contribute to the predictions in both synthetic and observed spectra, suggesting that the model relies on features relevant to $\teff$ estimation across domains. 

\begin{table}[h]
\caption{Predictive performance of the DANN model for different stellar parameters for individual spectral windows $w_s$.}
\centering
\small

\begin{tabular}{l l c c c}
\toprule
Parameter & $w_s$($\AA$) & $R_{\text{obs}}^2 \pm \sigma$ & $R_{\text{syn}}^2 \pm \sigma$ & $\alpha$ \\
\midrule

\multirow{18}{*}{$\teff$}
& 7575--7595  & $0.75 \pm 0.04$ & $0.61 \pm 0.08$ & 0.01 \\
& 7658--7678  & $0.76 \pm 0.03$ & $0.78 \pm 0.05$ & 0.01 \\
& 7691--7711  & $0.80 \pm 0.03$ & $0.85 \pm 0.04$ & 0.01 \\
& 7730--7770  & $0.75 \pm 0.10$ & $0.72 \pm 0.02$ & 0.50 \\
& 7762--7802  & $0.76 \pm 0.02$ & $0.65 \pm 0.02$ & 0.75 \\
& 7819--7849  & $0.79 \pm 0.02$ & $0.74 \pm 0.04$ & 0.50 \\
& 7886--7896  & $0.77 \pm 0.03$ & $0.63 \pm 0.03$ & 0.75 \\
& 7905--7925  & $0.75 \pm 0.01$ & $0.69 \pm 0.03$ & 0.75 \\
& 7919--7959  & $0.85 \pm 0.02$ & $0.82 \pm 0.04$ & 0.01 \\
& 7943--7953  & $0.78 \pm 0.01$ & $0.81 \pm 0.03$ & 0.75 \\
& 7996--8006  & $0.62 \pm 0.04$ & $0.79 \pm 0.10$ & 0.75 \\
& 8524--8564  & $0.72 \pm 0.08$ & $0.71 \pm 0.03$ & 0.75 \\
& 8606--8616  & $0.77 \pm 0.06$ & $0.78 \pm 0.07$ & 0.75 \\
& 8659--8669  & $0.76 \pm 0.05$ & $0.65 \pm 0.06$ & 0.01 \\
& 8787--8827  & $0.81 \pm 0.09$ & $0.82 \pm 0.05$ & 0.75 \\
& 15167--15177  & $0.80 \pm 0.01$ & $0.81 \pm 0.02$ & 0.75 \\
& 15714--15724 & $0.62 \pm 0.03$ & $0.76 \pm 0.07$ & 0.75 \\
& 15765--15775  & $0.73 \pm 0.02$ & $0.86 \pm 0.03$ & 0.50 \\

\midrule
\multirow{18}{*}{$\log g$}
& 8217--8227   & $0.10 \pm 0.10$ & $0.00 \pm 0.10$ & 0.05 \\
& 8659--8669   & $0.13 \pm 0.03$ & $0.02 \pm 0.04$ & 0.04 \\
& 8800--8835   & $0.29 \pm 0.02$ & $0.41 \pm 0.01$ & 0.04 \\
& 10032--10042 & $0.64 \pm 0.02$ & $0.45 \pm 0.03$ & 0.05 \\
& 10394--10404 & $0.67 \pm 0.02$ & $0.45 \pm 0.02$ & 0.04 \\
& 10493--10503 & $0.46 \pm 0.03$ & $0.44 \pm 0.03$ & 0.04 \\
& 10772--10782 & $0.41 \pm 0.06$ & $0.40 \pm 0.05$ & 0.04 \\
& 11826--11836 & $0.36 \pm 0.02$ & $0.02 \pm 0.01$ & 0.04 \\
& 15557--15587 & $0.11 \pm 0.08$ & $0.26 \pm 0.07$ & 0.75 \\
& 15698--15708 & $0.14 \pm 0.12$ & $0.32 \pm 0.09$ & 0.75 \\
& 15714--15724 & $0.61 \pm 0.05$ & $0.33 \pm 0.02$ & 0.04 \\
& 15748--15758 & $0.42 \pm 0.03$ & $0.23 \pm 0.01$ & 0.03 \\
& 15765--15775 & $0.10 \pm 0.05$ & $0.21 \pm 0.02$ & 0.03 \\
& 16191--16211 & $0.31 \pm 0.15$ & $0.18 \pm 0.02$ & 0.03 \\
& 16571--16601 & $0.28 \pm 0.04$ & $0.38 \pm 0.04$ & 0.75 \\
& 16878--16898 & $0.22 \pm 0.03$ & $0.47 \pm 0.02$ & 0.04 \\
& 17039--17069 & $0.17 \pm 0.09$ & $0.36 \pm 0.06$ & 0.04 \\
& 17055--17085 & $0.28 \pm 0.05$ & $0.46 \pm 0.03$ & 0.03 \\

\midrule

\multirow{5}{*}{$[\mathrm{M}/\mathrm{H}]$}
& 15743--15763 & $0.16 \pm 0.11$ & $0.16 \pm 0.04$ & 0.40 \\
& 15765--15775 & $0.11 \pm 0.05$ & $0.15 \pm 0.10$ & 0.30 \\
& 16196--16206 & $0.02 \pm 0.24$ & $0.20 \pm 0.04$ & 0.30 \\
& 16445--16475 & $0.07 \pm 0.05$ & $0.12 \pm 0.08$ & 0.50 \\
& 16485--16495 & $0.34 \pm 0.09$ & $0.26 \pm 0.02$ & 0.50 \\

\bottomrule
\end{tabular}

\label{tab:combined_multirow}
\end{table}

%****************************************************

We compare our overall results against previously reported machine learning–based methods from PG2020, BG2023, and MB2024 as summarised in Table~\ref{tab:results}. It can be observed that leveraging $w_s$, which shows a strong correlation with domain alignment, significantly improves results. In Figure~\ref{fig:rho_three_results} (left panel), we show the correlation comparison between the $\teff$ values predicted by DANN and the reference values from PG2019 with results from PG2020, BG2023, and MB2024. The DANN predictions show a strong correlation across the full $\teff$ range, displaying high predictive fidelity and minimal systematic bias. From Fig~\ref{fig:rho_three_results} (left panel), it is clearly visible that MB2024 shows increased scatter and higher deviation for $\teff$ $>$ $\sim$3400 K. On the other hand, BG2023 shows a clear systematic deviation reflecting inconsistencies in the mapping between predicted and reference $\teff$. The reduced scatter and improved alignment of the DANN predictions indicate the effectiveness of adversarial domain adaptation in learning domain-invariant spectral features. Our study enables us to consistently map between the synthetic and observed spectral domains. Our results show that broad spectral coverage, which combines VIS and NIR spectral features, is important to accurately determine $\teff$.

The interferometric temperatures are independent of any model atmosphere or spectroscopic reference. Hence they serves as the absolute test of accuracy of this work. Therefore, we compare the $\teff$ values derived from the interferometric measurements of 11 benchmark stars (see Table~1 of BG2023) with the values predicted by the DANN. Evaluating on this interferometric measurements,  DANN limits the RMSE to $\sim$98~K, substantially reducing the variance compared to the $\sim$166~K RMSE of MB2024. This  corresponds to an improvement of $\sim 35\%$. This comparison thus serves as the absolute test of accuracy of this work.

 To ensure a consistent comparison, the model is trained and evaluated on the spectral region 8800–8835~\AA{} used in MB2024 and BG2023. In this configuration, the model achieves $R_{syn}^2 = 0.885 \pm 0.029$ and $R_{obs}^2 = 0.831 \pm 0.035$ exceeding the previously reported best performance as mentioned in Table \ref{tab:results}. This suggests that the model performs competitively even within the restricted wavelength range adopted in earlier studies. Finally, we compare the $\teff$ values derived with DANN in this study with those reported in \cite{Schweitzer2019}(hereafter AS2019) and \cite{Marfil2021} (hereafter EM2021) for the same samples. We find good agreement with DANN with $r_p = 0.99 $ and $\bar{\Delta} \approx 56 $ with both the studies  (Fig.~\ref{fig:rho_LIT}, left panel).

\subsection{Surface Gravity}

Among the VIS and NIR $w_s$ analyzed from Sec.~\ref{sec:methodCorrelation}, 60 $w_s$ satisfy the threshold $|r|$ or $|\rho| > 0.75$. These lines are then individually evaluated within the DANN framework for \( 0.001 < \alpha < 1 \). Spectral windows with $R_{obs}^2 > 0$, as listed in Table~\ref{tab:combined_multirow}. It is observed that the majority of the contributing lines are from the NIR region and require relatively low domain pressure.

Regions from Table~\ref{tab:combined_multirow} are further studied as combinations with DANN. Most combinations yield consistent and comparable performance. In particular, the combination of $w_s$ from 8800--8835, 15748--15758, and 16191--16211~\AA{} provides the best results compared to other studies(Table~\ref{tab:results}). In this case, the model demonstrates stable behavior, achieving $R_{obs}^2 = 0.72 \pm 0.03$  and  $R_{syn}^2 = 0.45 \pm 0.01$, with a mean bootstrap $95\%$ confidence interval of [0.58, 0.85] (Fig.~\ref{fig:CI_three_results}, middle panel). This behavior indicates that no single spectral window is sufficient for robust $\log g$ estimation and that combining complementary regions provides improved constraints. On the independent test set of 45 stars, the model achieved an average $R^2 = 0.90$, with a 95\% bootstrap confidence interval of [0.829, 0.932].

To further interpret the model predictions, saliency maps are examined (Fig.~\ref{fig:combined_saliency}, middle panel). The maps show that the model assigns higher importance to localized spectral regions corresponding to prominent absorption features within the selected windows. Similar regions are emphasized in both synthetic and observed spectra, indicating that the model responds to features relevant for $\log g$ estimation across domains. Compared to the $\teff$ case, the saliency is more localized, consistent with the moderate sensitivity of spectral features to surface gravity.

The DANN predictions show a tighter correlation with the reference values (Fig.~\ref{fig:rho_three_results}, middle panel) than MB2024, with reduced scatter around the 1:1 line. While the correlation coefficient remains comparable to previous studies, the higher $R^2$ indicates improved mapping between predicted and reference values, with reduced scatter and a smaller systematic offset.

Comparing $\log g$ derived from DANN with AS2019 and EM2021 we find that $r_p$ is 0.85 and  0.57, respectively, but with {$\bar{\Delta} \approx -0.16$. Applying this offset correction to the above-mentioned studies, we can see that DANN captures the underlying trend (Fig~\ref{fig:rho_LIT}, middle panel). This indicates that the discrepancies are primarily driven by systematic differences across the methods used to derive these parameters, rather than by intrinsic limitations of the model.

\begin{figure*}
    \centering
    \includegraphics[width=0.32\textwidth]{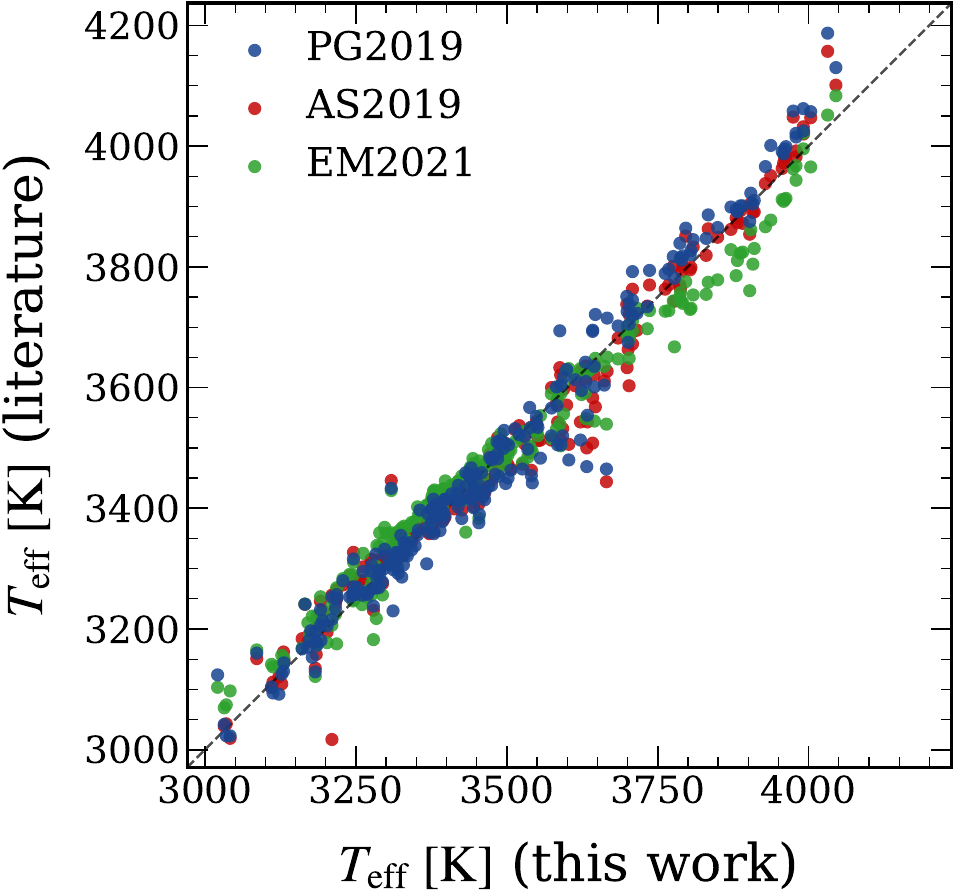}
    \hfill
    \includegraphics[width=0.31\textwidth]{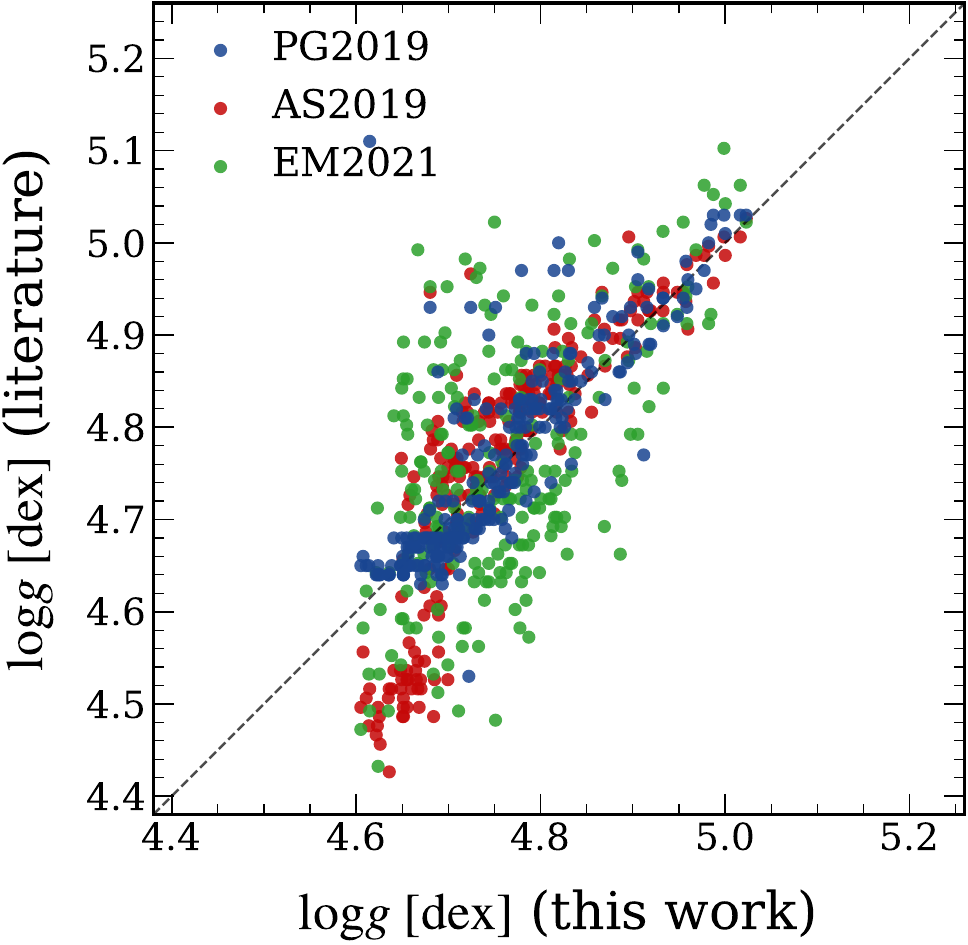}
    \hfill
    \includegraphics[width=0.32\textwidth]{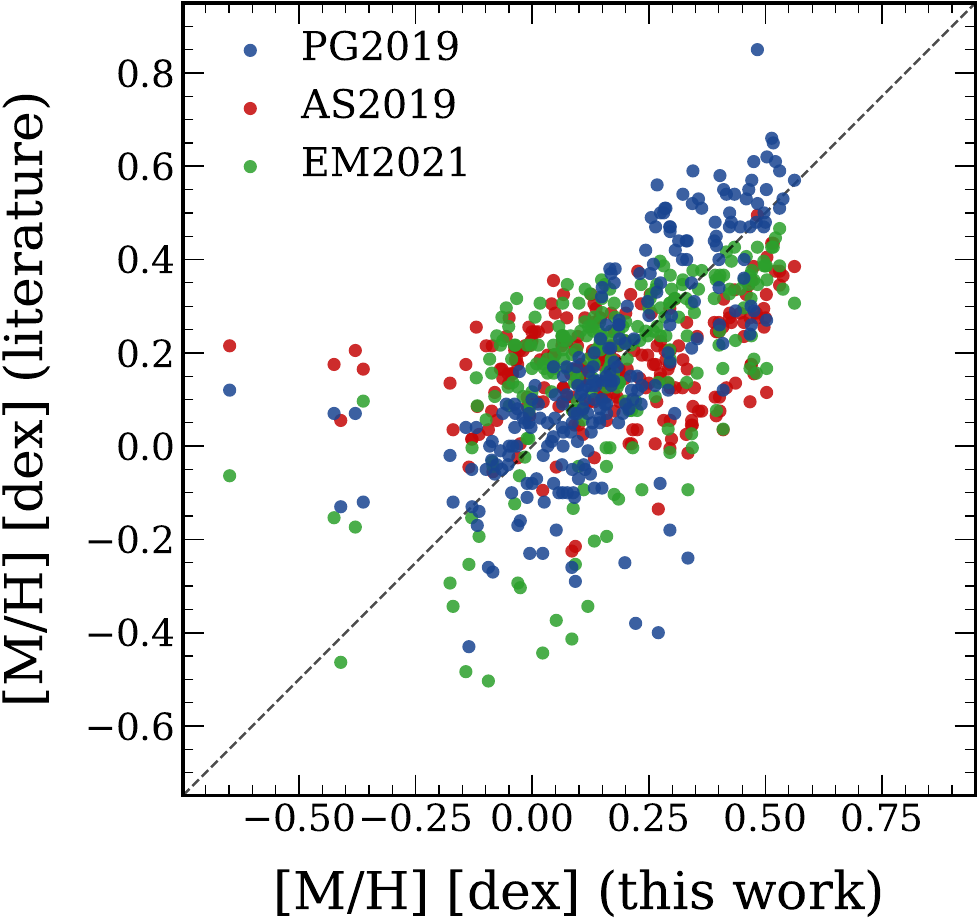}
    \caption{Comparison between predicted parameters $\teff$ (left panel), $\log g$ (middle  panel), and $\MH$ (right panel) and with PG2019, AS2019  and EM2021}
    \label{fig:rho_LIT}
\end{figure*}

\subsection{Metallicity}

For $\MH$, we identify 45 $w_s$ from the VIS and NIR regions that satisfy the threshold $|r|$ and $|\rho| > 0.55$.  These $w_s$ are individually evaluated within the DANN framework. It was observed that a moderate domain pressure of $0.3 \leq \alpha \leq 0.5$ is sufficient. Combining multiple spectral windows improves performance. In particular, combining $w_s$ from 16485--16495~\AA{} and 16445--16475~\AA{} gave the best results. It achieves $R_{\mathrm{obs}}^2 = 0.49 \pm 0.01$ and $R_{\mathrm{syn}}^2 = 0.50 \pm 0.05$, with a bootstrap $95\%$ mean CI of 0.367--0.617 (Fig.~\ref{fig:CI_three_results}, right panel). The model achieves a mean $\mathrm{RMSE} = 0.16$, $\rho = 0.73$, and  $\bar{\Delta} = -0.001$, indicating stable predictions with minimal systematic bias, and more reliable behavior. For the 25 stars outside the synthetic grid, the RMSE is 0.18 dex, compared with 0.16 dex for stars within the grid. This shows that the DANN framework maintains comparable performance for both groups. We find that only $w_s$ from the NIR region achieved $R_{\mathrm{obs}}^2 > 0$ (see Table~\ref{tab:combined_multirow}). We attribute this behavior to the presence of dense molecular bands, such as TiO and VO, in the optical, which are difficult to model accurately because of incomplete opacities and line lists in the model atmosphere. In contrast, the NIR region is usually free from dense molecular bands and contains relatively more isolated atomic features. For the independent test yields an average $R^2 = 0.77$ for the 45 stars, with an average 95\% bootstrap confidence interval of [0.658, 0.839].

The saliency maps (Fig.~\ref{fig:combined_saliency}, bottom panel) show that the model assigns higher importance to localized regions within the selected NIR windows, particularly around the identified absorption features. Similar wavelength regions are emphasized in both synthetic and observed spectra, although the saliency in the observed case appears more diffuse.

The estimation of $\MH$ remains the most challenging of the three parameters. The DANN framework nevertheless shows improved behavior compared to PG2020, BG2023, and MB2024. Further it is indicating a more stable mapping between spectral features and metallicity (Table~\ref{tab:results}) and leveraging the use of corelated spectral regions. The correlation plot (Fig.~\ref{fig:rho_three_results}, right panel) shows that the DANN predictions follow the 1:1 relation more closely compared to MB2024 and BG2023, with a reduced systematic offset. Notably, the DANN model achieves a positive $R_{obs}^2$, in contrast to previous studies, where $R^2$ remained negative, indicating improved mapping between predicted and reference $\MH$ values. The model also captures a broader range of metallicity, while earlier methods tend to underestimate $\MH$. However, compared to other parameters, a significant scatter remains, reflecting the intrinsic difficulty of $\MH$ estimation. In contrast, the region 8800--8835~\AA{}, consistent with the findings of MB2024 and BG2023, yields $R_{\mathrm{obs}}^2 < 0$ with DANN, indicating negligible predictive power for $\MH$ under a similar configuration.

Finally, analyzing $\MH$ from DANN with AS2019 and EM2021 we find that $r_p$ is 0.3 and  0.56, respectively, but with {$\bar{\Delta} \approx 0.3$. Similar to $\log g$, when we apply the offsets to the studies mentioned above, we see that DANN captures the underlying correlation (Fig~\ref{fig:rho_LIT}, right panel). This suggests that the observed discrepancies stem from methodological differences in parameter estimation rather than inherent limitations of the model. The remaining scatter is consistent with the known difficulty in determining $\MH$ for M dwarfs in general.

%****************************************************
%****************************************************
\section{Conclusions}
\label{sec:conclusion}

In this work, we use an unsupervised adversarial domain adaptation framework to predict the stellar parameters ($\teff$, $\logg$, $\MH$) of M dwarfs. NN's strong performance in the synthetic domain does not translate to observed spectra. This is regardless of model architecture or overlapping parameter spaces. It arises from domain dependent feature representation. NNs learn different features from synthetic and observed spectra when trained individually, limiting transferability across domains. To address this transferability issue, our framework directly aligns the domains in the feature space using DANN. In contrast to multi-step pipelines, the domain alignment and parameter estimation are done in a single step in DANN.  The proposed Feedback based $\alpha$ annealing improves the stability of adversarial training. However, domain alignment does not guarantee that the learned features are physically meaningful. We analyze the final models using a saliency map to confirm that they depend on localized spectral features within the selected windows. This provide an interpretable view of the learned representations.

Unlike approaches based on a single small spectral window, this study jointly exploits spectral regions across both the VIS and NIR domains. The results indicate that stellar parameter information is distributed across multiple spectral regions. Using the same spectral region (8800-8835 $\AA$) adopted in previous studies (PG2020, BG2023 and MB2024), our framework achieves enhanced performance for $\teff$. In general $\log g$ and $\MH$ remain more challenging to estimate. This could be due to the narrow physical range of the observed sample which restricts the statistical contrast available for the network to learn. The correlation analysis of these parameters reveals weaker and localized correlations as opposed to $\teff$. For $\MH$, we are not able to obtain good estimates using the same spectral region. Hence we identified other windows by analyzing correlations specific to parameters which improves the overall estimates of $\MH$. The results in this study suggest that the improvements in $\log g$ and $\MH$ reflect both the available parameter range and the strength and distribution of spectral information, rather than a single limiting factor.

The DANN framework has some limitations. The current framework is optimised only for M dwarfs observed with CARMENES.  This framework may require reoptimisation with new hyperparameters for a new instrument or dataset. Finally, domain alignment does not guarantee the presence or learning  of physically meaningful features. DANN optimizes  domain  invariance  and  synthetic domain regression loss, without explicitly linking features to known absorption lines. We reduce this risk using physically motivated spectral windows and and verify the learned features through saliency maps.

Within these limitations, our results demonstrate that adversarial domain adaptation offers a practical means to transfer stellar parameter information. Since parameter estimation uses only a synthetic grid and unlabeled observed spectra, the framework can be applied directly to additional M dwarfs as they are observed. It also reduces the need for repeated labeling of observed spectra, as required by supervised or transfer learning approaches. The same strategy may also be extended to other types of stars. This is particularly relevant as spectroscopic surveys continue to grow and the availability of homogeneous, labeled training data remains limited. Future work will explore region-dependent domain alignment to capture wavelength-dependent feature shifts, replacing a single global alignment with localized constraints across spectral regions. This is expected to improve parameter estimation where diagnostic information is weak and distributed.

\begin{acknowledgements}
The authors are grateful to Jos\'e A.\ Caballero for helpful discussions and for answering our queries related to the CARMENES data. AS acknowledges financial support from the University Grants Commission (UGC), India, as a UGC-NET Senior Research Fellow. AS and SP acknowledge the GPU facility at the Indian Statistical Institute, Kolkata, for providing computational support for the deep learning models. The work of ASR at Physical Research Laboratory was supported by the Department of Space, Govt of India. The computations were performed on the Param Vikram-1000 High Performance Computing Cluster of the Physical Research Laboratory (PRL). 
\end{acknowledgements}

\bibliography{references}{}
\bibliographystyle{aasjournalv7}

\appendix

\section{Predicted stellar parameters for 244 stars as derived from the proposed DANN framework}
\label{appendix:stellar_params}
\begin{center}
\begin{longtable*}{lcccccccccc}

\toprule
ID & Spectral Type 
& \multicolumn{3}{c}{$T_{\mathrm{eff}}$} 
& \multicolumn{3}{c}{$\log g$} 
& \multicolumn{3}{c}{[M/H]} \\
\cmidrule(lr){3-5} \cmidrule(lr){6-8} \cmidrule(lr){9-11}
 & 
 & PG2019 & DANN & $\sigma_{\teff}$ 
 & PG2019 & DANN & $\sigma_{\log g}$ 
 & PG2019 & DANN & $\sigma_{[M/H]}$ \\
\midrule
\endfirsthead

\toprule
ID & Spectral Type 
& \multicolumn{3}{c}{$T_{\mathrm{eff}}$} 
& \multicolumn{3}{c}{$\log g$} 
& \multicolumn{3}{c}{[M/H]} \\
\cmidrule(lr){3-5} \cmidrule(lr){6-8} \cmidrule(lr){9-11}
 & 
 & PG2019 & DANN & $\sigma_{\teff}$ 
 & PG2019 & DANN & $\sigma_{\log g}$ 
 & PG2019 & DANN & $\sigma_{[M/H]}$ \\
\midrule
\endhead

\midrule
\multicolumn{11}{r}{Continued on next page} \\
\midrule
\endfoot

\bottomrule
\endlastfoot
J00067-075 & M5.5 & 3023 & $3017^{+41}_{-19}$ & 31 & 5.03 & $5.04^{+0.01}_{-0.02}$ & 0.01 & -0.03 & $-0.09^{+0.1}_{-0.04}$ & 0.03 \\
J06594+193 & M5.0 & 3023 & $3008^{+66}_{-12}$ & 45 & 5.0 & $5.0^{+0.02}_{-0.02}$ & 0.02 & 0.09 & $-0.05^{+0.18}_{-0.11}$ & 0.04 \\
J08413+594 & M5.5 & 3042 & $3004^{+78}_{-10}$ & 35 & 5.03 & $5.02^{+0.03}_{-0.0}$ & 0.02 & -0.02 & $-0.05^{+0.06}_{-0.01}$ & 0.03 \\
J18027+375 & M5.0 & 3092 & $3081^{+73}_{-30}$ & 55 & 4.91 & $4.95^{-0.02}_{-0.05}$ & 0.01 & 0.09 & $-0.07^{+0.19}_{-0.13}$ & 0.03 \\
J01048-181 & M5.0 & 3094 & $3086^{+51}_{-19}$ & 38 & 4.93 & $4.97^{-0.03}_{-0.05}$ & 0.01 & 0.07 & $-0.06^{+0.16}_{-0.11}$ & 0.03 \\
J06024+498 & M5.0 & 3104 & $3083^{+72}_{-6}$ & 44 & 4.95 & $4.99^{-0.02}_{-0.05}$ & 0.02 & 0.07 & $-0.08^{+0.19}_{-0.12}$ & 0.04 \\
J18482+076 & 	M5.0 & 3124 & $3002^{+169}_{-94}$ & 41 & 5.02 & $5.0^{+0.04}_{-0.0}$ & 0.02 & 0.0 & $-0.08^{+0.11}_{-0.05}$ & 0.03 \\
J01125-169 & M4.5 & 3125 & $3127^{+18}_{-22}$ & 20 & 5.03 & $5.03^{+0.01}_{-0.01}$ & 0.01 & -0.14 & $-0.11^{+0.0}_{-0.06}$ & 0.03 \\
J20556-140 & M5.0 & 3129 & $3202^{+24}_{-188}$ & 108 & 4.93 & $4.76^{+0.21}_{-0.13}$ & 0.04 & 0.07 & $-0.41^{+0.49}_{-0.46}$ & 0.02 \\
J03133+047 & M5.0 & 3130 & $3106^{+75}_{-1}$ & 44 & 4.93 & $4.93^{+0.01}_{-0.01}$ & 0.02 & 0.13 & $-0.01^{+0.17}_{-0.12}$ & 0.03 \\
J20260+585 & M5.0 & 3144 & $3100^{+104}_{-13}$ & 52 & 4.96 & $4.93^{+0.05}_{-0.02}$ & 0.02 & 0.04 & $-0.11^{+0.17}_{-0.11}$ & 0.04 \\
J09005+465 & M4.5 & 3153 & $3164^{+26}_{-35}$ & 33 & 4.77 & $4.92^{-0.14}_{-0.16}$ & 0.01 & 0.0 & $-0.03^{+0.05}_{-0.02}$ & 0.02 \\
J02002+130 & M3.5 & 3160 & $3089^{+89}_{-48}$ & 21 & 5.01 & $5.01^{+0.01}_{-0.02}$ & 0.01 & -0.13 & $-0.12^{+0.01}_{-0.04}$ & 0.03 \\
J18165+048 & M5.0 & 3167 & $3140^{+69}_{-6}$ & 36 & 4.93 & $4.92^{+0.03}_{-0.0}$ & 0.02 & -0.08 & $-0.02^{-0.01}_{-0.08}$ & 0.04 \\
J11509+483 & M4.5 & 3170 & $3156^{+52}_{-9}$ & 33 & 4.94 & $4.94^{+0.01}_{-0.02}$ & 0.01 & -0.1 & $-0.06^{-0.01}_{-0.06}$ & 0.02 \\
J18224+620 & M4.0 & 3173 & $3177^{+29}_{-28}$ & 29 & 4.94 & $4.88^{+0.07}_{-0.04}$ & 0.01 & -0.05 & $-0.07^{+0.02}_{-0.01}$ & 0.01 \\
J08119+087 & M4.5 & 3179 & $3188^{-1}_{-20}$ & 10 & 4.97 & $4.98^{+0.01}_{-0.03}$ & 0.02 & -0.12 & $-0.16^{+0.07}_{-0.02}$ & 0.03 \\
J19098+176 & M4.5 & 3181 & $3168^{+57}_{-11}$ & 38 & 4.86 & $4.9^{-0.02}_{-0.05}$ & 0.01 & 0.1 & $-0.02^{+0.16}_{-0.1}$ & 0.04 \\
J20405+154 & M4.5 & 3182 & $3154^{+66}_{-9}$ & 33 & 4.89 & $4.92^{-0.01}_{-0.04}$ & 0.01 & 0.04 & $-0.02^{+0.09}_{-0.04}$ & 0.03 \\
J17033+514 & M4.5 & 3196 & $3161^{+85}_{-7}$ & 44 & 4.92 & $4.9^{+0.03}_{-0.01}$ & 0.01 & 0.05 & $0.01^{+0.07}_{-0.02}$ & 0.03 \\
J22137-176 & M4.5 & 3197 & $3159^{+77}_{-16}$ & 34 & 4.89 & $4.92^{-0.03}_{-0.05}$ & 0.01 & 0.01 & $-0.09^{+0.12}_{-0.08}$ & 0.02 \\
J06246+234 & M4.0 & 3205 & $3194^{+33}_{-4}$ & 20 & 4.92 & $4.95^{-0.01}_{-0.05}$ & 0.02 & -0.02 & $-0.16^{+0.16}_{-0.11}$ & 0.03 \\
J05019-069 & M4.0 & 3206 & $3180^{+54}_{-7}$ & 25 & 4.96 & $4.97^{-0.0}_{-0.02}$ & 0.01 & -0.05 & $-0.09^{+0.07}_{-0.01}$ & 0.03 \\
J10416+376 & M4.5 & 3214 & $3187^{+63}_{-1}$ & 32 & 4.9 & $4.88^{+0.03}_{-0.01}$ & 0.01 & 0.0 & $-0.05^{+0.07}_{-0.04}$ & 0.02 \\
J19216+208 & M4.5 & 3216 & $3194^{+62}_{-1}$ & 34 & 4.9 & $4.91^{+0.0}_{-0.02}$ & 0.01 & 0.08 & $-0.05^{+0.16}_{-0.1}$ & 0.03 \\
J04311+589 &  M4.0 & 3230 & $3303^{-51}_{-88}$ & 20 & 4.88 & $4.82^{+0.09}_{-0.03}$ & 0.03 & 0.09 & $0.14^{-0.03}_{-0.07}$ & 0.02 \\
J11477+008 & M4.0 & 3232 & $3187^{+71}_{-24}$ & 24 & 4.89 & $4.93^{-0.03}_{-0.05}$ & 0.01 & -0.01 & $-0.08^{+0.1}_{-0.04}$ & 0.03 \\
J06000+027 & M4.0 & 3234 & $3227^{+18}_{-4}$ & 11 & 4.98 & $4.98^{+0.02}_{-0.01}$ & 0.02 & -0.17 & $-0.1^{-0.05}_{-0.09}$ & 0.03 \\
J17578+046 & M3.5 & 3238 & $3275^{+48}_{-117}$ & 82 & 4.93 & $4.75^{+0.25}_{-0.11}$ & 0.07 & -0.13 & $-0.39^{+0.28}_{-0.21}$ & 0.04 \\
J02336+249 & M4.0 & 3241 & $3177^{+77}_{-41}$ & 20 & 4.94 & $4.95^{+0.01}_{-0.02}$ & 0.02 & -0.06 & $-0.07^{+0.03}_{-0.01}$ & 0.02 \\
J21463+382 & M4.0 & 3250 & $3221^{+50}_{-6}$ & 22 & 4.86 & $4.89^{-0.01}_{-0.04}$ & 0.02 & 0.04 & $-0.13^{+0.18}_{-0.16}$ & 0.01 \\
J16028+205 & M4.0 & 3253 & $3237^{+43}_{-7}$ & 25 & 4.85 & $4.85^{+0.01}_{-0.01}$ & 0.01 & 0.09 & $0.01^{+0.1}_{-0.07}$ & 0.01 \\
J07033+346 & M4.0 & 3253 & $3221^{+46}_{-7}$ & 22 & 4.95 & $4.93^{+0.03}_{-0.01}$ & 0.01 & -0.11 & $-0.01^{-0.09}_{-0.12}$ & 0.01 \\
J17542+073 & M4.0 & 3256 & $3252^{+37}_{-20}$ & 30 & 4.82 & $4.8^{+0.03}_{-0.01}$ & 0.01 & 0.15 & $0.06^{+0.11}_{-0.08}$ & 0.01 \\
J00184+440 & M3.5 & 3256 & $3246^{+19}_{-1}$ & 10 & 4.94 & $4.95^{+0.01}_{-0.04}$ & 0.03 & -0.05 & $-0.14^{+0.12}_{-0.06}$ & 0.03 \\
J02362+068 & M4.0 & 3257 & $3243^{+49}_{-16}$ & 33 & 4.81 & $4.82^{-0.01}_{-0.02}$ & 0.01 & 0.05 & $-0.01^{+0.07}_{-0.05}$ & 0.01 \\
J05421+124 & M4.0 & 3257 & $3279^{+40}_{-93}$ & 67 & 4.85 & $4.86^{+0.02}_{-0.04}$ & 0.03 & 0.12 & $-0.64^{+0.77}_{-0.74}$ & 0.02 \\
J18498-238 & M3.5 & 3257 & $3225^{+42}_{-16}$ & 14 & 5.03 & $4.99^{+0.06}_{-0.01}$ & 0.02 & -0.43 & $-0.13^{-0.28}_{-0.33}$ & 0.03 \\
J22298+414 & M4.0 & 3258 & $3240^{+53}_{-13}$ & 33 & 4.84 & $4.83^{+0.02}_{-0.0}$ & 0.01 & 0.01 & $0.03^{+0.01}_{-0.03}$ & 0.02 \\
J18363+136 & M4.0 & 3259 & $3273^{+9}_{-42}$ & 26 & 4.93 & $4.87^{+0.07}_{-0.06}$ & 0.01 & 0.0 & $0.06^{-0.04}_{-0.07}$ & 0.01 \\
J08526+283 & M4.5 & 3260 & $3239^{+52}_{-2}$ & 28 & 4.88 & $4.84^{+0.07}_{-0.01}$ & 0.03 & 0.17 & $0.03^{+0.16}_{-0.12}$ & 0.02 \\
J00162+198E & M4.0 & 3261 & $3251^{+45}_{-12}$ & 30 & 4.8 & $4.82^{-0.0}_{-0.02}$ & 0.01 & 0.11 & $0.04^{+0.09}_{-0.06}$ & 0.02 \\
J14342-125 & M4.0 & 3266 & $3267^{+33}_{-27}$ & 31 & 4.83 & $4.8^{+0.05}_{-0.01}$ & 0.02 & 0.03 & $0.1^{-0.04}_{-0.1}$ & 0.03 \\
J07319+362N & M3.5 & 3268 & $3297^{-10}_{-62}$ & 28 & 4.97 & $4.83^{+0.16}_{-0.11}$ & 0.02 & -0.25 & $0.19^{-0.43}_{-0.45}$ & 0.01 \\
J13229+244 & M4.0 & 3269 & $3249^{+51}_{-9}$ & 30 & 4.82 & $4.82^{-0.0}_{-0.01}$ & 0.01 & 0.16 & $-0.02^{+0.19}_{-0.18}$ & 0.01 \\
J12054+695 & M4.0 & 3269 & $3271^{+40}_{-25}$ & 36 & 4.88 & $4.8^{+0.1}_{-0.06}$ & 0.02 & 0.1 & $0.1^{+0.03}_{-0.03}$ & 0.03 \\
J20525-169 & M4.0 & 3270 & $3243^{+54}_{-3}$ & 25 & 4.9 & $4.87^{+0.04}_{-0.02}$ & 0.01 & 0.06 & $0.0^{+0.09}_{-0.04}$ & 0.02 \\
J12428+418 & M4.0 & 3278 & $3300^{-7}_{-43}$ & 19 & 4.97 & $4.85^{+0.14}_{-0.09}$ & 0.03 & -0.09 & $0.14^{-0.21}_{-0.24}$ & 0.01 \\
J05366+112 & M4.0 & 3280 & $3244^{+52}_{-9}$ & 24 & 4.99 & $4.92^{+0.08}_{-0.06}$ & 0.01 & -0.23 & $-0.0^{-0.22}_{-0.24}$ & 0.01 \\
J10508+068 & M4.0 & 3284 & $3282^{+24}_{-16}$ & 20 & 4.86 & $4.84^{+0.03}_{-0.01}$ & 0.01 & -0.04 & $0.04^{-0.05}_{-0.1}$ & 0.03 \\
J23216+172 & M4.0 & 3286 & $3315^{+4}_{-50}$ & 29 & 4.83 & $4.74^{+0.1}_{-0.07}$ & 0.02 & 0.09 & $0.21^{-0.11}_{-0.14}$ & 0.02 \\
J06011+595 & M3.5 & 3289 & $3289^{+20}_{-20}$ & 20 & 4.76 & $4.84^{-0.07}_{-0.09}$ & 0.01 & 0.0 & $0.02^{+0.0}_{-0.03}$ & 0.02 \\
J11417+427 & M4.0 & 3292 & $3319^{+2}_{-54}$ & 28 & 4.72 & $4.76^{-0.02}_{-0.06}$ & 0.02 & 0.13 & $0.13^{+0.01}_{-0.01}$ & 0.01 \\
J16554-083N & M3.5 & 3295 & $3268^{+44}_{-5}$ & 20 & 4.87 & $4.89^{+0.0}_{-0.04}$ & 0.02 & -0.04 & $-0.06^{+0.05}_{-0.01}$ & 0.02 \\
J08315+730 & M4.0 & 3296 & $3275^{+46}_{-4}$ & 25 & 4.83 & $4.81^{+0.03}_{-0.02}$ & 0.01 & 0.07 & $-0.0^{+0.08}_{-0.06}$ & 0.01 \\
J21466-001 & M4.0 & 3297 & $3285^{+37}_{-9}$ & 23 & 4.82 & $4.81^{+0.02}_{-0.0}$ & 0.01 & 0.11 & $0.06^{+0.07}_{-0.04}$ & 0.02 \\
J15369-141 & M4.0 & 3298 & $3305^{+23}_{-29}$ & 27 & 4.83 & $4.8^{+0.04}_{-0.03}$ & 0.01 & 0.1 & $0.09^{+0.04}_{-0.01}$ & 0.03 \\
J09447-182 & M4.0 & 3300 & $3296^{+23}_{-15}$ & 19 & 4.82 & $4.83^{-0.01}_{-0.02}$ & 0.01 & 0.04 & $0.04^{+0.02}_{-0.02}$ & 0.03 \\
J20336+617 & M4.0 & 3302 & $3316^{+18}_{-44}$ & 31 & 4.81 & $4.74^{+0.09}_{-0.05}$ & 0.02 & 0.15 & $0.19^{-0.02}_{-0.06}$ & 0.02 \\
J12100-150 & M3.5 & 3306 & $3321^{+14}_{-36}$ & 26 & 4.77 & $4.74^{+0.05}_{-0.0}$ & 0.03 & 0.12 & $0.2^{-0.06}_{-0.11}$ & 0.02 \\
J07274+052 & M3.5 & 3306 & $3304^{+24}_{-19}$ & 22 & 4.82 & $4.8^{+0.03}_{-0.01}$ & 0.01 & 0.09 & $0.06^{+0.04}_{-0.02}$ & 0.01 \\
J09028+680 & M4.0 & 3306 & $3277^{+49}_{-9}$ & 20 & 4.83 & $4.82^{+0.01}_{-0.0}$ & 0.01 & 0.05 & $-0.02^{+0.08}_{-0.06}$ & 0.01 \\
J21466+668 & M4.0 & 3307 & $3303^{+29}_{-15}$ & 22 & 4.82 & $4.8^{+0.03}_{-0.02}$ & 0.01 & 0.17 & $0.06^{+0.13}_{-0.1}$ & 0.02 \\
J10196+198 & M3.0 & 3308 & $3391^{-59}_{-100}$ & 21 & 5.0 & $4.84^{+0.18}_{-0.14}$ & 0.02 & -0.38 & $0.21^{-0.58}_{-0.6}$ & 0.01 \\
J07582+413 & M3.5 & 3310 & $3306^{+25}_{-14}$ & 20 & 4.83 & $4.83^{+0.01}_{-0.01}$ & 0.01 & -0.08 & $0.03^{-0.07}_{-0.13}$ & 0.03 \\
J11476+786 & M3.5 & 3316 & $3246^{+145}_{-5}$ & 75 & 4.82 & $4.78^{+0.11}_{-0.03}$ & 0.07 & 0.07 & $-0.35^{+0.45}_{-0.38}$ & 0.04 \\
J22532-142 & M4.0 & 3317 & $3316^{+19}_{-13}$ & 16 & 4.74 & $4.79^{-0.03}_{-0.07}$ & 0.02 & 0.05 & $0.12^{-0.05}_{-0.09}$ & 0.02 \\
J11289+101 & M3.5 & 3318 & $3311^{+28}_{-10}$ & 19 & 4.82 & $4.82^{+0.01}_{-0.0}$ & 0.01 & 0.06 & $-0.02^{+0.08}_{-0.07}$ & 0.0 \\
J16303-126 & M3.5 & 3320 & $3324^{+12}_{-27}$ & 20 & 4.73 & $4.8^{-0.06}_{-0.08}$ & 0.01 & 0.07 & $0.07^{+0.01}_{-0.02}$ & 0.02 \\
J00286-066 & M4.0 & 3321 & $3342^{-3}_{-44}$ & 21 & 4.75 & $4.75^{+0.01}_{-0.01}$ & 0.01 & 0.23 & $0.13^{+0.11}_{-0.08}$ & 0.02 \\
J13427+332 & M3.5 & 3321 & $3311^{+21}_{-10}$ & 17 & 4.8 & $4.83^{-0.03}_{-0.04}$ & 0.01 & 0.06 & $0.03^{+0.06}_{-0.01}$ & 0.02 \\
J05360-076 & M4.0 & 3322 & $3331^{+9}_{-29}$ & 19 & 4.82 & $4.78^{+0.06}_{-0.01}$ & 0.03 & 0.13 & $0.14^{+0.01}_{-0.04}$ & 0.03 \\
J01339-176 & M4.0 & 3324 & $3296^{+41}_{-3}$ & 21 & 4.92 & $4.89^{+0.04}_{-0.02}$ & 0.01 & -0.02 & $0.01^{-0.02}_{-0.04}$ & 0.02 \\
J14544+355 & M3.5 & 3326 & $3325^{+15}_{-18}$ & 17 & 4.76 & $4.77^{-0.0}_{-0.01}$ & 0.0 & 0.17 & $0.12^{+0.05}_{-0.04}$ & 0.01 \\
J09423+559 & M3.5 & 3326 & $3332^{+3}_{-22}$ & 14 & 4.78 & $4.75^{+0.04}_{-0.01}$ & 0.01 & 0.09 & $0.18^{-0.08}_{-0.11}$ & 0.02 \\
J12479+097 & M3.5 & 3327 & $3316^{+34}_{-12}$ & 23 & 4.8 & $4.79^{+0.02}_{-0.0}$ & 0.01 & 0.13 & $0.08^{+0.07}_{-0.03}$ & 0.02 \\
J08402+314 & M3.5 & 3328 & $3329^{+12}_{-17}$ & 15 & 4.84 & $4.82^{+0.02}_{-0.01}$ & 0.01 & 0.02 & $0.04^{-0.01}_{-0.03}$ & 0.01 \\
J22252+594 & M4.0 & 3331 & $3343^{+11}_{-36}$ & 23 & 4.68 & $4.73^{-0.04}_{-0.07}$ & 0.02 & 0.37 & $0.23^{+0.16}_{-0.12}$ & 0.02 \\
J05280+096 & M3.5 & 3332 & $3303^{+42}_{-12}$ & 16 & 4.83 & $4.87^{-0.01}_{-0.06}$ & 0.02 & 0.0 & $-0.05^{+0.06}_{-0.04}$ & 0.01 \\
J14310-122 & M3.5 & 3338 & $3349^{+7}_{-31}$ & 19 & 4.72 & $4.79^{-0.06}_{-0.08}$ & 0.01 & 0.05 & $0.08^{+0.03}_{-0.08}$ & 0.06 \\
J04520+064 & M3.5 & 3339 & $3338^{+11}_{-14}$ & 13 & 4.8 & $4.78^{+0.03}_{-0.01}$ & 0.01 & 0.14 & $0.16^{-0.01}_{-0.03}$ & 0.01 \\
J13458-179 & M3.5 & 3343 & $3341^{+25}_{-22}$ & 24 & 4.82 & $4.78^{+0.05}_{-0.03}$ & 0.01 & 0.06 & $0.12^{-0.05}_{-0.08}$ & 0.02 \\
J13582+125 & M3.0 & 3343 & $3329^{+34}_{-6}$ & 20 & 4.88 & $4.9^{+0.01}_{-0.04}$ & 0.03 & -0.04 & $-0.09^{+0.1}_{-0.03}$ & 0.04 \\
J18221+063 & M4.0 & 3355 & $3334^{+34}_{-1}$ & 19 & 4.8 & $4.8^{+0.01}_{-0.0}$ & 0.01 & 0.04 & $-0.03^{+0.08}_{-0.07}$ & 0.0 \\
J10125+570 & M3.5 & 3356 & $3361^{+10}_{-28}$ & 20 & 4.74 & $4.82^{-0.07}_{-0.08}$ & 0.01 & 0.03 & $0.06^{-0.01}_{-0.05}$ & 0.02 \\
J19251+283 & M3.0 & 3358 & $3381^{-15}_{-32}$ & 9 & 4.74 & $4.78^{-0.03}_{-0.04}$ & 0.01 & 0.34 & $0.14^{+0.22}_{-0.19}$ & 0.01 \\
J18346+401 & M3.5 & 3360 & $3370^{+3}_{-22}$ & 13 & 4.86 & $4.71^{+0.17}_{-0.11}$ & 0.04 & 0.07 & $0.28^{-0.2}_{-0.24}$ & 0.02 \\
J08409-234 & M3.5 & 3363 & $3390^{-21}_{-33}$ & 6 & 4.68 & $4.7^{-0.01}_{-0.05}$ & 0.02 & 0.49 & $0.24^{+0.27}_{-0.23}$ & 0.02 \\
J09307+003 & M3.5 & 3364 & $3358^{+17}_{-10}$ & 14 & 4.82 & $4.81^{+0.02}_{-0.0}$ & 0.01 & 0.05 & $0.07^{+0.0}_{-0.04}$ & 0.02 \\
J23113+085 & M3.0 & 3369 & $3371^{+3}_{-10}$ & 7 & 4.82 & $4.76^{+0.08}_{-0.04}$ & 0.02 & 0.07 & $0.17^{-0.08}_{-0.12}$ & 0.02 \\
J13293+114 & M3.5 & 3376 & $3462^{-78}_{-93}$ & 8 & 4.72 & $4.72^{+0.01}_{-0.02}$ & 0.02 & 0.26 & $0.29^{+0.02}_{-0.07}$ & 0.05 \\
J11306-080 & M3.5 & 3377 & $3389^{+2}_{-36}$ & 21 & 4.8 & $4.78^{+0.02}_{-0.01}$ & 0.01 & 0.09 & $0.14^{-0.03}_{-0.07}$ & 0.02 \\
J17115+384 & M3.5 & 3378 & $3403^{-15}_{-38}$ & 12 & 4.72 & $4.75^{-0.01}_{-0.04}$ & 0.01 & 0.26 & $0.16^{+0.11}_{-0.07}$ & 0.02 \\
J12388+116 & M3.0 & 3383 & $3432^{-42}_{-61}$ & 11 & 4.66 & $4.7^{-0.02}_{-0.07}$ & 0.02 & 0.47 & $0.28^{+0.21}_{-0.17}$ & 0.02 \\
J04429+214 & M3.5 & 3385 & $3394^{+3}_{-24}$ & 14 & 4.71 & $4.77^{-0.06}_{-0.07}$ & 0.01 & 0.32 & $0.13^{+0.2}_{-0.17}$ & 0.01 \\
J22020-194 & M3.5 & 3386 & $3389^{+8}_{-18}$ & 14 & 4.76 & $4.78^{-0.02}_{-0.03}$ & 0.0 & 0.17 & $0.08^{+0.11}_{-0.08}$ & 0.02 \\
J09439+269 & M3.5 & 3387 & $3406^{-10}_{-33}$ & 12 & 4.73 & $4.76^{-0.02}_{-0.04}$ & 0.01 & 0.38 & $0.15^{+0.27}_{-0.2}$ & 0.03 \\
J15013+055 & M3.0 & 3388 & $3384^{+15}_{-11}$ & 14 & 4.85 & $4.8^{+0.06}_{-0.05}$ & 0.01 & -0.06 & $0.11^{-0.16}_{-0.18}$ & 0.02 \\
J21164+025 & M3.0 & 3390 & $3465^{-64}_{-86}$ & 11 & 4.53 & $4.73^{-0.19}_{-0.2}$ & 0.01 & 0.42 & $0.22^{+0.21}_{-0.18}$ & 0.02 \\
J02070+496 & M3.5 & 3391 & $3384^{+22}_{-20}$ & 24 & 4.88 & $4.83^{+0.06}_{-0.04}$ & 0.01 & -0.1 & $0.05^{-0.14}_{-0.16}$ & 0.01 \\
J07386-212 & M3.0 & 3393 & $3387^{+20}_{-12}$ & 16 & 4.83 & $4.83^{+0.02}_{-0.02}$ & 0.02 & -0.08 & $-0.0^{-0.07}_{-0.09}$ & 0.01 \\
J09428+700 & M3.0 & 3394 & $3406^{-1}_{-30}$ & 16 & 4.9 & $4.76^{+0.16}_{-0.13}$ & 0.02 & -0.08 & $0.26^{-0.32}_{-0.35}$ & 0.02 \\
J05033-173 & M3.0 & 3397 & $3364^{+42}_{-16}$ & 15 & 4.87 & $4.85^{+0.04}_{-0.0}$ & 0.02 & -0.07 & $-0.01^{-0.04}_{-0.08}$ & 0.02 \\
J06421+035 & M3.5 & 3398 & $3407^{+7}_{-31}$ & 20 & 4.75 & $4.76^{-0.0}_{-0.02}$ & 0.01 & 0.14 & $0.13^{+0.02}_{-0.0}$ & 0.01 \\
J05348+138 & M3.5 & 3398 & $3383^{+23}_{-5}$ & 10 & 4.83 & $4.79^{+0.05}_{-0.04}$ & 0.01 & 0.13 & $0.11^{+0.03}_{-0.0}$ & 0.02 \\
J18319+406 & M3.5 & 3399 & $3389^{+23}_{-7}$ & 15 & 4.78 & $4.79^{-0.0}_{-0.01}$ & 0.01 & 0.19 & $0.09^{+0.11}_{-0.09}$ & 0.01 \\
J00570+450 & M3.0 & 3400 & $3389^{+18}_{-3}$ & 12 & 4.86 & $4.8^{+0.07}_{-0.05}$ & 0.01 & -0.05 & $0.1^{-0.14}_{-0.16}$ & 0.01 \\
J04225+105 & M3.5 & 3401 & $3446^{-42}_{-48}$ & 3 & 4.68 & $4.7^{-0.0}_{-0.06}$ & 0.03 & 0.51 & $0.26^{+0.26}_{-0.23}$ & 0.02 \\
J14152+450 & M3.0 & 3402 & $3434^{-17}_{-50}$ & 17 & 4.69 & $4.71^{-0.01}_{-0.04}$ & 0.01 & 0.35 & $0.17^{+0.18}_{-0.17}$ & 0.01 \\
J18180+387E & M3.0 & 3406 & $3396^{+24}_{-10}$ & 18 & 4.85 & $4.83^{+0.05}_{-0.01}$ & 0.02 & -0.12 & $0.01^{-0.11}_{-0.15}$ & 0.02 \\
J19084+322 & M3.0 & 3408 & $3399^{+20}_{-11}$ & 17 & 4.77 & $4.79^{-0.01}_{-0.03}$ & 0.01 & 0.11 & $0.09^{+0.04}_{-0.01}$ & 0.02 \\
J07287-032 & M3.0 & 3412 & $3430^{-9}_{-31}$ & 12 & 4.73 & $4.76^{-0.03}_{-0.03}$ & 0.01 & 0.21 & $0.15^{+0.07}_{-0.04}$ & 0.02 \\
J22096-046 & M3.5 & 3414 & $3472^{-49}_{-65}$ & 8 & 4.68 & $4.7^{-0.0}_{-0.04}$ & 0.02 & 0.54 & $0.3^{+0.26}_{-0.22}$ & 0.02 \\
J17578+465 & M2.5 & 3414 & $3412^{+16}_{-12}$ & 14 & 4.71 & $4.75^{-0.03}_{-0.04}$ & 0.01 & 0.38 & $0.17^{+0.21}_{-0.21}$ & 0.0 \\
J16092+093 & M3.0 & 3414 & $3407^{+21}_{-16}$ & 20 & 4.85 & $4.8^{+0.07}_{-0.04}$ & 0.01 & -0.1 & $0.07^{-0.17}_{-0.18}$ & 0.0 \\
J13283-023W & M3.0 & 3415 & $3450^{-29}_{-43}$ & 7 & 4.67 & $4.71^{-0.04}_{-0.05}$ & 0.01 & 0.56 & $0.25^{+0.33}_{-0.29}$ & 0.02 \\
J16327+126 & M3.0 & 3415 & $3447^{-14}_{-51}$ & 18 & 4.77 & $4.74^{+0.04}_{-0.03}$ & 0.01 & 0.01 & $0.09^{-0.07}_{-0.09}$ & 0.01 \\
J06548+332 & M3.0 & 3415 & $3410^{+18}_{-13}$ & 16 & 4.77 & $4.78^{-0.01}_{-0.02}$ & 0.01 & 0.2 & $0.11^{+0.1}_{-0.07}$ & 0.02 \\
J15194-077 & M3.0 & 3415 & $3384^{+42}_{-14}$ & 15 & 4.83 & $4.82^{+0.03}_{-0.0}$ & 0.02 & 0.03 & $0.05^{+0.0}_{-0.04}$ & 0.02 \\
J10350-094 & M3.0 & 3418 & $3437^{-13}_{-29}$ & 9 & 4.69 & $4.77^{-0.07}_{-0.09}$ & 0.01 & 0.37 & $0.15^{+0.24}_{-0.2}$ & 0.02 \\
J01025+716 & M3.0 & 3419 & $3471^{-41}_{-58}$ & 10 & 4.68 & $4.67^{+0.02}_{-0.01}$ & 0.02 & 0.35 & $0.27^{+0.11}_{-0.06}$ & 0.02 \\
J07044+682 & M3.0 & 3421 & $3449^{-22}_{-37}$ & 8 & 4.72 & $4.74^{-0.01}_{-0.03}$ & 0.01 & 0.27 & $0.17^{+0.11}_{-0.08}$ & 0.02 \\
J02442+255 & M3.0 & 3424 & $3416^{+19}_{-10}$ & 16 & 4.78 & $4.78^{+0.01}_{-0.0}$ & 0.01 & 0.13 & $0.1^{+0.03}_{-0.01}$ & 0.01 \\
J08358+680 & M2.5 & 3424 & $3429^{+6}_{-24}$ & 17 & 4.83 & $4.79^{+0.05}_{-0.03}$ & 0.01 & -0.1 & $0.05^{-0.13}_{-0.17}$ & 0.02 \\
J15095+031 & M3.0 & 3427 & $3467^{-34}_{-48}$ & 8 & 4.68 & $4.72^{-0.04}_{-0.04}$ & 0.0 & 0.31 & $0.23^{+0.1}_{-0.06}$ & 0.02 \\
J21348+515 & M3.0 & 3429 & $3459^{-15}_{-44}$ & 14 & 4.72 & $4.7^{+0.03}_{-0.01}$ & 0.01 & 0.23 & $0.21^{+0.04}_{-0.01}$ & 0.02 \\
J20305+654 & M2.5 & 3433 & $3452^{-9}_{-36}$ & 14 & 4.77 & $4.78^{-0.0}_{-0.03}$ & 0.01 & 0.1 & $0.13^{-0.03}_{-0.05}$ & 0.01 \\
J03531+625 & M3.0 & 3433 & $3310^{+181}_{-65}$ & 58 & 4.81 & $4.78^{+0.1}_{-0.06}$ & 0.08 & -0.12 & $-0.34^{+0.24}_{-0.18}$ & 0.04 \\
J16167+672N & M3.0 & 3436 & $3482^{-34}_{-65}$ & 17 & 4.67 & $4.7^{-0.02}_{-0.04}$ & 0.01 & 0.47 & $0.25^{+0.25}_{-0.21}$ & 0.02 \\
J18419+318 & M3.0 & 3436 & $3435^{+14}_{-15}$ & 14 & 4.81 & $4.79^{+0.04}_{-0.01}$ & 0.01 & -0.05 & $0.07^{-0.1}_{-0.14}$ & 0.02 \\
J02015+637 & M3.0 & 3438 & $3486^{-37}_{-57}$ & 10 & 4.67 & $4.72^{-0.04}_{-0.06}$ & 0.01 & 0.5 & $0.25^{+0.26}_{-0.23}$ & 0.02 \\
J12111-199 & M3.0 & 3438 & $3433^{+18}_{-17}$ & 19 & 4.8 & $4.77^{+0.03}_{-0.02}$ & 0.01 & 0.07 & $0.1^{-0.01}_{-0.05}$ & 0.02 \\
J10167-119 & M3.0 & 3441 & $3511^{-57}_{-81}$ & 12 & 4.66 & $4.67^{+0.0}_{-0.02}$ & 0.02 & 0.44 & $0.3^{+0.18}_{-0.13}$ & 0.03 \\
J17071+215 & M3.0 & 3441 & $3457^{-11}_{-26}$ & 8 & 4.7 & $4.76^{-0.06}_{-0.06}$ & 0.0 & 0.26 & $0.14^{+0.13}_{-0.1}$ & 0.01 \\
J11467-140 & M3.0 & 3442 & $3549^{-100}_{-113}$ & 7 & 4.65 & $4.66^{+0.0}_{-0.04}$ & 0.02 & 0.55 & $0.39^{+0.2}_{-0.14}$ & 0.03 \\
J20567-104 & M2.5 & 3450 & $3510^{-52}_{-65}$ & 7 & 4.67 & $4.7^{-0.02}_{-0.04}$ & 0.01 & 0.47 & $0.27^{+0.22}_{-0.18}$ & 0.02 \\
J17198+417 & M2.5 & 3451 & $3448^{+16}_{-19}$ & 19 & 4.75 & $4.77^{-0.02}_{-0.03}$ & 0.01 & 0.07 & $0.08^{+0.0}_{-0.03}$ & 0.02 \\
J11302+076 & M2.5 & 3453 & $3494^{-34}_{-49}$ & 7 & 4.64 & $4.72^{-0.07}_{-0.09}$ & 0.01 & 0.39 & $0.23^{+0.17}_{-0.13}$ & 0.02 \\
J18174+483 & M2.0 & 3454 & $3550^{-87}_{-106}$ & 10 & 4.81 & $4.74^{+0.09}_{-0.05}$ & 0.02 & -0.24 & $0.33^{-0.53}_{-0.59}$ & 0.03 \\
J11000+228 & M2.5 & 3455 & $3449^{+19}_{-19}$ & 21 & 4.68 & $4.77^{-0.08}_{-0.1}$ & 0.01 & 0.16 & $0.11^{+0.06}_{-0.04}$ & 0.01 \\
J16462+164 & M2.5 & 3456 & $3492^{-25}_{-52}$ & 14 & 4.68 & $4.73^{-0.05}_{-0.05}$ & 0.0 & 0.37 & $0.21^{+0.17}_{-0.14}$ & 0.02 \\
J18480-145 & M2.5 & 3456 & $3459^{+10}_{-27}$ & 21 & 4.74 & $4.77^{-0.02}_{-0.04}$ & 0.01 & 0.14 & $0.11^{+0.04}_{-0.01}$ & 0.02 \\
J11421+267 & M2.5 & 3459 & $3470^{+1}_{-25}$ & 13 & 4.69 & $4.73^{-0.04}_{-0.05}$ & 0.01 & 0.3 & $0.19^{+0.12}_{-0.1}$ & 0.01 \\
J12248-182 & M2.0 & 3459 & $3433^{+41}_{-10}$ & 16 & 4.86 & $4.85^{+0.05}_{-0.01}$ & 0.03 & -0.26 & $-0.09^{-0.16}_{-0.17}$ & 0.01 \\
J21019-063 & M2.5 & 3463 & $3512^{-44}_{-57}$ & 7 & 4.66 & $4.71^{-0.04}_{-0.06}$ & 0.01 & 0.46 & $0.27^{+0.21}_{-0.16}$ & 0.02 \\
J09425+700 & M2.0 & 3465 & $3535^{-61}_{-75}$ & 8 & 4.68 & $4.71^{-0.02}_{-0.05}$ & 0.01 & 0.59 & $0.33^{+0.29}_{-0.24}$ & 0.03 \\
J15218+209 & M1.5 & 3465 & $3666^{-200}_{-202}$ & 1 & 4.97 & $4.8^{+0.19}_{-0.14}$ & 0.02 & -0.4 & $0.28^{-0.66}_{-0.7}$ & 0.02 \\
J22125+085 & M3.0 & 3467 & $3452^{+26}_{-4}$ & 16 & 4.74 & $4.76^{-0.02}_{-0.03}$ & 0.0 & 0.12 & $0.1^{+0.04}_{-0.01}$ & 0.01 \\
J11201-104 & M2.0 & 3469 & $3628^{-150}_{-163}$ & 7 & 4.93 & $4.77^{+0.18}_{-0.14}$ & 0.02 & -0.18 & $0.3^{-0.45}_{-0.51}$ & 0.03 \\
J14524+123 & M2.0 & 3480 & $3608^{-123}_{-137}$ & 8 & 4.65 & $4.67^{-0.01}_{-0.04}$ & 0.02 & 0.54 & $0.4^{+0.18}_{-0.12}$ & 0.03 \\
J14251+518 & M2.5 & 3480 & $3478^{+12}_{-11}$ & 12 & 4.7 & $4.75^{-0.04}_{-0.06}$ & 0.01 & 0.21 & $0.15^{+0.07}_{-0.05}$ & 0.01 \\
J00389+306 & M2.5 & 3482 & $3498^{-3}_{-34}$ & 17 & 4.69 & $4.74^{-0.04}_{-0.05}$ & 0.0 & 0.26 & $0.17^{+0.1}_{-0.07}$ & 0.01 \\
J01518+644 & M2.5 & 3483 & $3559^{-72}_{-82}$ & 6 & 4.63 & $4.7^{-0.06}_{-0.08}$ & 0.01 & 0.4 & $0.3^{+0.13}_{-0.08}$ & 0.03 \\
J01433+043 & M2.0 & 3484 & $3476^{+23}_{-12}$ & 18 & 4.74 & $4.75^{+0.0}_{-0.01}$ & 0.01 & 0.08 & $0.14^{-0.05}_{-0.07}$ & 0.01 \\
J06103+821 & M2.0 & 3484 & $3487^{+9}_{-25}$ & 19 & 4.7 & $4.74^{-0.03}_{-0.05}$ & 0.01 & 0.23 & $0.17^{+0.07}_{-0.04}$ & 0.02 \\
J23340+001 & M2.5 & 3490 & $3495^{+5}_{-19}$ & 12 & 4.7 & $4.71^{-0.01}_{-0.01}$ & 0.0 & 0.16 & $0.16^{+0.02}_{-0.01}$ & 0.01 \\
J12350+098 & M2.5 & 3498 & $3546^{-37}_{-55}$ & 10 & 4.68 & $4.68^{-0.0}_{-0.02}$ & 0.01 & 0.22 & $0.2^{+0.04}_{-0.01}$ & 0.02 \\
J01013+613 & M2.0 & 3499 & $3495^{+20}_{-12}$ & 16 & 4.82 & $4.78^{+0.05}_{-0.03}$ & 0.01 & -0.11 & $0.08^{-0.18}_{-0.2}$ & 0.01 \\
J08293+039 & M2.5 & 3505 & $3591^{-79}_{-93}$ & 7 & 4.64 & $4.7^{-0.05}_{-0.07}$ & 0.01 & 0.42 & $0.3^{+0.15}_{-0.11}$ & 0.02 \\
J09133+688 & M2.5 & 3505 & $3594^{-85}_{-96}$ & 6 & 4.69 & $4.72^{-0.02}_{-0.04}$ & 0.01 & 0.52 & $0.33^{+0.22}_{-0.17}$ & 0.03 \\
J17166+080 & M2.0 & 3505 & $3501^{+19}_{-9}$ & 14 & 4.71 & $4.74^{-0.03}_{-0.04}$ & 0.01 & 0.14 & $0.14^{+0.01}_{-0.02}$ & 0.02 \\
J19072+208 & M2.0 & 3507 & $3487^{+39}_{-2}$ & 18 & 4.81 & $4.81^{+0.03}_{-0.03}$ & 0.03 & -0.17 & $-0.03^{-0.12}_{-0.15}$ & 0.01 \\
J19070+208 & M2.0 & 3508 & $3492^{+40}_{-1}$ & 21 & 4.8 & $4.81^{+0.03}_{-0.03}$ & 0.03 & -0.16 & $-0.03^{-0.11}_{-0.14}$ & 0.01 \\
J07353+548 & M2.0 & 3510 & $3483^{+44}_{-10}$ & 17 & 4.81 & $4.77^{+0.05}_{-0.02}$ & 0.01 & -0.07 & $0.09^{-0.15}_{-0.17}$ & 0.01 \\
J02358+202 & M2.0 & 3513 & $3622^{-104}_{-112}$ & 4 & 4.64 & $4.69^{-0.05}_{-0.06}$ & 0.01 & 0.53 & $0.34^{+0.23}_{-0.17}$ & 0.03 \\
J16254+543 & M1.5 & 3513 & $3483^{+56}_{-11}$ & 23 & 4.88 & $4.82^{+0.09}_{-0.03}$ & 0.03 & -0.27 & $-0.08^{-0.18}_{-0.2}$ & 0.01 \\
J03213+799 & M2.0 & 3519 & $3531^{+0}_{-26}$ & 13 & 4.73 & $4.76^{-0.02}_{-0.04}$ & 0.01 & 0.08 & $0.1^{-0.01}_{-0.03}$ & 0.01 \\
J04429+189 & M2.0 & 3520 & $3591^{-70}_{-72}$ & 1 & 4.66 & $4.7^{-0.04}_{-0.05}$ & 0.01 & 0.48 & $0.36^{+0.17}_{-0.09}$ & 0.04 \\
J03217-066 & M2.0 & 3520 & $3577^{-51}_{-65}$ & 7 & 4.69 & $4.72^{-0.03}_{-0.04}$ & 0.01 & 0.5 & $0.27^{+0.25}_{-0.21}$ & 0.02 \\
J10289+008 & M2.0 & 3522 & $3527^{+8}_{-25}$ & 17 & 4.72 & $4.73^{-0.0}_{-0.02}$ & 0.01 & 0.14 & $0.16^{-0.01}_{-0.03}$ & 0.01 \\
J23381-162 & M2.0 & 3529 & $3496^{+51}_{-16}$ & 17 & 4.81 & $4.77^{+0.06}_{-0.02}$ & 0.02 & -0.1 & $0.08^{-0.16}_{-0.19}$ & 0.01 \\
J04538-177 & M2.0 & 3532 & $3513^{+35}_{-4}$ & 16 & 4.76 & $4.76^{+0.01}_{-0.01}$ & 0.01 & -0.04 & $0.1^{-0.13}_{-0.15}$ & 0.01 \\
J10396-069 & M2.5 & 3534 & $3545^{-6}_{-18}$ & 6 & 4.69 & $4.71^{-0.02}_{-0.03}$ & 0.01 & 0.51 & $0.25^{+0.28}_{-0.22}$ & 0.03 \\
J08161+013 & M2.0 & 3534 & $3541^{+2}_{-19}$ & 10 & 4.7 & $4.72^{-0.02}_{-0.03}$ & 0.0 & 0.17 & $0.17^{+0.01}_{-0.01}$ & 0.01 \\
J05127+196 & M2.0 & 3539 & $3552^{-2}_{-26}$ & 12 & 4.69 & $4.73^{-0.04}_{-0.05}$ & 0.0 & 0.18 & $0.16^{+0.03}_{-0.0}$ & 0.01 \\
J20450+444 & M1.5 & 3552 & $3552^{+12}_{-16}$ & 14 & 4.72 & $4.74^{-0.01}_{-0.02}$ & 0.01 & 0.15 & $0.14^{+0.02}_{-0.01}$ & 0.02 \\
J09163-186 & M1.5 & 3554 & $3620^{-43}_{-79}$ & 20 & 4.7 & $4.74^{-0.03}_{-0.04}$ & 0.0 & 0.44 & $0.32^{+0.16}_{-0.1}$ & 0.03 \\
J17052-050 & M1.5 & 3566 & $3581^{-8}_{-27}$ & 10 & 4.71 & $4.68^{+0.03}_{-0.02}$ & 0.0 & 0.07 & $0.16^{-0.07}_{-0.11}$ & 0.02 \\
J19169+051N & M2.5 & 3567 & $3545^{+29}_{-15}$ & 7 & 4.66 & $4.69^{-0.03}_{-0.04}$ & 0.01 & 0.44 & $0.31^{+0.16}_{-0.11}$ & 0.03 \\
J04376-110 & M1.5 & 3570 & $3587^{-7}_{-30}$ & 12 & 4.7 & $4.7^{+0.0}_{-0.0}$ & 0.0 & 0.28 & $0.24^{+0.07}_{-0.03}$ & 0.02 \\
J14294+155 & M2.0 & 3595 & $3625^{-29}_{-32}$ & 1 & 4.66 & $4.69^{-0.03}_{-0.03}$ & 0.0 & 0.4 & $0.32^{+0.11}_{-0.07}$ & 0.03 \\
J09468+760 & M1.5 & 3601 & $3647^{-44}_{-50}$ & 3 & 4.68 & $4.66^{+0.03}_{-0.01}$ & 0.01 & 0.13 & $0.23^{-0.07}_{-0.13}$ & 0.03 \\
J00183+440 & M1.0 & 3601 & $3571^{+56}_{-16}$ & 22 & 4.77 & $4.76^{+0.02}_{-0.0}$ & 0.01 & -0.18 & $0.05^{-0.21}_{-0.23}$ & 0.01 \\
J22057+656 & M1.5 & 3604 & $3651^{-32}_{-57}$ & 13 & 4.68 & $4.71^{-0.03}_{-0.03}$ & 0.0 & 0.15 & $0.22^{-0.06}_{-0.09}$ & 0.01 \\
J02123+035 & M1.5 & 3604 & $3589^{+24}_{-8}$ & 8 & 4.72 & $4.7^{+0.02}_{-0.02}$ & 0.0 & -0.01 & $0.11^{-0.11}_{-0.13}$ & 0.01 \\
J13457+148 & M1.5 & 3610 & $3633^{-16}_{-31}$ & 7 & 4.7 & $4.68^{+0.03}_{-0.01}$ & 0.01 & 0.05 & $0.18^{-0.11}_{-0.15}$ & 0.02 \\
J11511+352 & M1.5 & 3613 & $3605^{+30}_{-6}$ & 19 & 4.7 & $4.74^{-0.03}_{-0.04}$ & 0.01 & 0.1 & $0.2^{-0.09}_{-0.12}$ & 0.02 \\
J11054+435 & M1.0 & 3617 & $3578^{+74}_{-19}$ & 31 & 4.78 & $4.77^{+0.03}_{-0.0}$ & 0.02 & -0.23 & $0.01^{-0.23}_{-0.25}$ & 0.01 \\
J09411+132 & M1.5 & 3630 & $3596^{+46}_{-25}$ & 11 & 4.7 & $4.71^{-0.01}_{-0.01}$ & 0.0 & 0.33 & $0.26^{+0.1}_{-0.06}$ & 0.02 \\
J18051-030 & M1.0 & 3635 & $3634^{+24}_{-10}$ & 19 & 4.7 & $4.73^{-0.02}_{-0.04}$ & 0.01 & 0.08 & $0.19^{-0.1}_{-0.13}$ & 0.01 \\
J17378+185 & M1.0 & 3642 & $3616^{+54}_{-11}$ & 25 & 4.74 & $4.75^{+0.01}_{-0.02}$ & 0.02 & -0.09 & $0.12^{-0.2}_{-0.22}$ & 0.01 \\
J21221+229 & M1.0 & 3675 & $3687^{+13}_{-26}$ & 21 & 4.68 & $4.71^{-0.02}_{-0.03}$ & 0.0 & 0.13 & $0.25^{-0.09}_{-0.13}$ & 0.02 \\
J22115+184 & M2.0 & 3693 & $3645^{+55}_{-38}$ & 9 & 4.65 & $4.66^{+0.0}_{-0.04}$ & 0.02 & 0.58 & $0.38^{+0.23}_{-0.18}$ & 0.03 \\
J21152+257 & M3.0 & 3694 & $3599^{+106}_{-79}$ & 14 & 5.11 & $4.63^{+0.51}_{-0.45}$ & 0.03 & 0.85 & $0.45^{+0.43}_{-0.37}$ & 0.03 \\
J15598-082 & M1.0 & 3695 & $3636^{+71}_{-52}$ & 11 & 4.66 & $4.71^{-0.05}_{-0.06}$ & 0.0 & 0.28 & $0.28^{+0.02}_{-0.02}$ & 0.02 \\
J14010-026 & M1.0 & 3702 & $3678^{+36}_{-18}$ & 10 & 4.67 & $4.68^{-0.01}_{-0.01}$ & 0.0 & 0.2 & $0.28^{-0.05}_{-0.1}$ & 0.03 \\
J13209+342 & M1.0 & 3705 & $3702^{+10}_{-2}$ & 6 & 4.67 & $4.66^{+0.02}_{-0.0}$ & 0.01 & 0.23 & $0.34^{-0.07}_{-0.13}$ & 0.03 \\
J22330+093 & M1.0 & 3715 & $3651^{+85}_{-49}$ & 19 & 4.72 & $4.72^{+0.0}_{-0.01}$ & 0.01 & 0.12 & $0.2^{-0.06}_{-0.09}$ & 0.01 \\
J13299+102 & M0.5 & 3720 & $3696^{+42}_{-12}$ & 16 & 4.67 & $4.7^{-0.02}_{-0.03}$ & 0.01 & 0.18 & $0.28^{-0.07}_{-0.12}$ & 0.03 \\
J10122-037 & M1.5 & 3721 & $3649^{+74}_{-70}$ & 2 & 4.68 & $4.68^{+0.0}_{-0.01}$ & 0.01 & 0.51 & $0.35^{+0.2}_{-0.14}$ & 0.03 \\
J06371+175 & M0.0 & 3723 & $3692^{+65}_{-7}$ & 31 & 4.77 & $4.75^{+0.03}_{-0.01}$ & 0.01 & -0.29 & $0.08^{-0.37}_{-0.38}$ & 0.01 \\
J00051+457 & M1.0 & 3726 & $3692^{+46}_{-27}$ & 10 & 4.68 & $4.69^{-0.01}_{-0.02}$ & 0.0 & 0.35 & $0.33^{+0.06}_{-0.0}$ & 0.03 \\
J09511-123 & M0.5 & 3734 & $3724^{+23}_{-1}$ & 12 & 4.68 & $4.67^{+0.01}_{-0.01}$ & 0.0 & 0.12 & $0.28^{-0.12}_{-0.18}$ & 0.03 \\
J11126+189 & M1.5 & 3738 & $3698^{+45}_{-36}$ & 5 & 4.65 & $4.68^{-0.02}_{-0.04}$ & 0.01 & 0.45 & $0.37^{+0.11}_{-0.06}$ & 0.03 \\
J16581+257 & M1.0 & 3745 & $3698^{+65}_{-37}$ & 16 & 4.66 & $4.69^{-0.02}_{-0.04}$ & 0.01 & 0.31 & $0.33^{+0.01}_{-0.04}$ & 0.03 \\
J10251-102 & M1.0 & 3751 & $3697^{+63}_{-47}$ & 8 & 4.67 & $4.67^{+0.01}_{-0.01}$ & 0.01 & 0.4 & $0.38^{+0.06}_{-0.0}$ & 0.03 \\
J10023+480 & M1.0 & 3781 & $3778^{+6}_{-1}$ & 3 & 4.66 & $4.62^{+0.05}_{-0.02}$ & 0.02 & 0.22 & $0.39^{-0.13}_{-0.2}$ & 0.04 \\
J22565+165 & M1.5 & 3789 & $3760^{+40}_{-19}$ & 10 & 4.65 & $4.66^{+0.0}_{-0.03}$ & 0.02 & 0.53 & $0.43^{+0.14}_{-0.07}$ & 0.04 \\
J01026+623 & M1.5 & 3792 & $3706^{+88}_{-84}$ & 2 & 4.68 & $4.67^{+0.02}_{-0.0}$ & 0.01 & 0.54 & $0.41^{+0.16}_{-0.11}$ & 0.03 \\
J18409-133 & M1.0 & 3794 & $3733^{+65}_{-58}$ & 3 & 4.65 & $4.65^{+0.01}_{-0.02}$ & 0.01 & 0.5 & $0.4^{+0.14}_{-0.08}$ & 0.03 \\
J13196+333 & M1.5 & 3796 & $3766^{+43}_{-19}$ & 12 & 4.64 & $4.64^{+0.02}_{-0.02}$ & 0.02 & 0.61 & $0.45^{+0.19}_{-0.14}$ & 0.03 \\
J22559+178 & M1.0 & 3811 & $3779^{+38}_{-21}$ & 9 & 4.65 & $4.67^{-0.01}_{-0.03}$ & 0.01 & 0.48 & $0.41^{+0.11}_{-0.05}$ & 0.03 \\
J13450+176 & M1.0 & 3815 & $3760^{+91}_{-27}$ & 33 & 4.74 & $4.73^{+0.02}_{-0.01}$ & 0.01 & -0.26 & $0.08^{-0.33}_{-0.35}$ & 0.01 \\
J20533+621 & M1.0 & 3817 & $3768^{+61}_{-41}$ & 10 & 4.65 & $4.66^{-0.01}_{-0.02}$ & 0.0 & 0.34 & $0.38^{+0.0}_{-0.07}$ & 0.04 \\
J23245+578 & M1.0 & 3818 & $3786^{+40}_{-26}$ & 7 & 4.65 & $4.65^{+0.01}_{-0.03}$ & 0.02 & 0.55 & $0.44^{+0.14}_{-0.09}$ & 0.03 \\
J06105-218 & M0.5 & 3820 & $3794^{+33}_{-16}$ & 9 & 4.68 & $4.65^{+0.04}_{-0.02}$ & 0.01 & 0.47 & $0.4^{+0.1}_{-0.05}$ & 0.03 \\
J14082+805 & M1.0 & 3827 & $3806^{+27}_{-14}$ & 7 & 4.65 & $4.62^{+0.05}_{-0.01}$ & 0.02 & 0.53 & $0.49^{+0.08}_{-0.01}$ & 0.04 \\
J17303+055 & M0.0 & 3839 & $3769^{+89}_{-52}$ & 18 & 4.64 & $4.69^{-0.04}_{-0.05}$ & 0.0 & 0.21 & $0.33^{-0.08}_{-0.13}$ & 0.03 \\
J05415+534 & M1.0 & 3845 & $3802^{+51}_{-36}$ & 8 & 4.63 & $4.67^{-0.04}_{-0.05}$ & 0.0 & 0.47 & $0.42^{+0.08}_{-0.02}$ & 0.03 \\
J03181+382 & M1.5 & 3847 & $3831^{+35}_{-3}$ & 19 & 4.65 & $4.63^{+0.04}_{-0.0}$ & 0.02 & 0.62 & $0.47^{+0.18}_{-0.12}$ & 0.03 \\
J17355+616 & M0.5 & 3864 & $3798^{+80}_{-51}$ & 15 & 4.65 & $4.65^{+0.0}_{-0.01}$ & 0.0 & 0.44 & $0.38^{+0.11}_{-0.02}$ & 0.05 \\
J05314-036 & M1.5 & 3865 & $3850^{+38}_{-11}$ & 25 & 4.65 & $4.62^{+0.05}_{-0.0}$ & 0.02 & 0.65 & $0.49^{+0.19}_{-0.13}$ & 0.03 \\
J02565+554W & M1.0 & 3875 & $3901^{-2}_{-48}$ & 23 & 4.65 & $4.61^{+0.06}_{-0.02}$ & 0.02 & 0.57 & $0.51^{+0.09}_{-0.01}$ & 0.04 \\
J11026+219 & M1.0 & 3886 & $3820^{+79}_{-52}$ & 13 & 4.68 & $4.7^{-0.02}_{-0.03}$ & 0.01 & 0.43 & $0.38^{+0.08}_{-0.02}$ & 0.03 \\
J22021+014 & M0.5 & 3891 & $3869^{+29}_{-9}$ & 11 & 4.65 & $4.66^{+0.0}_{-0.02}$ & 0.01 & 0.4 & $0.43^{+0.0}_{-0.05}$ & 0.03 \\
J18580+059 & M0.5 & 3895 & $3871^{+32}_{-15}$ & 9 & 4.65 & $4.64^{+0.02}_{-0.0}$ & 0.01 & 0.48 & $0.45^{+0.06}_{-0.0}$ & 0.03 \\
J22503-070 & M0.5 & 3899 & $3853^{+64}_{-28}$ & 18 & 4.65 & $4.68^{-0.03}_{-0.04}$ & 0.01 & 0.26 & $0.38^{-0.08}_{-0.15}$ & 0.04 \\
J02222+478 & M0.5 & 3901 & $3876^{+33}_{-14}$ & 10 & 4.64 & $4.65^{-0.0}_{-0.02}$ & 0.01 & 0.47 & $0.44^{+0.06}_{-0.0}$ & 0.03 \\
J12312+086 & M0.5 & 3901 & $3874^{+40}_{-10}$ & 16 & 4.65 & $4.67^{-0.02}_{-0.02}$ & 0.0 & 0.29 & $0.41^{-0.08}_{-0.15}$ & 0.03 \\
J18353+457 & M0.5 & 3904 & $3897^{+14}_{-4}$ & 9 & 4.64 & $4.63^{+0.01}_{-0.0}$ & 0.01 & 0.36 & $0.44^{-0.05}_{-0.1}$ & 0.03 \\
J12123+544 & M0.0 & 3910 & $3898^{+24}_{-0}$ & 12 & 4.68 & $4.64^{+0.05}_{-0.04}$ & 0.01 & 0.26 & $0.44^{-0.14}_{-0.21}$ & 0.03 \\
J14257+236E & M0.5 & 3922 & $3901^{+38}_{-9}$ & 15 & 4.64 & $4.62^{+0.03}_{-0.01}$ & 0.01 & 0.59 & $0.5^{+0.12}_{-0.06}$ & 0.03 \\
J09561+627 & M0.0 & 3966 & $3917^{+60}_{-38}$ & 11 & 4.67 & $4.65^{+0.02}_{-0.01}$ & 0.01 & 0.52 & $0.46^{+0.09}_{-0.04}$ & 0.03 \\
J07393+021 & M0.0 & 3987 & $3946^{+52}_{-28}$ & 12 & 4.64 & $4.65^{-0.0}_{-0.01}$ & 0.0 & 0.48 & $0.47^{+0.04}_{-0.02}$ & 0.03 \\
J09144+526 & M0.0 & 3991 & $3937^{+66}_{-35}$ & 17 & 4.67 & $4.66^{+0.01}_{-0.0}$ & 0.0 & 0.3 & $0.44^{-0.11}_{-0.17}$ & 0.03 \\
J04588+498 & M0.0 & 3995 & $3947^{+58}_{-35}$ & 12 & 4.64 & $4.65^{-0.01}_{-0.01}$ & 0.0 & 0.47 & $0.47^{+0.03}_{-0.03}$ & 0.03 \\
J03463+262 & M0.0 & 4001 & $3926^{+85}_{-64}$ & 11 & 4.66 & $4.65^{+0.02}_{-0.0}$ & 0.01 & 0.55 & $0.48^{+0.1}_{-0.05}$ & 0.03 \\
J09143+526 & M0.0 & 4015 & $3959^{+69}_{-36}$ & 17 & 4.67 & $4.66^{+0.02}_{-0.01}$ & 0.0 & 0.29 & $0.45^{-0.13}_{-0.19}$ & 0.03 \\
J04376+528 & M0.0 & 4021 & $3958^{+78}_{-42}$ & 18 & 4.64 & $4.67^{-0.02}_{-0.03}$ & 0.01 & 0.27 & $0.47^{-0.16}_{-0.23}$ & 0.04 \\
J19346+045 & M0.0 & 4025 & $3969^{+78}_{-33}$ & 22 & 4.65 & $4.68^{-0.03}_{-0.03}$ & 0.0 & 0.12 & $0.39^{-0.23}_{-0.3}$ & 0.03 \\
J14307-086 & M0.5 & 4057 & $3996^{+78}_{-52}$ & 15 & 4.64 & $4.61^{+0.04}_{-0.02}$ & 0.01 & 0.51 & $0.5^{+0.03}_{-0.02}$ & 0.03 \\
J05365+113 & M0.0 & 4062 & $3975^{+99}_{-71}$ & 14 & 4.67 & $4.69^{-0.01}_{-0.02}$ & 0.01 & 0.5 & $0.47^{+0.05}_{-0.0}$ & 0.03 \\
J18198-019 & dK7 & 4130 & $4030^{+109}_{-85}$ & 13 & 4.67 & $4.66^{+0.02}_{-0.0}$ & 0.01 & 0.24 & $0.45^{-0.18}_{-0.23}$ & 0.02 \\
J04290+219 & M0.5 & 4187 & $4021^{+194}_{-147}$ & 25 & 4.64 & $4.62^{+0.03}_{-0.0}$ & 0.01 & 0.66 & $0.5^{+0.18}_{-0.15}$ & 0.02 \\

\end{longtable*}
\end{center}

\end{document}